\documentclass[a4paper,11pt]{article}
\usepackage{jheppub} 
\usepackage{lineno}
\usepackage{amsmath}
\usepackage{amssymb}
\usepackage{mathtools}
\usepackage{dsfont}
\usepackage{tikz}
\usetikzlibrary{arrows.meta}

\newcommand{\dd}{\mathrm{d}}

\usepackage{color}
\definecolor{royalblue}{rgb}{0.25,0.41,1}

\title{Instanton Charge from Dyon Loops}

\author[a,b]{Marius Kongsore}
\affiliation[a]{Kavli Institute for Theoretical Physics, University of California, Santa Barbara, CA 93106, USA}
\affiliation[b]{Center for Cosmology and Particle Physics, Department of Physics,
New York University, New York, NY 10003, USA}
\affiliation[c]{Department of Physics, University of California, Santa Barbara, CA 93106, USA}
\author[c]{and Dan Sehayek}

\emailAdd{mkongsore@kitp.ucsb.edu}
\emailAdd{dsehayek@ucsb.edu}

\abstract{
    We construct smooth, finite-action Euclidean dyon loop field configurations with nonzero instanton charge in Yang--Mills--Higgs theories that admit smooth topological monopoles. The instanton charge is given by an Abelian pairing of the magnetic flux from the dyon core with a winding flux through the middle of the loop. We show that the allowed winding fluxes correspond to internal rotations that return the dyon core to itself after one turn around the loop. We identify these internal rotations with windings of dyonic collective coordinates in a worldline description. Finally, we illustrate these results in concrete models, including $SU(5)$ and Pati--Salam unification.}
\begin{document}
\maketitle

\section{Introduction}
Magnetic monopoles provide a remarkable link between the infrared (IR) and ultraviolet (UV) descriptions of quantum field theories. First characterized by Dirac~\cite{Dirac:1931kp}, monopoles were originally understood to arise from singular field configurations in Abelian gauge theories. Later, 't Hooft~\cite{tHooft:1974kcl} and Polyakov~\cite{Polyakov:1974ek} showed that certain non-Abelian gauge theories featuring spontaneous symmetry breaking admit monopole solutions in which the region that looks singular from the point of view of the IR theory in fact is smooth and regular once the UV degrees of freedom are taken into account. Instantons, on the other hand, have been instrumental to the understanding of non-perturbative effects in Yang-Mills theories by providing non-trivial saddle points around which to expand the Euclidean Yang-Mills action~\cite{Belavin:1975fg}, leading to a host of new analytically controlled non-perturbative predictions~\cite{tHooft:1976rip,tHooft:1976snw,Kuzmin:1985mm,Manton:1983nd}.

Monopoles and instantons---while at first glance distinct topological field configurations\textemdash\noprotrusion\allowbreak{}are in fact closely related. For example, for fields independent of Euclidean time, the four--dimensional self-dual Yang-Mills equations describing instantons reduce to the Bogomol'nyi equations describing monopoles~\cite{Marciano:1976as,Christ:1979iw,Kim:1980rv}, meaning a straight dyon worldline can be viewed as a long chain of instantons~\cite{Rossi:1978qe,Rossi:1982fq}. This relationship goes beyond straight worldlines. Taubes used Morse theory to establish the existence of an unstable monopole--antimonopole bound state by considering loop topology~\cite{Taubes:1984scl,Saurabh:2017ryg}. Motivated by the study of confinement, monopole current loops have also been investigated in instanton backgrounds in unbroken $\mathrm{SU}(2)$ gauge theory~\cite{Chernodub:1995tt,Hart:1995wk,Brower:1996js,Bornyakov:1997at}, where a link between an internal twist and instanton topology has been found~\cite{Jahn:1999wx,Bruckmann:2000zs,Bruckmann:2002jm}. Another facet of this relationship was used in ref.~\cite{Fan:2021ntg} which in the context of a dyon worldline description showed that Euclidean dyon loops generate an effective potential for the axion. Relatedly, refs.~\cite{Choi:2022fgx,Choi:2022jqy,Cordova:2022ieu} showed that monopoles play a key role in breaking protective non-invertible symmetries in Abelian gauge theories. And ref.~\cite{Csaki:2024ajo} studied monopole-fermion scattering and showed that an infinite monopole worldline with dressing can carry Abelian instanton number. Finally, Garcia Garcia, Kongsore, and Van Tilburg showed in ref.~\cite{GarciaGarcia:2025uub} that closed Abelian dyon loops carry Abelian instanton number in four-dimensional Euclidean space and that once embedded in the Georgi-Glashow model, these loops (which themselves do not quite solve the Euclidean equations of motion) are a smooth deformation of Higgsed Yang-Mills instantons---a result key to the work presented in this paper. The Abelian nature of these dyon loops was also found to play a role in the context of generalized theta angles~\cite{Chen:2025buv} and in axion-Maxwell theory in duality frames~\cite{Choi:2025vxr}. Furthermore, a similar Abelian instanton construction was soon after made in the context of the gravitational path integral~\cite{GarciaGarcia:2025xqj}.

In this paper, we build on the results of ref.~\cite{GarciaGarcia:2025uub} in four distinct ways:
\begin{itemize}
    \item We show that \textit{any} Yang--Mills--Higgs theory with spontaneous gauge symmetry breaking $G\rightarrow H$ that admits smooth topological monopole solutions also supports wound dyon loop field configurations that carry nonzero integer instanton charge, and we construct such configurations explicitly.
    \item We demonstrate that the instanton number carried by these dyon loops is computed from the Abelian pairing of magnetic and winding fluxes. The former is determined by the magnetic charge of the dyon, and the latter by a set of internal rotations that return the monopole core degrees of freedom to themselves as the dyon traverses the loop.
    \item Building on the results of refs.~\cite{LeGuillou:1996zz,Dorey:2000dt,Poppitz:2011wy,Fan:2021ntg}, we use a dyon worldline theory to make explicit how our bulk configurations of definite magnetic charge, winding, and instanton number are related to dyon states of definite electric charge.
    \item We illustrate these general insights in a set of concrete models, including theories with a Higgs in an adjoint representation, in a non-adjoint representation, and for two examples of grand unification: $\mathrm{SU}(5)$ and Pati--Salam.
\end{itemize}
Together, these results serve to generalize the construction of ref.~\cite{GarciaGarcia:2025uub}, proving its robustness across a whole host of models and elucidating the subtle way that magnetic charge, electric charge, winding, and
instanton number are related to one another. This complements a growing number of insights into the relationship between instanton and monopole sectors in gauge theories, including ref.~\cite{Heidenreich:2020pkc} and especially ref.~\cite{Garcia-Valdecasas:2024cqn} which studied the connection between instanton and magnetic symmetries and their breaking in a variety of Yang--Mills-Higgs theories.\footnote{See also the recent work~\cite{Nguyen:2025voy}, which studied self-dual monopole loops on the lattice and remarked that such loops are technically not a direct analytic continuation of classical Minkowskian dyons. While this point is technically correct, we nevertheless adopt the term \textit{dyon} here to describe field configurations that locally source a $B$-field and a \textit{Euclidean} $E$-field (which if analytically continued back to Minkowski signature would be imaginary, in the same way the $E$-fields that make up a BPST instanton would be imaginary if written in Minkowski signature).}

Let us also emphasize that this paper is entirely focused on \textit{topology}. It does not provide a new way of computing axion potentials or other instanton effects using dyon loops that goes beyond ref.~\cite{Fan:2021ntg}, nor does it study the role of dyon loops in theories with light charged chiral fermions: these aspects are dynamical questions and are the subject of other ongoing work. Instead, the work presented here is all about the rich algebraic and topological relationships between electric, magnetic, winding, and instanton charges---and the manifestation of these relationships in Euclidean dyon loops.

The paper is structured as follows. We begin in Section~\ref{sec:instanton-charge-and-two-flux} by describing instanton numbers and their associated symmetries in the UV and IR descriptions of Yang--Mills-Higgs gauge theories, followed by showing how dyon loops carry instanton numbers via a product of two fluxes. We follow this in Section~\ref{sec:dyon-loops-in-general} by constructing general smooth finite-action dyon loop field configurations and showing how their winding numbers generate a tower of integer instanton charges. In Section~\ref{sec:dyon-worldline-and-integers-general}, we construct a general dyon worldline theory and show how the winding charge and instanton number of the bulk dyon loop construction map onto the worldline description, and use this to discuss the periodicity of axion potentials arising from dyon loops. In Section~\ref{sec:charge-relations-in-examples}, we examine these different parameterizations of the dyon loop and its electric, magnetic, winding, and instanton charges in explicit examples, including theories with an adjoint Higgs, a non-adjoint Higgs, and in $\mathrm{SU}(5)$ and Pati-Salam grand unified theories. Finally, in Section~\ref{sec:conclusions}, we provide concluding remarks.

\section{Instanton Charge and the Two-Flux Picture}\label{sec:instanton-charge-and-two-flux}

In this section, we outline the relation between IR and UV instanton numbers in Yang--Mills-Higgs theories in the presence of monopoles and dyons. By \textit{UV instanton number}, we mean the instanton number calculated from the full UV gauge field configuration, while by \textit{IR instanton number}, we mean the contribution to this number calculated from the gauge field degrees of freedom residing in the unbroken part of the gauge group.

In particular, we show how a dyon loop can carry a UV instanton number calculable from two IR fluxes alone. The first flux measures the magnetic charge of the dyon, while the second records how its internal orientation winds as it goes around the loop. We give the argument here in terms of the fluxes alone, before constructing the corresponding smooth dyon loop field configurations explicitly in Section~\ref{sec:dyon-loops-in-general} and studying their worldline description and the relation between electric charge, magnetic charge, winding, and instanton number in Section~\ref{sec:dyon-worldline-and-integers-general}.

\subsection{Instanton Charge and Instanton Symmetry}
We begin by considering instanton numbers and their associated \textit{instanton symmetry} in an arbitrary Yang--Mills-Higgs gauge theory. Such symmetries were described in ref.~\cite{Heidenreich:2020pkc} and studied further in ref.~\cite{Garcia-Valdecasas:2024cqn} in the context of monopoles. In particular, these works showed how dyonic degrees of freedom living on monopole worldlines can contribute to the instanton current in such a way as to ensure its conservation. The complementary view presented here is entirely in the bulk and sets the stage for the dyon loop construction to come. We shall return to the relation between the bulk and worldline descriptions in Section~\ref{sec:dyon-worldline-and-integers-general}.

Let $G$ be the UV gauge group of the Yang--Mills-Higgs theory, and let $F=\dd A -i A\wedge A$ be the field strength of the associated gauge field. The UV instanton number $I_\mathrm{UV}$ is the integral of a Chern-Weil four-form
\begin{equation}\label{eq:uv-chern-weil-current}
    J_\mathrm{UV} = \frac{1}{8\pi^2}\mathrm{Tr}\left[F\wedge F \right]\, , \hspace{10mm} I_\mathrm{UV} = \int_{S^4} J_\mathrm{UV} \, .
\end{equation}
Here, we have fixed the normalization of the trace so that $I_\mathrm{UV}$ is integer valued for smooth $G$ gauge fields on $S^4$, the one-point compactification of $\mathbb{R}^4$.\footnote{Such point compactification is useful in classifying the topology of finite-action configurations for which the Lagrangian density goes to zero far away from the origin, such as for BPST instantons and dyon loops.} We have suggestively labeled the integrand $J_\mathrm{UV}$ because it can be thought of as the symmetry current of a $\mathrm{U}(1)$ $(-1)$-form \textit{Chern-Weil} or \textit{instanton number} symmetry associated with the instanton number---in this context, often referred to as the instanton \textit{charge}, a term we shall use interchangeably with instanton number~\cite{Heidenreich:2020pkc}. In this language, the Yang-Mills $\theta$ angle can be thought of as a constant background field for the $(-1)$-form symmetry.

This current is conserved, $\dd J_\mathrm{UV}=0$. In more than four spacetime dimensions, this follows immediately from the non-Abelian Bianchi identity. In four dimensions, this identity holds trivially and the relevant topological statement is instead that $I_\mathrm{UV}$ cannot change under a smooth deformation of the gauge field. Indeed
\begin{equation}
    \delta J_\mathrm{UV} = \frac{1}{4\pi^2}\dd \mathrm{Tr}\left[\delta A \wedge F \right]\, ,
\end{equation}
whose integral vanishes on a closed four-manifold by Stokes' theorem, so the integral of $J_\mathrm{UV}$ over $S^4$ is unchanged under such a deformation.\footnote{This is simply the statement that the symmetry defect operator associated with the $(-1)$-form symmetry remains topological. As noted in ref.~\cite{Heidenreich:2020pkc}, one can also extend the spacetime by one or more extra dimensions and find explicitly that $\dd J_\mathrm{UV}=0$ by the Bianchi identity.} Physically, this means that a Yang-Mills field configuration with instanton number $n$ cannot be smoothly deformed into a field configuration with instanton number $m\neq n$.

We are interested in what happens to the instanton charge when $G$ is Higgsed to a subgroup $H\subset G$ in such a way that magnetic monopoles and dyons are part of the spectrum of the theory. Suppose this is the case, and consider a Euclidean monopole loop tracing out a closed curve in an otherwise empty $S^4$. For the loops we construct below, we take the gauge field exterior to the monopole core volume to lie in a torus subgroup $T\subset H$.\footnote{By a torus subgroup we mean $T\simeq \mathrm{U}(1)^k$ for some positive integer $k$.} In this sense, the exterior gauge field is Abelian even when $H$ is non-Abelian. Its field strength takes the form $\mathcal F=t_i\mathcal F^i$, where $t_i$ are integral generators of $T$. In this exterior region, the UV Chern-Weil current reduces to
\begin{equation}\label{eq:ir-chern-weil-current}
    J_\mathrm{IR}
    = \frac{K_{ij}}{8\pi^2}\mathcal F^i\wedge\mathcal F^j\, ,
    \qquad K_{ij}=\mathrm{Tr}[t_i t_j]\, .
\end{equation}
We are interested in studying under which circumstances the Abelian gauge fields and hence $J_\mathrm{IR}$ account for the entire UV instanton number. In the Georgi-Glashow model studied in ref.~\cite{GarciaGarcia:2025uub}, this was the case---the $\mathrm{U}(1)$ Abelian field strength carried the whole instanton number and the dyon loop effectively acted as an Abelian (constrained) instanton. To understand how this feature arises more generally in Yang--Mills-Higgs models, we shall in the following subsection see how the IR instanton number decomposes into a product of two torus-valued fluxes.

\subsection{The Instanton Number as the Product of Two Fluxes}\label{sec:instanton-as-flux-product}
The ability for the instanton number to live entirely within $\int J_\mathrm{IR}$ for dyon loop field configurations can be best understood by decomposing $S^4$ into two regions $V_E$ and $V_I$ as follows~\cite{Wang:2016qhf}
\begin{equation}
    S^4 = \underbrace{\left(S^1\times D^3\right)}_{V_I}\cup_{S^1\times S^2}\underbrace{\left(D^2\times S^2\right)}_{V_E} \, ,
\end{equation}
where $E$ stands for ``exterior'' and $I$ stands for ``interior''. We give a detailed description of this decomposition and its coordinate parameterization in Section~\ref{sec:from-monopole-to-dyon}. For now, it is enough to picture $V_I$ as a thick tube surrounding the dyon worldline and $V_E$ as its complement.\footnote{Here, for simplicity, we shall first choose a tube of finite thickness and then construct the dyon loop such that the entire winding flux resides in $V_E$. This need not be the case more generally. Indeed, as we shall see explicitly in Section~\ref{sec:dyon-loops-in-general}, simply enlarging the tube while keeping the field configuration fixed can move part of the winding flux into $V_I$---in that case, $I_\mathrm{IR}$ need no longer be an integer, and to recover the full UV instanton number we must also account for the winding flux residing in $V_I$, either explicitly or through dyonic collective coordinates as we shall see in Section~\ref{sec:dyon-worldline-and-integers-general}.} The useful feature of this decomposition is that the exterior region $V_E$ is itself a product of two surfaces: a disk $D^2$ through the middle of the loop and a two-sphere $S^2$ linking the worldline. Both surfaces can support flux. Write
\begin{equation}
    \int_{S^2}\mathcal{F}_{S^2} = 1 \, , \hspace{10mm} \int_{D^2}\mathcal{F}_{D^2} = 1 \, ,
\end{equation}
and take the exterior field strength to be
\begin{equation}
    \mathcal{F} = 2\pi\left(q_m \mathcal{F}_{S^2}+\xi_w \mathcal{F}_{D^2}\right) \, ,
\end{equation}
where $q_m= q_m^i t_i$ is a magnetic cocharacter with $q^i_m\in \mathbb{Z}$, counting the magnetic fluxes through the $S^2$ associated with the various torus generators. The second set of fluxes is a bit more peculiar: it is associated with a constant gauge rotation of the monopole's core degrees of freedom. On the boundary $Y=S^1\times S^2$, take this rotation to be
\begin{equation}
    g_{q_w}(\tau) = e^{i\tau \xi_w} \, ,
\end{equation}
with $\tau\in[0,2\pi)$ parameterizing the $S^1$. The only criterion on $\xi_w$ is that it returns a monopole core to the same physical configuration after a $2\pi$ rotation in $\tau$. A useful parameterization is
\begin{equation}
    \xi_w = \frac{q_w}{p} \, ,
\label{eq:winding-charge}
\end{equation}
where $q_w=q_w^i t_i$ and $q_w^i\in\mathbb{Z}$ is also a cocharacter, with $p$ being a positive integer. Here, we have suggestively chosen the subscript $w$ for \textit{winding} (we shall analyze the precise relation between winding and electric charge in Section~\ref{sec:winding-to-electric}, but for now winding charge can be appropriately thought of as turning a monopole into a dyon). Which values for $p$ are allowed depends on the fields in the core---the rotation and hence the flux through $D^2$ are allowed to be fractional, such as can happen when $p>1$, because $D^2$ has a boundary.

\begin{figure}
\centering
\begin{tikzpicture}[
  x=1cm,y=1cm,line cap=round,line join=round,font=\small,>=stealth
]
\definecolor{fluxink}{HTML}{202020}
\definecolor{fluxblue}{HTML}{69A9CF}
\definecolor{fluxedge}{HTML}{397898}
\tikzset{every node/.style={text=fluxink,inner sep=2pt}}
\node at (3.0,5.30) {Winding flux};
\node at (9.6,5.30) {Magnetic flux};
\begin{scope}[shift={(3.0,3.30)},scale=1.5]
  \fill[fluxblue!9] (0,0) ellipse[x radius=1.42,y radius=.83];
  \draw[fluxink,line width=.75pt]
    (0,0) ellipse[x radius=1.42,y radius=.83];
  \foreach \xx in {-.70,0,.70}{
    \pgfmathsetmacro{\rimy}{-.83*sqrt(1-(\xx/1.42)^2)}
    \draw[fluxedge,line width=.8pt] (\xx,-1.08)--(\xx,\rimy);
    \draw[fluxedge!55,line width=.65pt,
      dash pattern=on 1.8pt off 1.6pt] (\xx,\rimy)--(\xx,0);
    \draw[->,fluxedge,line width=.8pt] (\xx,0)--(\xx,1.04);
  }
  \draw[->,fluxink,line width=.85pt]
    ({1.42*cos(15)},{.83*sin(15)})
    arc[start angle=15,end angle=75,x radius=1.42,y radius=.83];
  \node at (1.11,.91) {$\tau$};
\end{scope}
\node[font=\large] at (6.585,3.30) {$\times$};
\begin{scope}[shift={(9.6,3.30)},scale=1.5]
  \fill[fluxblue!12] (0,0) circle (1.04);
  \draw[fluxedge,line width=.65pt] (0,0) circle (1.04);
  \draw[fluxedge!40,line width=.35pt,dash pattern=on 1.8pt off 1.6pt]
    (-1.04,0) arc[start angle=180,end angle=0,
      x radius=1.04,y radius=.325];
  \draw[fluxedge!60,line width=.45pt]
    (-1.04,0) arc[start angle=180,end angle=360,
      x radius=1.04,y radius=.325];
  \foreach \a in {0,60,120,180,240,300}{
    \draw[->,fluxedge,line width=.8pt] (\a:.70)--(\a:1.28);
  }
\end{scope}
\node at (3.0,1.00)
  {$\displaystyle\int_{D^2}\mathcal{F}=2\pi\xi_w=\frac{2\pi q_w}{p}$};
\node at (9.6,1.00)
  {$\displaystyle\int_{S^2}\mathcal{F}=2\pi q_m$};
\end{tikzpicture}
    \caption{The flux decomposition of the instanton number integral~\eqref{eq:instanton-number-decomposed}. For the dyon loop field configurations constructed here, the instanton number can be computed by pairing the winding flux through the disk $D^2$ (left) with the magnetic flux through the two-sphere $S^2$ linking the loop (right). The rim of the disk, parameterized by $\tau$, is the $S^1$ at a fixed point on the $S^2$ of the common boundary $S^2\times S^1$ between the monopole core region $V_I$ and its exterior $V_E$. By Stokes' theorem, the winding flux can also be written as an integral of the gauge field along this circle, as in ref.~\cite{GarciaGarcia:2025uub}.}
    \label{fig:instanton-number-flux-decomposition}
\end{figure}
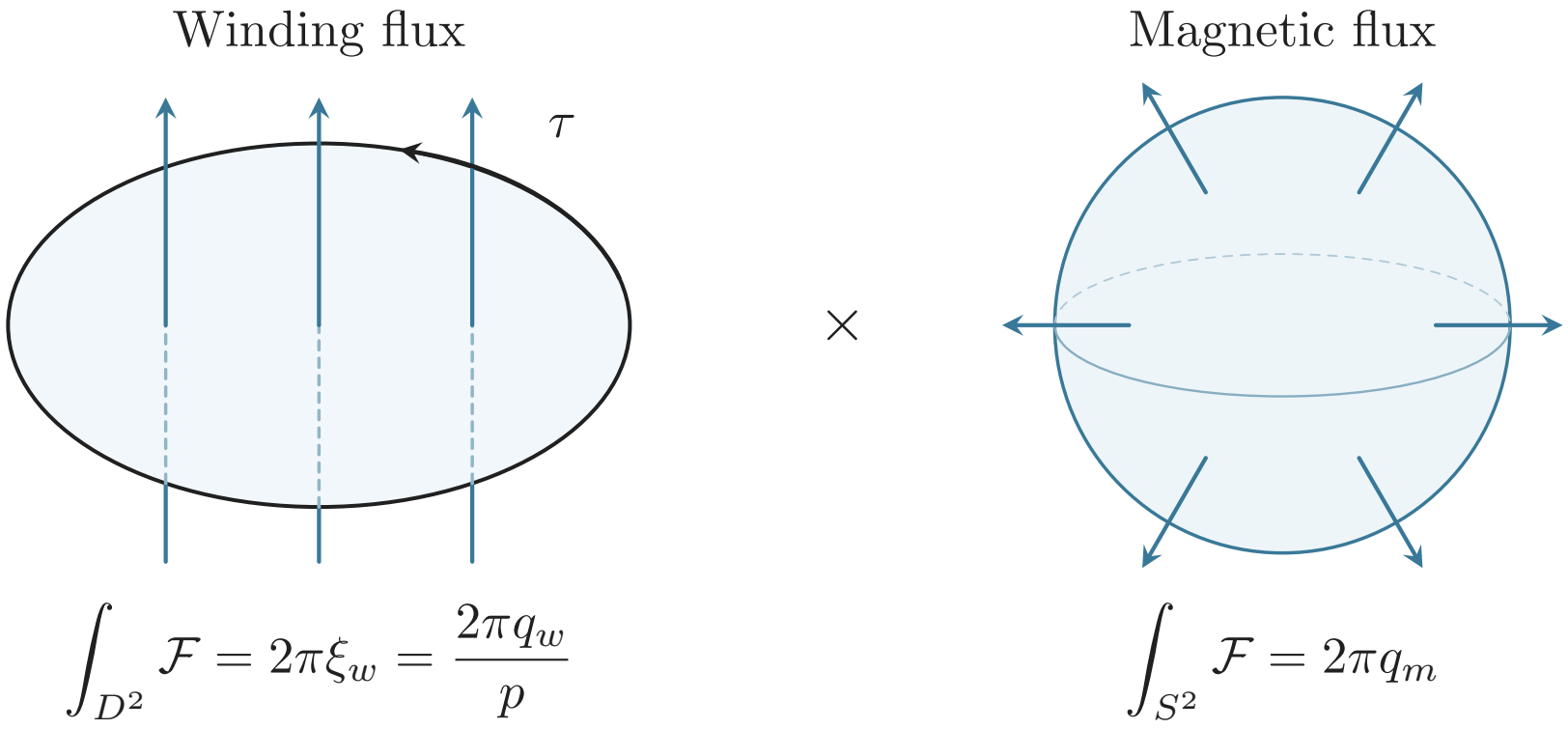

With these fluxes, the IR instanton number can then be defined as the instanton charge carried by the torus-valued fluxes
\begin{equation}\label{eq:instanton-number-decomposed}
    I_\mathrm{IR} = \frac{1}{8\pi^2}\int_{V_E}\mathrm{Tr}\left[\mathcal{F}\wedge\mathcal{F}\right] = \mathrm{Tr}\left[q_m\xi_w\right] = q_m^i K_{ij}\xi_w^j \, ,
\end{equation}
which can generally be non-zero. This flux decomposition of the instanton number is illustrated in Figure~\ref{fig:instanton-number-flux-decomposition}. For the dyon loops we construct in Section~\ref{sec:dyon-loops-in-general}, this product of fluxes gives the full UV instanton number, $I_\mathrm{UV}=I_\mathrm{IR}$.

For example, consider the 't Hooft-Polyakov monopole in the Georgi-Glashow model studied in ref.~\cite{GarciaGarcia:2025uub} where $\mathrm{SU}(2)$ is broken to $\mathrm{U}(1)$ by a Higgs in the adjoint representation. We shall return to this example recurrently in what follows. In a gauge where the adjoint Higgs vacuum expectation value lies along the $\mathbf{\sigma}_3=\mathrm{diag}(1,-1)$ direction everywhere in Euclidean space (sometimes referred to as \textit{string gauge}), take $t = \mathbf{\sigma}_3$ as the generator of the unbroken $\mathrm{U}(1)$ and choose a unit 't Hooft-Polyakov monopole with $q_m=t$. Let $W^+$ denote the upper off-diagonal gauge field in the $2\times 2$ gauge field matrix. Picking $\xi_w = t/2$ turns the monopole loop into a dyon loop and yields the core rotation
\begin{equation}
    g_{q_w}(\tau) = e^{i\tau t/2} = \mathrm{diag}\left(e^{i\tau/2},e^{-i\tau/2}\right) \, ,
\end{equation}
which rotates the $W$ core field $W^+\rightarrow e^{i\tau} W^+$ because $q_W=2$. As the coordinate $\tau$ runs from $0$ to $2\pi$, we see that the $W^+$ phase winds once, while the Higgs is unchanged since it points in the direction $t$. The rotation has gone halfway around the gauge $\mathrm{U}(1)$, but its endpoint $-\mathbf{1}$ returns all fields in the core to their original configuration, hence this is an allowed choice of $\xi_w$. The magnetic monopole supplies $2\pi t$ of flux through the two-sphere $S^2$, and the half-winding supplies $\pi t$ through the disk $D^2$. Their pairing in eq.~\eqref{eq:instanton-number-decomposed} gives exactly $I_\mathrm{IR}=I_{V_E}=\mathrm{Tr}[t^2]/2=1$. Reversing the winding would give $I_\mathrm{IR}=-1$. Hence, Georgi-Glashow dyon loops can carry instanton numbers via their IR fluxes, showing how the explicit dyon loop in ref.~\cite{GarciaGarcia:2025uub} fits into the general flux decomposition described here.

The appearance of a non-zero instanton number has a particularly nice interpretation from the point of view of flux cohomology. $H^2(S^4;\mathbb{Z})=0$, so a smooth Abelian field has zero flux through every closed two-surface embedded in $S^4$. Once we remove a tube around the monopole loop, however, the sphere linking with the tube supports a magnetic flux. Its field strength $\mathcal{F}_{S^2}$ represents the generator of $H^2(V_E;\mathbb{Z})$ in the exterior $V_E=D^2\times S^2$. The winding flux threads the disk $D^2$, whose rim lies on the boundary $Y=\partial V_E = -\partial V_I = S^2\times S^1$. The disk field strength $\mathcal{F}_{D^2}$ represents the generator of the \textit{relative} cohomology group $H^2(V_E,Y;\mathbb{Z})$.\footnote{Recall that ordinary de Rham cohomology identifies two field strengths that differ by an exact form $\dd a$. While adding such a term leaves the flux through a closed surface unchanged, it shifts the flux through $D^2$ by $\int_{\partial D^2}a$, which need not vanish. In relative cohomology, we instead mod out by exact forms $\dd a$ where $a$ vanishes when restricted to the boundary, ensuring that the flux through $D^2$ is independent of the choice of representative of the cohomology.} The instanton number comes from the pairing of winding and magnetic flux---in flux cohomology language, it is characterized by the product
\begin{equation}
    H^2(V_E;\mathbb{Z})\otimes_{\mathbb{Z}}H^2(V_E,Y;\mathbb{Z})\overset{\smile}{\rightarrow} H^4(V_E, Y; \mathbb{Z}) \cong \mathbb{Z}\, ,
\end{equation}
where $\smile$ denotes a cup product. With our normalization of $\mathcal{F}_{S^2}$ and $\mathcal{F}_{D^2}$, this pairing gives unity when evaluated on $V_E$, leaving precisely the factor $\mathrm{Tr}[q_m\xi_w]$ in eq.~\eqref{eq:instanton-number-decomposed}. This shows---from basic topological considerations---how a dyon loop with charges in a torus subgroup of $H$ can carry instanton number in general. However, we are still a far cry from having constructed an explicit dyon loop field configuration with a smooth $G$-gauge field and Higgs field everywhere on $S^4$. Constructing such a configuration and showing that it has non-zero instanton number and finite action is our goal for the next section.
\section{How to Build a Dyon Loop}
\label{sec:dyon-loops-in-general}

In this section, we provide a fully general construction of instanton number carrying dyon loop field configurations in Euclidean $\mathbb{R}^4$ (or equivalently, in $S^4$). As shown in Appendix~\ref{app:monopole-homotopy-implies-instanton}
\begin{equation}
    \pi_2(G/H)\neq 0 \quad\Rightarrow\quad
    \pi_3(G)\cong\mathbb Z^r \, ,
\end{equation}
where $r>0$. Thus, formally, whenever gauge symmetry breaking admits topological monopoles, the UV gauge group also admits non-trivial instanton sectors. We now show explicitly how a dyon loop can reside in such sectors by showing that the loop can carry a nonzero instanton number.

We adopt the general Yang--Mills-Higgs action
\begin{equation}
    S_E  = \int \left[\frac{1}{g^2} \mathrm{Tr}\left[F\wedge\star F\right] + \frac{i\theta}{8\pi^2} \mathrm{Tr}\left[F\wedge F\right] + \frac{1}{2} 
    \mathrm{Tr}\left[D\Phi \wedge\star (D\Phi)^\dagger\right] + V(\Phi)\star 1\right] \, ,
    \label{eq:yang-mills-higgs-action}
\end{equation}
where $F=\dd A- i A\wedge A$ is the Yang-Mills field strength for the gauge field $A$ defined over some compact, connected Lie group $G$, and where $\Phi$ is a Higgs field, possibly a multiplet of scalars, in a finite-dimensional linear representation of $G$ with potential $V(\Phi)$ that spontaneously breaks $G$ to some subgroup $H\subset G$. $D\Phi = \dd\Phi - i A\cdot \Phi$ is a $G$-covariant derivative. Note that we have normalized the gauge field so that the inverse squared gauge coupling $1/g^2$ appears in front of the kinetic term, and we have allowed for a non-zero Yang-Mills vacuum angle $\theta$.\footnote{A $\theta$ term will change the weight of each dyon loop field configuration in the path integral, but is otherwise not important to the construction that follows in this section. It is, however, important as soon as physical effects are derived from these configurations, such as in ref.~\cite{Fan:2021ntg}.} We have also limited ourselves to a simple UV gauge group $G$ with a single gauge coupling $g$, but the construction to follow generalizes straightforwardly to products of simple groups.

\subsection{From Gauge Group Topology to a General Monopole Configuration}
We begin by constructing a (non-dyonic) monopole loop---we shall turn it into a dyon loop later by winding its core. Let us specify the behavior of each of the fields in~\eqref{eq:yang-mills-higgs-action} for a monopole loop field configuration. Choose a reference vacuum value $\Phi_0$ for the Higgs field. The stabilizer of this value picks out the unbroken gauge group of the theory
\begin{equation}
    H = \mathrm{Stab}_G(\Phi_0) = \left\{g\in G\;\vert\; g\cdot \Phi_0 = \Phi_0\right\} \, .
\end{equation}
To construct a monopole loop, we first choose a closed curve $\gamma$ in Euclidean $S^4$ to serve as the monopole worldline. Pick an arbitrary point $p\in\gamma$ and consider a two-sphere $S^2_p$ linking the monopole worldline, which we may think of as the boundary of a small three-ball centered at $p$ and transverse to $\gamma$. For now, we shall content ourselves with specifying the gauge and Higgs fields on this two-sphere, which we may think of as the monopole core boundary, and in its immediate vicinity, leaving the task of filling in the rest of $S^4$ for later. Outside the monopole core, the Higgs field is locally gauge equivalent to its vacuum value $\Phi_0$. As we approach $\gamma$, we allow $\Phi$ to depart from its vacuum value.\footnote{The size of the core is set by the masses of the Higgs and gauge fields.} However, letting the Higgs leave its vacuum gauge orbit near a worldline $\gamma$ is not enough to turn that worldline into that of a monopole. To do this, we must also imbue the gauge field with a point-like magnetic charge visible to the IR gauge field. Consider the maximal torus $T^k\subset H$. We are interested in the cocharacters of this torus: maps $g:U(1)\rightarrow T^k$. These maps fall into topologically distinct classes characterized by the number of times each circle in $T^k$ is wound. A general representative may be written
\begin{equation}
    g_{q_m}(\varphi) = e^{i\varphi q_m}\, ,
\label{eq:magnetic-transition-function}
\end{equation}
where $\varphi\in[0,2\pi)$ and $q_m = q_m^i t_i$ with $t_i$ an integral basis for $T^k$ and $q_m^i\in\mathbb{Z}$ as in Section~\ref{sec:instanton-as-flux-product}. Here, $\varphi$ is an arbitrary angle, but we shall soon employ $g_{q_m}$ as an equatorial transition function on $S^2_p$, hence we may think of $\varphi$ as the azimuthal angle of the two-sphere~\cite{Goddard:1976qe}. For a particular choice of transition function to admit a smooth UV monopole core, the loop it defines must be contractible in $G$. For a topological monopole, its topological class must therefore be a nonzero element of
\begin{equation}
    \pi_2(G/H) \cong \mathrm{ker}\left[\pi_1(H)\longrightarrow \pi_1(G)\right] \, .
\end{equation}
Stated differently, every element of $\pi_1(H)$ can be represented by a cocharacter of $T^k$, but we restrict our attention to the elements that map trivially to $\pi_1(G)$. This condition distinguishes finite energy UV-complete monopoles from singular infinite energy Dirac monopoles in the theory.
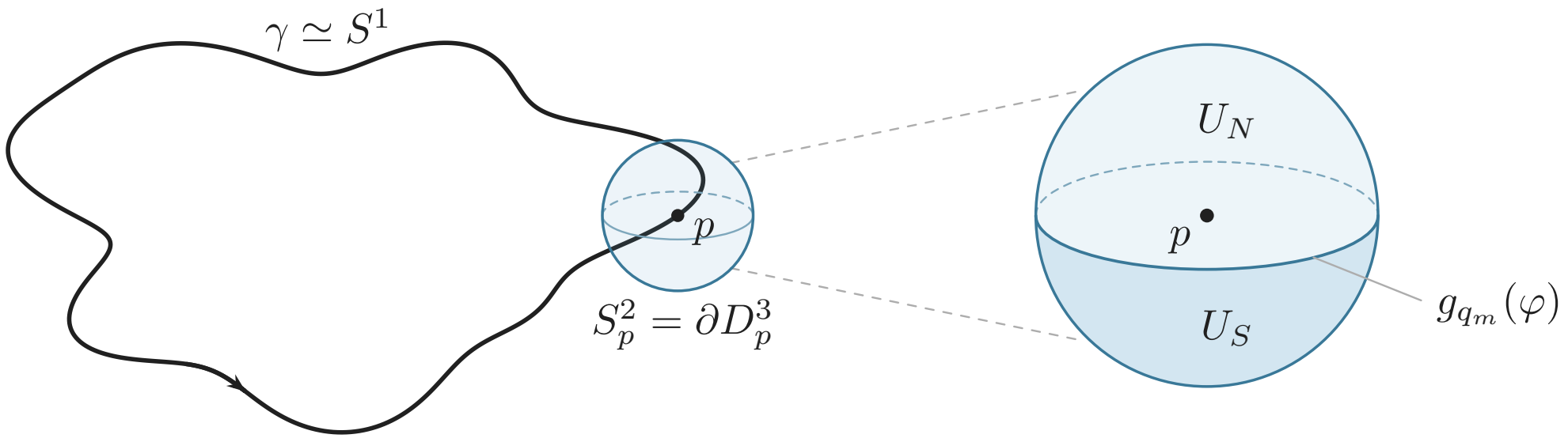
\begin{figure}
\centering
\begin{tikzpicture}[x=1cm,y=1cm,line cap=round,line join=round,
  font=\small,>=Stealth]
\definecolor{linkink}{HTML}{202020}
\definecolor{linkblue}{HTML}{69A9CF}
\definecolor{linkedge}{HTML}{397898}
\tikzset{
  link worldline/.style={linkink,line width=1.05pt},
  link edge/.style={linkedge,line width=.65pt},
  link guide/.style={black!32,line width=.45pt},
  link back/.style={linkedge!65,line width=.45pt,
    dash pattern=on 1.8pt off 1.6pt},
  every node/.style={text=linkink,inner sep=2pt}}

\def\linkCurve{plot[domain=0:360,samples=260,smooth,variable=\t]
  ({3.0+2.52*(1+.14*sin(3*\t+30)+.08*cos(5*\t)+.085*sin(7*\t))*cos(\t)},
   {2.20+1.50*(1+.14*sin(3*\t+30)+.08*cos(5*\t)+.085*sin(7*\t))*sin(\t)}) -- cycle}
\coordinate (linkp) at (5.898,2.20);
\draw[link guide,dash pattern=on 2pt off 2.3pt]
  (6.34,2.64)--(9.25,3.24);
\draw[link guide,dash pattern=on 2pt off 2.3pt]
  (6.34,1.76)--(9.25,1.16);
\draw[link worldline] \linkCurve;
\draw[link worldline,-{Stealth[length=4.5pt,width=3.4pt]}]
  plot[domain=240:254,samples=18,smooth,variable=\t]
  ({3.0+2.52*(1+.14*sin(3*\t+30)+.08*cos(5*\t)+.085*sin(7*\t))*cos(\t)},
   {2.20+1.50*(1+.14*sin(3*\t+30)+.08*cos(5*\t)+.085*sin(7*\t))*sin(\t)});
\begin{scope}[shift={(linkp)}]
  \fill[linkblue,opacity=.12] (0,0) circle (.63);
  \draw[link back] (-.63,0)
    arc[start angle=180,end angle=0,x radius=.63,y radius=.20];
  \draw[linkedge!65,line width=.45pt] (-.63,0)
    arc[start angle=180,end angle=360,x radius=.63,y radius=.20];
  \draw[link edge] (0,0) circle (.63);
  \fill[linkink] (0,0) circle (1.55pt);
\end{scope}
\node[anchor=south west] at (5.10,1.00) {$S^2_p=\partial D^3_p$};
\node[anchor=north west] at (5.95,2.25) {$p$};
\node[anchor=south] at (2.98,3.50) {$\gamma\simeq S^1$};

\begin{scope}[shift={(10.32,2.20)}]
  \def\linkR{1.43}
  \fill[linkblue!12] (0,0) circle (\linkR);
  \path[fill=linkblue!29]
    (-\linkR,0)
    arc[start angle=180,end angle=360,radius=\linkR]
    arc[start angle=0,end angle=-180,x radius=\linkR,y radius=.45]
    -- cycle;
  \begin{scope}
    \clip (0,0) circle (\linkR);
  \end{scope}
  \draw[link back] (-\linkR,0)
    arc[start angle=180,end angle=0,x radius=\linkR,y radius=.45];
  \draw[linkedge,line width=.7pt] (-\linkR,0)
    arc[start angle=180,end angle=360,x radius=\linkR,y radius=.45];
  \draw[link edge] (0,0) circle (\linkR);
  \fill[linkink] (0,0) circle (1.65pt);
  \node[anchor=north east] at (-.06,-.02) {$p$};
  \node at (.17,.79) {$U_N$};
  \node at (.17,-.94) {$U_S$};
  \draw[link guide] (.89,-.35)--(1.79,-.71);
  \node[anchor=west] at (1.84,-.74) {$g_{q_m}(\varphi)$};
\end{scope}
\path[use as bounding box] (.05,-.16) rectangle (13.72,4.65);
\end{tikzpicture}
\caption{A monopole loop embedded in Euclidean $\mathbb{R}^4$. The loop is defined to be a one-dimensional line $\gamma$. Picking any point $p$ on $\gamma$, the associated linking $2$-sphere $S^2_p$, itself the boundary of a $3$-disk $D^3_p$, can be covered by two patches $U_N$ and $U_S$ covering the whole $S^2_p$ except the south and north pole, respectively. A charge $q_m$ monopole can be described by a gauge field on $S^2_p$ that is discontinuous across the equator, with the discontinuity being characterized by the gauge transformation $g_{q_m}$ given by eq.~\eqref{eq:magnetic-transition-function}, which is a cocharacter of the maximal torus of the IR gauge group $H$.}
\label{fig:monopole-loop-topology}
\end{figure}

Let us explicitly make contact with the gauge field in eq.~\eqref{eq:yang-mills-higgs-action}. Cover $S^2_p$ by two charts $U_N$ and $U_S$, covering all of $S^2_p$ except the south pole and north pole, respectively, and define Abelian gauge fields
\begin{equation}
    a_N = \frac{1-\cos\theta}{2}\dd\varphi \, , \hspace{10mm} a_S = - \frac{1+\cos\theta}{2}\dd\varphi\, ,
\end{equation}
on $U_N$ and $U_S$, respectively. Note that these two Abelian gauge fields both have the same associated field strength
\begin{equation}
    f=\dd a_N=\dd a_S
     =\frac12\sin\theta\,\dd\theta\wedge\dd\varphi \, ,
    \hspace{10mm}
    \int_{S^2_p}f=2\pi \, .
\end{equation}
This field strength carries one unit of magnetic charge, made manifest by $2\pi$ magnetic flux flowing through $S^2_p$. This setup is depicted in Figure~\ref{fig:monopole-loop-topology}. We use these Abelian fields as building blocks to construct our full magnetically charged torus gauge field $\mathcal{A}$ by writing $\mathcal{A}_a=q_m a_a$. Note that this field is also defined patchwise. It parameterizes exactly all the magnetic fluxes residing in the maximal torus $T^k\subset H$. The relation between the two patches is given by
\begin{equation}
    \mathcal{A}_N = (\mathcal{A}_S)^{g_{q_m}} \, \hspace{5mm} \mathcal{A}_N-\mathcal{A}_S = -i\dd g_{q_m}g^{-1}_{q_m} = q_m \dd\varphi \, , \hspace{5mm}  g_{q_m}\cdot \Phi_0 = \Phi_0 \, ,
\label{eq:equatorial-discontinuety}
\end{equation}
on $U_N\cap U_S$. That is, the cocharacter $g_{q_m}$ serves as the \textit{transition function} for our monopole.\footnote{The superscript $g_{q_m}$ should be understood as the gauge transformation $g_{q_m}$ applied to $\mathcal{A}_S$.} In this description of the torus gauge fields, the non-trivial magnetic charge of the monopole is manifest from the transition function $g_{q_m}$. We have successfully constructed a monopole loop configuration where the torus gauge field is defined patchwise---equivalently, if we kept only one patch, we would find a Dirac string, hence we refer to the fields $\mathcal{A}_N$ and $\mathcal{A}_S$ as defining the monopole loop in \textit{string gauge}.

Now that we have a torus-valued gauge field configuration carrying magnetic flux, the next step is to embed this gauge field into the full Yang-Mills $G$-gauge field $A$ and describe how $\mathcal{A}_a$ can ``unwind'' in the sense that the patchwise description of the gauge field can be turned into a smooth $G$-gauge field described on a single patch by a $G$-gauge transformation. We do this by picking gauge transformations $u_a : U_a\rightarrow G$ acting on $\mathcal{A}_a$ with the property
\begin{equation}\label{eq:north-south-overlap-condition}
    u_S = u_N g_{q_m} \, ,
\end{equation}
on $ U_N\cap U_S$. Applying this transformation to the gauge and Higgs fields yields
\begin{equation}
    A_m = (\mathcal{A}_a)^{u_a} = (q_m a_a)^{u_a}\, , \hspace{10mm} \Phi_m = u_a\cdot \Phi_0 \, ,
\label{eq:smooth-yang-mills-monopole-field}
\end{equation}
with $(A_m,\Phi_m)$ being described on a single patch, meaning $(A_m,\Phi_m)$ are globally smooth on $S^2_p$. To see why such $u_N$ and $u_S$ exist, recall that the magnetic transition function $e^{i\varphi q_m}$ is contractible in $G$. We may therefore choose $u_S$ to equal $e^{i\varphi q_m}$ throughout the northern hemisphere (excluding the north pole) and smoothly contract it to the identity as we move toward the south pole. On $U_N\cap U_S$, we then simply define $u_N=u_S e^{-i\varphi q_m}$. Since $u_N$ is identically the identity throughout the punctured northern hemisphere, it extends smoothly over the north pole. Thus, we have constructed smooth $u_N$ and $u_S$ satisfying eq.~\eqref{eq:north-south-overlap-condition} everywhere on their overlap. In the resultant smooth gauge, the non-Abelian gauge field does not manifestly carry the non-trivial topology that gives rise to the monopole. This is instead carried by the Higgs field $\Phi_m$. In particular, its orientation varies over the $S^2_p$ and represents the non-trivial topology of the monopole. So what was a non-trivial magnetic transition function in the gauge field has become a non-trivial Higgs orientation instead. For example, for the $\mathrm{SU}(2)\rightarrow \mathrm{U}(1)$ example discussed in Section~\ref{sec:instanton-as-flux-product} and in ref.~\cite{GarciaGarcia:2025uub}, these maps take the dyon loop field configuration from a gauge where the gauge field is defined patchwise and the Higgs field points along $\sigma^3$ everywhere in space to a gauge where the gauge field has no Dirac string but the Higgs field has non-trivial topology in the form of a twisted hedgehog configuration. Hence, in the Georgi-Glashow model, smooth gauge is sometimes referred to as \textit{hedgehog gauge}.

Having specified the monopole field configuration on $S^2_p$, we shall now see how to turn the monopole loop into a dyon loop.

\subsection{From Monopole Loop to Dyon Loop}\label{sec:from-monopole-to-dyon}
This accounts for the magnetic monopole part of the dyon loop field configuration. Next, we want to impart onto the closed monopole worldline a non-trivial winding that turns the monopole loop into a dyon loop.

\begin{figure}[htbp]
\centering
\begin{tikzpicture}[
  x=1cm,y=1cm,
  line cap=round,line join=round,
  font=\small
]
\definecolor{transink}{HTML}{202020}
\definecolor{transblue}{HTML}{69A9CF}
\definecolor{transedge}{HTML}{397898}
\tikzset{
  every node/.style={text=transink,inner sep=2pt},
  transguide/.style={draw=transink!32,line width=.45pt},
  transback/.style={draw=transedge!40,line width=.35pt,
    dash pattern=on 1.8pt off 1.6pt}
}

\begin{scope}[xshift=-.58cm]
  \node at (3.00,4.68)
    {(a) Local $\mathbb{R}^3$ slice around $p\in\gamma$};

  \begin{scope}[shift={(2.36,2.02)}]
    \def\transR{1.43}
    \fill[transblue!12] (0,0) circle (\transR);
    \draw[transedge,line width=.65pt]
      (0,0) circle (\transR);

    \draw[transback] (-\transR,0)
      arc[start angle=180,end angle=0,
          x radius=\transR,y radius=.45];
    \draw[transedge!45,line width=.35pt]
      (-\transR,0)
      arc[start angle=180,end angle=360,
          x radius=\transR,y radius=.45];

    \fill[transink] (0,0) circle (1.65pt);
    \node[anchor=north east] at (-.06,-.02) {$p$};
    \node at (.10,.76) {$V_I$};
    \node at (.10,-.94) {$D^3_p$};
    \coordinate (transMatching) at (45:\transR);
  \end{scope}

  \draw[black!38,line width=.45pt]
    (transMatching)--(4.03,3.60);
  \node[anchor=west] at (4.08,3.64) {$K(x,\tau_0$};
  \node at (4.93,1.94) {$V_E$};
  \node at (2.36,.16) {$S^2_p=\partial D^3_p$};
\end{scope}

\begin{scope}[xshift=7.05cm]
  \node at (3.60,4.68) {(b) Decomposition of $S^4$ into $\left(S^1\times D^3\right) \cup_{S^1\times S^2}\left(D^2\times S^2\right)$};

  \fill[transblue!19] (0,.76) rectangle (3.6,.95);
  \fill[transblue!7] (3.6,.76) rectangle (7.2,.95);
  \draw[transedge,line width=.7pt] (0,.76)--(7.2,.76);
  \foreach \xx in {0,3.6,7.2}{
    \draw[transink,line width=.65pt] (\xx,.66)--(\xx,1.05);
  }
  \draw[transguide,dashed] (0,1.09)--(0,3.13);
  \draw[transguide,dashed] (3.6,1.09)--(3.6,2.97);
  \draw[transguide,dashed] (7.2,1.09)--(7.2,2.95);

  \draw[transink,line width=.85pt]
    (0,3.37) ellipse[x radius=.40,y radius=.15];
  \node at (0,4.02) {$\gamma\simeq S^1$};

  \draw[transink,line width=.85pt]
    (3.04,3.37) ellipse[x radius=.32,y radius=.12];
  \node at (3.60,3.37) {$\times$};
  \begin{scope}[shift={(4.16,3.37)}]
    \fill[transblue!12] (0,0) circle (.32);
    \draw[transedge,line width=.65pt] (0,0) circle (.32);
    \draw[transback] (-.32,0)
      arc[start angle=180,end angle=0,x radius=.32,y radius=.10];
    \draw[transedge!45,line width=.35pt] (-.32,0)
      arc[start angle=180,end angle=360,x radius=.32,y radius=.10];
  \end{scope}
  \node at (3.60,4.02) {$Y=S^1\times S^2$};

  \begin{scope}[shift={(7.20,3.37)}]
    \fill[transblue!12] (0,0) circle (.40);
    \draw[transedge,line width=.65pt] (0,0) circle (.40);
    \draw[transback] (-.40,0)
      arc[start angle=180,end angle=0,x radius=.40,y radius=.125];
    \draw[transedge!45,line width=.35pt] (-.40,0)
      arc[start angle=180,end angle=360,x radius=.40,y radius=.125];
  \end{scope}
  \node at (7.20,4.02) {$S^2$};

  \node[align=center] at (1.8,2.40)
    {$V_I=S^1\times D^3$\\[3pt]\footnotesize $(\tau,r_I,\widehat x)$};
  \node[align=center] at (5.4,2.40)
    {$V_E=D^2\times S^2$\\[3pt]\footnotesize $(r_E,\tau,\widehat x)$};
  \draw[->,transedge,line width=.65pt] (.28,1.40)--(3.32,1.40);
  \draw[->,transedge,line width=.65pt] (6.92,1.40)--(3.88,1.40);
  \node[above,text=transedge] at (1.8,1.48) {$r_I$};
  \node[above,text=transedge] at (5.4,1.48) {$r_E$};
  \node[below] at (0,.50) {$\alpha = 0$};
  \node[below] at (3.6,.50) {$\alpha = \pi/4$};
  \node[below] at (7.2,.50) {$\alpha = \pi/2$};
  \node[align=center,anchor=north] at (0,-.13)
    {$r_I=0$\\[3pt]\footnotesize $S^2$ shrinks};
  \node[align=center,anchor=north] at (3.6,-.13)
    {$r_I=r_E=1$\\[3pt]$K(x,\tau)$};
  \node[align=center,anchor=north] at (7.2,-.13)
    {$r_E=0$\\[3pt]\footnotesize $S^1$ shrinks};
\end{scope}
\end{tikzpicture}

\caption{Two depictions of the decomposition of the dyon loop field configuration into the interior $V_I$ and exterior $V_E$ regions. (a) A local $\mathbb{R}^3$ slice at a point $p=x(\tau_0)$ along the worldline. Here, the region $V_I$ is the three-ball $D_p^3$ with boundary $\partial D_p^3 = S^2_p$. The region $V_E$ is the exterior of the ball. The map $K(x,\tau_0)$ given by eq.~\eqref{eq:K-transition-function} specifies the gauge field transition between the two regions as one transitions from the core gauge to the exterior gauge. (b) The decomposition $S^4 = \left(S^1\times D^3\right) \cup_{S^1\times S^2}\left(D^2\times S^2\right)$ described by the unit 4-sphere in $\mathbb{C}\times \mathbb{R}^3$ parameterized by $(z,x)=\left(\cos\alpha\,e^{i\tau},\sin\alpha\,\hat{x}\right)$ where $\alpha\in[0,\pi/2]$, $\tau\in[0,2\pi)$, and $\hat{x}\in S^2$. The $D^3$ is a unit-ball parameterized by $r_I\hat{x}$ where $r_I=\sqrt{2}\sin\alpha \in [0,1]$ while the $D^2$ is unit-disk parameterized by $r_E e^{i\tau}$ with $r_E = \sqrt{2}\cos\alpha\in[0,1]$. The transition function $K(x,\tau)$ specifies the discontinuity in the gauge field at the surface $Y=S^2\times S^1$ at $r_E=r_I=1$ (or equivalently at $\alpha=\pi/4$).}
\label{fig:core-exterior-decomposition}
\end{figure}
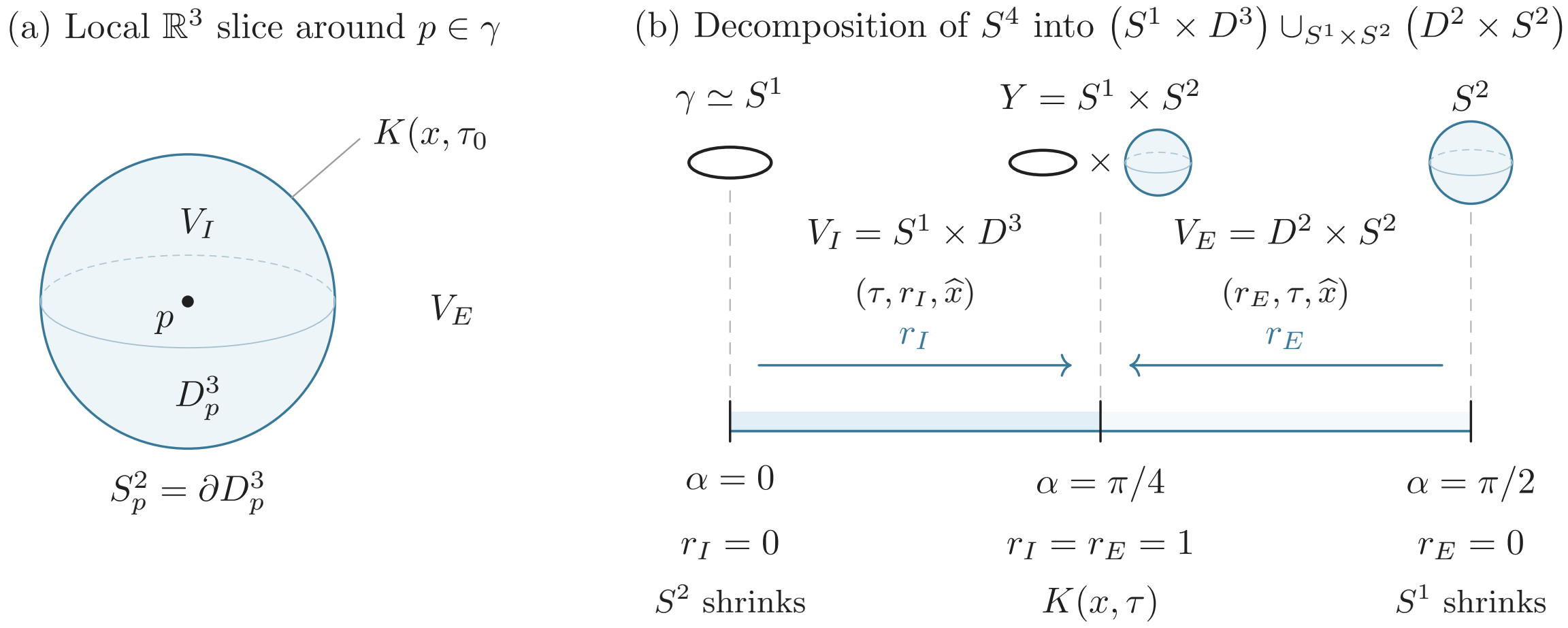

As in Section~\ref{sec:instanton-as-flux-product}, we will do this by decomposing $S^4$ into a tubular region which we call $V_I$ for ``interior", acting as a thickened version of the monopole worldline, and a complementary region we call $V_E$ for ``exterior"~\cite{Wang:2016qhf}
\begin{equation}\label{eq:S4-gluing}
    S^4 =
    \underbrace{\left(S^1\times D^3\right)}_{V_I}
    \cup_{S^1\times S^2}
    \underbrace{\left(D^2\times S^2\right)}_{V_E}
    \, .
\end{equation}
A convenient way to parameterize this decomposition is to realize $S^4$ as the unit hypersphere in $\mathbb{C}\times\mathbb{R}^3$, with
\begin{equation}
    (z,x)=\left(\cos\alpha\,e^{i\tau},\sin\alpha\,\hat{x}\right) \, ,
\end{equation}
where $\alpha\in[0,\pi/2]$, $\tau\in[0,2\pi)$, and $\hat{x}\in S^2$. At $\alpha=0$, the two-sphere shrinks to a point, leaving the $S^1$ that defines the monopole loop. At $\alpha=\pi/2$, the $S^1$ shrinks to a point, leaving a two-sphere that links the monopole loop and through which its magnetic flux can be measured. The regions $0\leq\alpha\leq\pi/4$ and $\pi/4\leq\alpha\leq\pi/2$ are, respectively, $V_I\cong S^1\times D^3$ and $V_E\cong D^2\times S^2$. In $V_I$, $\tau$ parameterizes the $S^1$ while ($\alpha,\hat{x}$) parameterizes the $D^3$. In $V_E$, $(\alpha,\tau)$ parameterizes $D^2$ while $\hat{x}$ parameterizes the $S^2$. The common boundary between $V_E$ and $V_I$ is at $\alpha=\pi/4$ is $Y=S^1\times S^2$, giving the decomposition in eq.~\eqref{eq:S4-gluing}. This geometry is shown in Figure~\ref{fig:core-exterior-decomposition}.

This embedding lets us easily promote the monopole loop to a dyon loop. To do this, choose a path of rotations in $T^k\subset H$
\begin{equation}
    g_{q_w}(\tau) = e^{i\tau q_w/p} = e^{i\tau \xi_w} \, ,
\label{eq:gqw}
\end{equation}
with $q_w= q_w^i t_i$, $q_w^i\in\mathbb Z$ and $p\in\mathbb Z_{>0}$, where the allowed values of $p$ are set by the particular monopole field configuration under consideration, as in Section~\ref{sec:instanton-as-flux-product}. Here, $g_{q_w}(\tau)$ is precisely the same rotation as in Section~\ref{sec:instanton-as-flux-product}. To see which fractional windings are allowed, let $\mathcal C=(A_{\mathrm c},\Phi_{\mathrm c})$ be a smooth static monopole core on $D^3$. In a thin shell just inside its boundary, choose a gauge with vanishing radial gauge field component and take the fields to agree with $(A_m,\Phi_m)$ given by eq.~\eqref{eq:smooth-yang-mills-monopole-field}, independently of the radius. Let $S_{\mathcal C}\subset T^k$ consist of the rotations on the boundary sphere that we can extend smoothly through the core while leaving both $A_{\mathrm c}$ and $\Phi_{\mathrm c}$ unchanged. An allowed twist must satisfy
\begin{equation}
    e^{2\pi i q_w/p}\in S_{\mathcal C} \, .
    \label{eq:allowed-monopole-twist}
\end{equation}
Thus $g_{q_w}$ describes a closed loop in the monopole's orientation orbit $T^k/S_{\mathcal C}$, even when it is not a closed loop in $T^k$: all the fields in the configuration are properly $2\pi$ periodic in $\tau$. In the $\mathrm{SU}(2)\rightarrow \mathrm{U}(1)$ example discussed in Section~\ref{sec:instanton-as-flux-product}, the $W^+$ boson is the field that can potentially cause trouble for periodicity when doing a fractional winding. However, a half turn in the unbroken $\mathrm{U}(1)$ turns the phase of the $W$-boson field through a full $2\pi$ rotation due to the $W^+$ having charge $q_W=2$.

Since the winding rotation $g_{q_w}(\tau)$ introduced in Section~\ref{sec:instanton-as-flux-product} also resides in the maximal torus of $H$, $g_{q_m}$ and $g_{q_w}$ automatically commute. Applying $g_{q_w}$ to the torus-valued patchwise gauge field~\eqref{eq:equatorial-discontinuety} (or, equivalently, to the torus gauge field in string gauge) yields
\begin{equation}
    \tilde{\mathcal{A}}_a = (q_m a_a)^{g_{q_w}} = \mathcal{A}_a + \frac{q_w}{p} \dd\tau = \mathcal{A}_a + \xi_w \dd\tau\, , \hspace{5mm} g_{q_w}\cdot \Phi_0 = \Phi_0 \, .
\label{eq:wound-cartan-dyon-loop}
\end{equation}
That is, we have endowed the torus-valued gauge field with a constant $\dd\tau$ component. Notice that the resulting gauge field is $2\pi$-periodic in $\tau$ for any $\xi_w$, even when the rotation $g_{q_w}$ itself is not. Going to smooth gauge, this same rotation takes the form
\begin{equation}
    U_\tau(x)=u_a(x)g_{q_w}(\tau)u_a(x)^{-1}
    =u_a(x)e^{i\tau q_w/p}u_a(x)^{-1} \, .
\end{equation}
We shall use this rotation to specify the gauge field configuration on the exterior side of the boundary between $V_I$ and $V_E$. To simplify our notation, write $U_\tau = e^{i\tau N(x)}$ with
\begin{equation}\label{eq:N-equation}
    N(x) = u_a(x)\frac{q_w}{p}u_a(x)^{-1} \, .
\end{equation}
Note that the two patches give the same expression for $N(x)$ since $q_w$ commutes with the magnetic transition function $g_{q_m}$. Near the boundary $Y=S^2\times S^1$, the exterior fields are now $(A_m+N\dd\tau,\Phi_m)$, while in the original gauge for the monopole core the interior fields are $(A_m,\Phi_m)$. We shall see how this ``twist'' gives rise to a winding flux when we extend the fields into the rest of $V_E$ in the next subsection.

Recall that in constructing the magnetic monopole in the previous subsection, we specified the gauge field on two patches of $S^2_p$, relating the two descriptions by a transition function. We are now faced with a similar situation. We have specified the gauge fields separately on either side of $Y$ and must ensure that they describe a single smooth gauge field configuration on $S^4$. To do so, we must relate the two descriptions by a smooth, single-valued transition function on $Y=S^1\times S^2$. For $p=1$, we may simply take $U_\tau$ itself to be this transition function since $U_\tau$ returns to the identity after one turn around the loop. But what about the half turn in the $\mathrm{SU}(2)\rightarrow\mathrm{U}(1)$ example? In that case, $U_{2\pi}=-\mathbf{1}$, so while the fields on either side of $Y$ are $2\pi$-periodic in $\tau$, the gauge rotation relating them is not. Let us therefore also perform a gauge rotation $V_\tau:D^3\rightarrow G$ on the monopole core side of the boundary as we go around the loop. It is now the relative rotation between the gauge transformed interior and exterior fields that must be $2\pi$-periodic in $\tau$. One might wonder whether we could simply choose $V_\tau$ to agree with $U_\tau$ on $S^2$ for all $\tau$. If we could do so while ensuring that the core fields return to themselves after one turn around the loop, the interior and exterior fields would fit together in a single smooth gauge on all of $S^4$, in which case the instanton number would vanish. We may, however, have the two rotations agree on $S^2$ at the beginning and end of the loop. In fact, it is here that our criterion for an allowed winding in eq.~\eqref{eq:allowed-monopole-twist} comes into play. Recall that we required precisely that $U_{2\pi}$ corresponds to a gauge rotation of the monopole core that leaves the core fields unchanged. We may thus take $V_0=\mathbf{1}$ and choose $V_{2\pi}$ such that
\begin{equation}\label{eq:V_tau-conditions}
    V_{2\pi}|_{S^2}=U_{2\pi} \, , \hspace{5mm}
    (A_{\mathrm c},\Phi_{\mathrm c})^{V_{2\pi}}
    =(A_{\mathrm c},\Phi_{\mathrm c}) \, .
\end{equation}
Since $D^3$ is contractible and $G$ is connected, we may smoothly interpolate between $\mathbf{1}$ and $V_{2\pi}$ everywhere in the interior. Importantly, we are free to do so since we have left the boundary values of $V_\tau$ unspecified at intermediate values of $\tau$---had we required $V_\tau|_{S^2}=U_\tau$ throughout the interpolation, this would not have been possible for a loop carrying nonzero instanton number. To go from the interior fields to the exterior fields on $S^2$, we must now first undo the rotation $V_\tau|_{S^2}$ and then apply $U_\tau$. Hence, the transition function is
\begin{equation}\label{eq:K-transition-function}
    K(x,\tau) = U_\tau(x)(V_\tau|_{S^2}(x))^{-1} \, ,
\end{equation}
which satisfies $K(x,0)=K(x,2\pi)=\mathbf{1}$ as desired.\footnote{Choosing $V_\tau$ to be constant near each endpoint ensures that $K$ is also smooth across $\tau=0\sim 2\pi$.} The fields match across $Y=S^2\times S^1$ as
\begin{equation}
\begin{aligned}
    (A_{V_I}|_Y)^K
    &= (A_m)^{K V_\tau|_{S^2}}
    = (A_m)^{U_\tau}
    = A_m+N\dd\tau
    = A_{V_E}|_Y \, , \\
    K\cdot(\Phi_{V_I}|_Y)
    &= (K V_\tau|_{S^2})\cdot\Phi_m
    = U_\tau\cdot\Phi_m
    = \Phi_m
    = \Phi_{V_E}|_Y \, .
\end{aligned}
\end{equation}

As a concrete example, let us return to the $\mathrm{SU}(2)\rightarrow \mathrm{U}(1)$ dyon of Section~\ref{sec:instanton-as-flux-product}, with $q_m=t=\sigma_3$ and $\xi_w=q_w/p=t/2$. Here, the job of $u_a(x)$ is to take the Higgs with a fixed direction $t$ in string gauge to a hedgehog configuration in the northern and southern hemisphere for $a=N$ and $a=S$, respectively. In polar coordinates $(\theta,\varphi)$ on $S^2$, one choice for these functions is
\begin{equation}
    u_N = \begin{pmatrix}
        \sin(\theta/2)e^{-i\varphi} & \cos(\theta/2) \\
        -\cos(\theta/2) & \sin(\theta/2)e^{i\varphi} 
    \end{pmatrix} \, , \hspace{5mm} 
    u_S = \begin{pmatrix}
        \sin(\theta/2) & \cos(\theta/2)e^{-i\varphi} \\
        -\cos(\theta/2)e^{i\varphi} & \sin(\theta/2)
    \end{pmatrix} 
    \, .
\end{equation}
The first matrix is smooth at the north pole and the second at the south pole. It is easy to check that they indeed obey $u_S=u_N e^{i\varphi t}$ as mandated by eq.~\eqref{eq:north-south-overlap-condition}. Recall that in string gauge, the winding rotation was simply $g_{q_w}(\tau)=e^{i\tau t/2}$. Since $u_a t u_a^{-1}=-\hat{x}\cdot\boldsymbol{\sigma}$ on either patch, in smooth gauge this becomes $U_\tau(\hat{x})=e^{-i\tau\hat{x}\cdot\boldsymbol{\sigma}/2}$, a rotation about the local Higgs direction at each point on the sphere. What should we then pick for $V_\tau$? A particularly simple choice is $V_\tau=e^{i\tau t/2}$, a rotation about the fixed $t$-direction everywhere inside the monopole core. Indeed, after one turn around the loop, $U_{2\pi}=V_{2\pi}=-\mathbf{1}$, which leaves both the gauge and adjoint Higgs fields unchanged. At intermediate values of $\tau$, however, the two rotations generally differ. The transition function on $S^1\times S^2$ is then
\begin{equation}
    K(x,\tau) = \underbrace{e^{-i\tau \hat{x}\cdot \mathbf{\sigma}/2}}_{U_\tau}\underbrace{e^{-i\tau t/2}}_{V_\tau^{-1}} \, ,
\end{equation}
which specifies how to go from the core to exterior field profiles for a dyon loop in the Georgi-Glashow model.\footnote{Our choice of gauge places the transition function $K$ on the boundary of the tube. We could instead work in a single smooth gauge on $\mathbb{R}^4$, in which case the same winding would appear at infinity. However, on the compactified $S^4$, a nonzero instanton number requires a nontrivial transition between gauge patches \textit{somewhere}---in the canonical BPST instanton solution, we usually just push that patching off to infinity.}

\subsection{Filling in all of $S^4$}
We have now fully specified the topology of the dyon loop in the region near $Y=S^2\times S^1$ that acts as a boundary between $V_I$ and $V_E$, which we shall see gives rise to an instanton number. What remains is to describe how the gauge fields look away from this boundary---in particular, we need to show that there is not hidden topological information elsewhere that could change the instanton number calculation, and that the fields are free of (physical) singularities that would make the action of the dyon loop field configurations infinite.

To address this, we begin by looking at the exterior region $V_E=D^2\times S^2$. Recall that $A_m$, $\Phi_m$, and $N$ were all defined on $S^2$ and hence depend only on the angular coordinates $(\theta,\varphi)$, with $A_m$ having only $\dd\theta$ and $\dd\varphi$ components. At each point of the $D^2$, we simply place the same configuration of these fields on the associated $S^2$. It remains to extend the winding component $N\dd\tau$ smoothly over the point where the $\tau$ circle shrinks. Pick polar disk coordinates $(r_E,\tau)$, with $0\leq r_E \leq 1$, and a smooth function $f(r_E)$ with the following boundary conditions
\begin{equation}
    \lim_{r_E\rightarrow 0}f(r_E) = 0\, , \hspace{10mm} \lim_{r_E\rightarrow 1}f(r_E) = 1 \, .
\end{equation}
We take $f$ to be identically zero near $r_E=0$ and identically one near $r_E=1$, so that the fields are smooth at the disk center and near the boundary $Y$. Then, we set the torus-valued gauge field and the Higgs field to
\begin{equation}
    \mathcal{A}_a = q_m a_a + \frac{q_w}{p} f(r_E) \dd\tau \, , \hspace{10mm} \Phi_a = \Phi_0 \, ,
\end{equation}
in the $N$ and $S$ patches. The vanishing of $f$ at $r_E=0$ ensures there is no singularity due to $\dd\tau$, while $f$ going to unity at $r_E=1$ means that eq.~\eqref{eq:wound-cartan-dyon-loop} holds exactly on the $S^2\times S^1$ boundary.

Next, we consider the interior region $V_I$. For $p=1$, an explicit choice of the static core field configuration is obtained as follows. Let $r_I\in [0,1]$ be the radius on $D^3$ and let $\rho:D^3\backslash \{0\}\rightarrow S^2$ be its radial projection, $\rho(r_I\hat{x})=\hat{x}$. Pick a smooth function $h(r_I)$ that is identically zero near $r_I=0$ and identically one near $r_I=1$, and set
\begin{equation}
    A_{\mathrm c}=h(r_I)\rho^*A_m \, , \hspace{10mm}
    \Phi_{\mathrm c}=h(r_I)\rho^*\Phi_m \, .
\end{equation}
Here, $\rho^*$ denotes the pullback by the radial projection, meaning at $r_I \hat{x}$ we simply use the gauge and Higgs field values at their associated boundary points $\hat{x}$. This projection is not well-defined at $r_I=0$, but this is countered by the profile $h(r_I)$ going to zero there. For $p=1$, this completes the construction of the interior fields. We use the same $(A_{\mathrm c},\Phi_{\mathrm c})$ at every point along the loop. Since $U_\tau$ returns to the identity after one turn, $U_\tau$ itself serves as the transition function relating these fields to those in $V_E$. For $p>1$, we also need to apply the $V_\tau$ gauge rotation in the core, yielding
\begin{equation}
    A_{V_I}=V_\tau A_{\mathrm c}V_\tau^{-1}
    -i\dd V_\tau V_\tau^{-1} \, , \hspace{10mm}
    \Phi_{V_I}=V_\tau\cdot\Phi_{\mathrm c} \, .
\end{equation}
This leaves an interior region with magnetic flux through it but not winding flux.

Together, the interior and exterior fields define a smooth field configuration over all of $S^4$, with the two descriptions related by the transition function $K$ near $Y=S^2\times S^1$. In addition to the topological terms outlined here, one may of course add smooth fluctuations to both the full gauge field and the Higgs field. These will affect the total action of the field configuration, but not the topological instanton number integral, which we now compute.

\subsection{Instanton Charge and Finite Action}

Now the payoff: calculating the UV instanton number~\eqref{eq:uv-chern-weil-current} of the configuration from the IR fluxes alone while showing that the action is finite. In the exterior region, consider the field strength in the patchwise gauge
\begin{equation}
    F_a = q_m \dd a_a + \frac{q_w}{p} \dd f \wedge \dd\tau \, .
\end{equation}
This gives us a gauge invariant exterior instanton number density
\begin{equation}
    \mathrm{Tr}[F_a\wedge F_a] = \frac{2\mathrm{Tr}[q_m q_w]}{p}\dd a \wedge \dd f \wedge \dd \tau \, ,
\end{equation}
and hence the following instanton number contribution from the exterior region
\begin{align}
    I(V_E)
    &= \frac{\mathrm{Tr}[q_m q_w]}{4\pi^2 p}
       \left(\int_{S^2}\dd a\right)
       \left(\int_{D^2}\dd f \wedge \dd\tau\right) \notag\\
    &= \frac{\mathrm{Tr}[q_m q_w]}{4\pi^2 p}
       (2\pi)\left(\int_0^1 f'(r_E)\,\dd r_E\right)
       \left(\int_0^{2\pi}\dd\tau\right) \notag\\
    &= \frac{\mathrm{Tr}[q_m q_w]}{p}\bigl[f(1)-f(0)\bigr]
     = \frac{1}{p}\mathrm{Tr}[q_m q_w]
     = \mathrm{Tr}[q_m \xi_w]\, .
    \label{eq:exterior-instanton-charge}
\end{align}
This is once again a decomposition of the instanton number integral shown in Figure~\ref{fig:instanton-number-flux-decomposition}, but this time obtained in a fully explicit dyon loop construction. What about the instanton number from the interior region? The interior field strength is $F_{V_I}=V_\tau F_{\mathrm c}V_\tau^{-1}$. Since $F_{\mathrm c}$ does not have a winding $\tau$ component, $F_{\mathrm c}\wedge F_{\mathrm c}=0$, setting the interior instanton number to zero in any gauge. Hence, the entire instanton number can be computed from the torus fluxes in the exterior alone
\begin{equation}\label{eq:general-instanton-charge}
    I_\mathrm{UV} = I(V_E) = \mathrm{Tr}[q_m \xi_w] = \frac{1}{p}\mathrm{Tr}[q_m q_w] \, ,
\end{equation}
which is an integer because the fields are smooth on $S^4$. This is how Yang--Mills--Higgs dyon loops can carry UV instanton number generally.

As an example, consider again the Georgi-Glashow model. There, we chose $\mathrm{SU}(2)$ $q_m=q_w=t=\sigma_3$ and $p=2$, so the exterior carries $I(V_E)=\mathrm{Tr}[t^2]/2=1$ while $I(V_I)=0$. Thus the half turn $\xi_w=q_w/2=t/2$ gives one full unit of UV instanton charge. Taking other winding numbers $q_w$ would give us the whole integer tower of possible UV instanton numbers.

Notice that we first chose the tube $V_I$ and then constructed a configuration for which the instanton density vanishes throughout that tube. One might wonder what happens if we now enlarge the tube while keeping the field configuration fixed. Let $V_I'$ denote the enlarged tube and $V_E'$ its complement, with the rim of the exterior disk now at $r_E=r_*$ for some $0<r_*<1$. From eq.~\eqref{eq:exterior-instanton-charge}, we see that the instanton number contributed by a radial strip of width $\dd r_E$ is simply $I(V_E)f'(r_E)\dd r_E$. Hence
\begin{align}
    I(V_E') &= I(V_E)\int_0^{r_*}
    f'(r_E)\dd r_E
    = f(r_*)I(V_E) \, , \notag\\
    I(V_I') &= \underbrace{0}_{\text{original }V_I\text{ contribution}}
    + I(V_E)\int_{r_*}^1 f'(r_E)\dd r_E
    = \left[1-f(r_*)\right]I(V_E) \, .
    \label{eq:instanton-number-moving-rim}
\end{align}
For example, taking $f(r_*)=1/2$, each region carries half of the winding flux and hence half of the instanton number. In Section~\ref{sec:worldline-action-and-exterior-instanton-charge}, we shall see how the winding flux inside the enlarged tube can be accounted for by dyonic collective coordinates, so that the full instanton number is always captured by exterior fluxes plus collective coordinates regardless of where we place the boundary $Y$. For the loop constructed in this section and our explicit choice of boundary, however, the instanton number does truly reside fully in the region $V_E$ by construction.

Finally, on $S^4$, the total Euclidean action in the presence of a dyon loop is finite since the fields are smooth and $S^4$ is compact. To see that the action is also finite on flat $\mathbb{R}^4$, choose a point in $V_E$ far away from the dyon core to serve as the point at infinity under stereographic projection. Recall that throughout $V_E$ the Higgs field lies in the vacuum and satisfies $D\Phi=0$. With the normalization $V(\Phi_0)=0$, both the Higgs kinetic term and the potential therefore vanish identically sufficiently far away from the dyon loop (more generally, we need only require that both fall off sufficiently fast at large distances). It remains to show that despite carrying non-trivial magnetic and winding fluxes, the gauge field strength also falls off sufficiently fast at large distances. To see why this is the case, recall that stereographic projection locally stretches all distances by the same position-dependent factor $\lambda$. This spreads the same gauge flux over an area $\lambda^2$ times as large, so the Yang--Mills action density decreases by a factor $\lambda^4$, precisely compensating for the increase in four-volume. This is simply the classical conformal invariance of Yang--Mills theory in four spacetime dimensions. Using these falloffs, we are hence able to construct a dyon loop of non-trivial instanton number and finite Euclidean action in Euclidean $\mathbb{R}^4$.

\subsection{Abelianization}

We have seen in eq.~\eqref{eq:general-instanton-charge} that the instanton number of the loop constructed above can be computed from two fluxes in $V_E$. In patchwise/string gauge, their Abelian nature is easy to see from the exterior field strength
\begin{equation}
    F_{a} = q_m\,\dd a_a + \frac{q_w}{p}\,\dd f\wedge\dd\tau \, ,
\end{equation}
since $q_m$ and $q_w$ lie in a torus subgroup of $H$. How do we recognize these same fluxes in smooth gauge, where the Higgs direction varies over the boundary $Y=S^1\times S^2$?

Consider first the $\mathrm{SU}(2)\to \mathrm{U}(1)$ example. In string gauge, the unbroken $\mathrm{U}(1)$ is generated by $t=\sigma_3$. In smooth gauge, where the Higgs is configured like a hedgehog, its generator $T(x)=u_a(x)t u_a(x)^{-1}$ follows the Higgs direction over the sphere. The exterior field strength rotates along with it, so we can write it as $\widetilde F_{V_E}=T(x)\mathcal F$ with the Abelian component being given by
\begin{equation}
    \mathcal F = \frac{1}{2}\mathrm{Tr}[T\widetilde F_{V_E}] \, ,
\label{eq:generalized-HT}
\end{equation}
where the factor of $\tfrac12$ follows from $\mathrm{Tr}[\sigma_3^2]=2$. Under a gauge transformation $g(x)$, both the local generator $T$ and the field strength $\widetilde F_{V_E}$ rotate in the same way,
\begin{equation}
    T\rightarrow gTg^{-1} \, , \hspace{10mm}
    \widetilde F_{V_E}\rightarrow
    g\widetilde F_{V_E}g^{-1} \, .
\end{equation}
Hence, by cyclicity of the trace, the projection of the field strength onto the local unbroken gauge direction is gauge invariant.\footnote{One may also construct such a component using a \textit{generalized 't Hooft tensor}~\cite{Tchrakian:1980xy}}

The same argument applies to each generator $t_i$ of the torus used in our general construction. In smooth gauge, these generators are $T_i(x)=u_a(x)t_i u_a(x)^{-1}$. The two patches give the same $T_i$ on their overlap because the magnetic transition function commutes with $t_i$. Writing $K_{ij}=\mathrm{Tr}[t_i t_j]$, we then have
\begin{equation}
    \widetilde F_{V_E} = T_i\,\mathcal F^i \, , \qquad
    \mathcal F^i = (K^{-1})^{ij}\mathrm{Tr}[T_j\widetilde F_{V_E}]
    = q_m^i\,\dd a + \frac{q_w^i}{p}\,\dd f\wedge\dd\tau \, .
\end{equation}
Thus we recover the same magnetic and winding fluxes in either gauge. This argument applies even when $H$ has non-Abelian factors, provided the exterior gauge field takes values in the torus in string gauge. For a loop of the type constructed above, we therefore have the full UV instanton number given by
\begin{equation}
    I_{\mathrm{UV}}
    = \frac{1}{8\pi^2}\int_{V_E} K_{ij}\,
      \mathcal F^i\wedge\mathcal F^j
    = \mathrm{Tr}[q_m\xi_w] =\frac{1}{p}\mathrm{Tr}[q_m q_w] \, ,
\end{equation}
in full generality. This is the precise gauge invariant sense in which the instanton number is Abelian.

\section{A Dyon Worldline Description and Charge Quantization}\label{sec:dyon-worldline-and-integers-general}

In the previous section, we constructed smooth dyon loops and computed their instanton number from the product of magnetic and winding fluxes. We now want to relate these configurations of definite winding $q_w$ to dyonic energy eigenstates of definite electric charge $q_e$. To do so, we study gauge rotations of the monopole core along the loop and show how the space of non-trivial rotations gives rise to $\mathrm{U}(1)$ collective coordinates and ultimately the dyon worldline action employed in ref.~\cite{Fan:2021ntg} to compute axion potentials. Our approach to obtaining the worldline theta coupling here complements ref.~\cite{Fan:2021ntg} where it was motivated by the Witten effect, and also ref.~\cite{Garcia-Valdecasas:2024cqn} where the coupling was derived directly from the bulk $\theta$ term for the $\mathrm{SU}(2)\rightarrow \mathrm{U}(1)$ and $\mathrm{SU}(3)\rightarrow \mathrm{SO}(3)$ monopoles. Here, we shall instead see how to read off this coupling from the instanton number of the smooth dyon loops constructed in Section~\ref{sec:dyon-loops-in-general} and how it generalizes to several dyonic collective coordinates. We shall also see what the allowed windings imply for the axion potential when $\theta$ is promoted from a fixed angle to a dynamical axion.

\subsection{From Bulk Winding to Compact Collective Coordinates}

Recall from Section~\ref{sec:from-monopole-to-dyon} that the rotation generated by $\xi_w=q_w/p$ traces out a closed path in the space of core orientations $\mathcal T_m=T^k/S_{\mathcal C}$. Let us parameterize its $r=k-\dim S_{\mathcal C}$ $\mathrm{U}(1)$ directions by $2\pi$-periodic angles $\sigma^a$. As we go around the worldline $\gamma$, the functions $\sigma^a(\tau)$ tell us how the core rotates in the space $\mathcal{T}_m$. These rotational angles are the \textit{dyonic collective coordinates}. Their winding numbers are given by
\begin{equation}
    w^a=\frac{1}{2\pi}\int_\gamma\dd\sigma^a \, ,
\end{equation}
which are integers. These winding numbers are closely related to the bulk rotations parameterized by $\xi_w$. Let $S^a{}_i$ be the charge of the collective coordinate $\sigma^a$ under the $i$th gauge $\mathrm{U}(1)$. A torus gauge transformation parameterized by angles $\lambda^i$ acts as
\begin{equation}\label{eq:sigm-gauge-transformation}
    \sigma^a\rightarrow\sigma^a+S^a{}_i\lambda^i \, .
\end{equation}
Taking $\lambda^i=\tau\xi_w^i$ and letting $\tau$ run from $0$ to $2\pi$ gives $w^a=S^a{}_i\xi_w^i$. For convenience, let us choose integral bases for the gauge torus and the collective coordinates in which $S^a{}_i=s_a\delta^a_i$, with $s_a$ a positive integer. In this basis, one full turn of the $a$th $\mathrm{U}(1)$ takes $\sigma^a$ around its circle $s_a$ times. For the Georgi--Glashow monopole, $\sigma$ is the overall phase of the $W^+$ field in string gauge, so $s=2$ and the half turn of Section~\ref{sec:from-monopole-to-dyon} gives $w=1$~\cite{GarciaGarcia:2025uub}. More generally, several charged fields in the core can rotate together, as we shall see in examples in Section~\ref{sec:charge-relations-in-examples}.

Under the same set of gauge transformations, $\mathcal A^i\rightarrow\mathcal A^i+\dd\lambda^i$ where $\mathcal A^i$ is the torus gauge field along the worldline, which we shall see how to relate to the bulk gauge field in the following subsection. The covariant derivative for the collective coordinate along the worldline is therefore
\begin{equation}
    D\sigma^a=\dd\sigma^a-S^a{}_i\mathcal A^i \, .
\end{equation}
The covariant derivative tells us that it is the winding of $\sigma^a$ \textit{relative} to the gauge rotation acquired upon going around the loop that is gauge invariant and physical.

Let us now study how much instanton number is carried by a given winding of the collective coordinates. In the diagonal charge basis $S^a{}_i=s_a\delta^a_i$, we can wind a specific $\sigma^a$ once while keeping the other angles fixed by taking $\xi_w=t_a/s_a$ ($a$ here is not to be summed over). From eq.~\eqref{eq:general-instanton-charge}, we can read off the instanton number carried by this particular dyon loop configuration as
\begin{equation}
    \nu_a=\frac{1}{s_a}\mathrm{Tr}[q_m t_a] \, ,
\end{equation}
again with no sum over $a$. Meanwhile, $\sigma^a$'s with no winding contribute nothing to the instanton number. Generally, a dyon loop with windings $w^a$ carries total instanton number
\begin{equation}
    I_{\mathrm{UV}}=\nu_a w^a=\mathrm{Tr}[q_m\xi_w] \, .
\end{equation}
That is, $\nu_a$ tells us how many units of instanton number are carried per unit winding of $\sigma^a$. Using $w^a=S^a{}_i\xi_w^i$ and $K_{ij}=\mathrm{Tr}[t_i t_j]$, we obtain the general formula
\begin{equation}\label{eq:anomaly-matching}
    S^{\mathrm T}\nu=Kq_m \, .
\end{equation}
We can understand this relation by taking one full turn about the generator $t_i$. From the bulk calculation, this turn carries $\mathrm{Tr}[q_m t_i]=(Kq_m)_i$ units of instanton number. In the worldline description, the same turn winds each $\sigma^a$ a total of $S^a{}_i$ times, with each winding carrying $\nu_a$ units of instanton number.

\subsection{Worldline Action and the Instanton Charge}\label{sec:worldline-action-and-exterior-instanton-charge}

We now construct a worldline action for Yang--Mills--Higgs dyon loops. The first (and for the present paper most important) step in doing so is to construct the dyon worldline $\theta$ term. To do this, we once again consider the decomposition of $S^4$ into a tubular region $V_I$ and exterior region $V_E$ given by eq.~\eqref{eq:S4-gluing}. In our dyon loop construction in Section~\ref{sec:dyon-loops-in-general}, we showed how the entire instanton number could reside in the exterior region $V_E$. However, as we also saw, simply enlarging the tube can move part of the winding flux into $V_I$. Likewise, for a dyon profile such as that of the Julia--Zee dyon in the Georgi--Glashow model, part of the winding flux can lie inside a tube of finite radius~\cite{GarciaGarcia:2025uub}. In what follows, we let $V_I$ define a region over which we integrate out bulk fields in favor of collective coordinates in a worldline action, while $V_E$ shall define its complement where we let the bulk fields remain explicit. Since the winding flux can reside in both regions, we shall see that the bulk fields and the collective coordinates together contribute an integer instanton number, but not necessarily individually.

Following the instanton number calculation from the previous section, the contribution from the exterior region is simply
\begin{equation}
    I(V_E)=\frac{1}{2\pi}\mathrm{Tr}\!\left(q_m\int_{D^2}\mathcal F\right) \, ,
\end{equation}
which again may generally be fractional since the $D^2$ might not contain all the winding flux. To see how the worldline accounts for the rest of the instanton number, consider the disk at a fixed point on the boundary $S^2$. Its rim is a circle running parallel to the worldline $\gamma$. We orient $\gamma$ along $\partial D^2$ and match the worldline gauge field to the gauge field on the rim. In a gauge smooth over the disk, Stokes' theorem gives $\int_\gamma\mathcal A^i=\int_{D^2}\mathcal F^i$. Using $I_{\mathrm{UV}}=\nu_a w^a$, $I_\mathrm{UV}=I(V_I)+I(V_E)$, and eq.~\eqref{eq:anomaly-matching}, the instanton number inside the tube may be written
\begin{equation}
\begin{aligned}
    I(V_I)
    &= I_{\mathrm{UV}}-I(V_E) \\
    &= \nu_a w^a-\frac{\nu_a S^a{}_i}{2\pi}
       \int_\gamma\mathcal A^i \\
    &= \frac{\nu_a}{2\pi}\int_\gamma
       \left(\dd\sigma^a-S^a{}_i\mathcal A^i\right)
     = \frac{\nu_a}{2\pi}\int_\gamma D\sigma^a \, .
\end{aligned}
\end{equation}
This gives us exactly the instanton number factor that must multiply the $\theta$ angle in the dyon worldline action, i.e. the Euclidean worldline $\theta$ term must be given by
\begin{equation}
    S_{\gamma,E,\theta}= \frac{i \theta \nu_a}{2\pi} \int_\gamma D\sigma^a \, .
\label{eq:dyon-worldline-action-sec4}
\end{equation}
Thus, we see that the role of $D\sigma^a$ in the worldline theory is to account for the Abelian winding flux assigned to $V_I$. Its pairing with $\nu_a$ gives the part of the instanton number left over after we include the Abelian flux through the exterior disk.\footnote{For the Georgi--Glashow monopole, this is precisely the worldline contribution to the conserved instanton current of refs.~\cite{Heidenreich:2020pkc,Garcia-Valdecasas:2024cqn}. Here, we have arrived at this contribution by matching directly onto the instanton number of the smooth dyon loop configurations constructed in Section~\ref{sec:dyon-loops-in-general}, with the corresponding integers $\nu_a$ determined by how much instanton number is carried by a single winding of each $\sigma^a$.} It is generally the sum of this worldline instanton number and the instanton number from the fluxes in $V_E$ together that yield the full integer UV instanton number. In Section~\ref{sec:dyon-loops-in-general}, we restricted the Abelian fluxes entirely to $V_E$, hence it came from the exterior region alone---similarly, we could imagine integrating out the fluxes completely in the entire $S^4$, leaving the instanton number fully specified by the $U(1)$ collective coordinates.

It remains to see how much kinetic energy it costs to rotate the monopole core. Consider a monopole at rest, with the fields at infinity held fixed, including the time component of the gauge field. We can turn its core to any fixed orientation without changing its energy. If we now let the orientation vary slowly in time, the monopole develops an electric field, and the Higgs field can also contribute to the energy through $D\Phi$. In the worldline theory we keep the independent rotations for which turning the core at a nonzero rate costs a finite, nonzero amount of kinetic energy. Up to quadratic order in the orientation winding rate, the resultant kinetic action is
\begin{equation}
    S_{\gamma,E,\mathrm{kin}}=\frac{1}{2}\int_\gamma \dd\ell \mathcal I_{ab}D_\ell\sigma^aD_\ell\sigma^b + \dots \, ,
\end{equation}
where $\ell$ is proper length along $\gamma$. Here $\mathcal I_{ab}$ plays the role of a moment of inertia for rotations of the core. Its entries depend on the monopole profiles. To determine $\mathcal I_{ab}$ explicitly, one would solve Gauss' law for the slowly rotating monopole and evaluate its kinetic energy. Since we are only concerned with topology, however, we are content to leave $\mathcal{I}_{ab}$ unsolved for.

Combining this kinetic term with the monopole mass $M$ and the $\theta$ coupling derived above, we obtain the quadratic Euclidean worldline action~\cite{Affleck:1981ag,Fan:2021ntg}
\begin{equation}\label{eq:worldline-theory}
    S_{\gamma,E}
    =\int_\gamma\dd\ell\left(M+\frac{1}{2}\mathcal I_{ab}
      D_\ell\sigma^a D_\ell\sigma^b\right)
      +\frac{i\theta}{2\pi}\nu_a\int_\gamma D\sigma^a+\dots \, .
\end{equation}
Let us once again consider the Georgi--Glashow monopole. Recall that in this example, $q_m=t=\sigma_3$, so that $K=\mathrm{Tr}[t^2]=2$. Furthermore, the dyonic collective coordinate is simply the phase of the $W^+$ field in string gauge, so that $S=s=2$ and $D\sigma=\dd\sigma-2\mathcal A$. Hence, from eq.~\eqref{eq:anomaly-matching}, we have
\begin{equation}
    \nu=\frac{\mathrm{Tr}[q_m t]}{s}=1 \, .
\end{equation}
Indeed, we saw explicitly in Section~\ref{sec:dyon-loops-in-general} that a half turn about $t$, corresponding to $\xi_w=t/2$ and hence $w=1$, carries one unit of instanton number.

We emphasize that this action to quadratic order is valid when the collective coordinates wind slowly and the radius of curvature of the loop is large compared to the dyon core size. Away from this regime, one should be careful in using eq.~\eqref{eq:worldline-theory} to compute the action cost of a given winding. The instanton number carried by such a winding, however, is fixed entirely by bulk topology and is robust regardless of whether the worldline theory requires higher-order corrections.

Now that we have an explicit general worldline action, we can consider how the windings in $\sigma^a$ are related to definite charge dyonic states via the worldline partition function.

\subsection{From Winding Sectors to Electric States}\label{sec:winding-to-electric}

We have now seen exactly how instanton numbers are carried by collective coordinate winding in the worldline theory. A perk in doing so is that the action~\eqref{eq:worldline-theory} is effectively that of a particle on a circle. Recall that for a particle on a circle, we can write the partition function in two ways. We can sum over closed paths of definite winding, or we can sum over states of definite angular momentum. In our case the angles are the $\sigma^a$, and their conjugate angular momenta determine the electric charges of the dyon. They are related by Poisson resummation, as studied in e.g. refs.~\cite{LeGuillou:1996zz,Dorey:2000dt,Poppitz:2011wy,Fan:2021ntg}.

Writing $r$ for the number of collective coordinates and $L$ for the length of the dyon loop, the path integral for the quadratic action~\eqref{eq:worldline-theory} is
\begin{equation}
\begin{aligned}
    Z_\gamma[\mathcal A]
    &=\sum_{w\in\mathbb Z^r}\int_w\mathcal D\sigma\,
      \exp\!\left[-\int_\gamma\dd\ell\left(M+
      \frac{1}{2}\mathcal I_{ab}D_\ell\sigma^aD_\ell\sigma^b\right)\right]\\
    &\qquad{}\times\exp\!\left[-\frac{i\theta}{2\pi}\nu_a
      \int_\gamma D\sigma^a\right] \, ,
\end{aligned}
\label{eq:dyon4-path-integral}
\end{equation}
where $\sigma^a(L)-\sigma^a(0)=2\pi w^a$ in winding sector $w$. The $\theta$ term in the exponent is $-i\theta I(V_I)$, the part assigned to the worldline. Poisson resummation lets us rewrite this worldline partition function as
\begin{equation}
\begin{aligned}
    Z_\gamma[\mathcal A]
    &=\sum_{j\in\mathbb Z^r}\exp\!\left[-L\left(M+
        \frac{1}{2}\left(j_a-\frac{\theta}{2\pi}\nu_a\right)
        (\mathcal I^{-1})^{ab}
        \left(j_b-\frac{\theta}{2\pi}\nu_b\right)\right)\right]\\
    &\qquad{}\times\exp\!\left[i\,j_a S^a{}_i\int_\gamma\mathcal A^i\right] \, .
\end{aligned}
\label{eq:dyon4-poisson}
\end{equation}
We have now exchanged the sum over winding numbers for a sum over angular momentum eigenstates labeled by the integers $j_a$ rather than winding numbers $w_a$. From the second exponential, we can read off the electric Page charge of each state in this worldline theory
\begin{equation}
    q_{e,i}=S^a{}_i j_a \, .
    \label{eq:dyon4-spectrum}
\end{equation}
In the diagonal basis, the charge under the $a$th gauge $\mathrm{U}(1)$ is thus $s_a j_a$. Here, we need to use the word \textit{Page} to distinguish these charges from the \textit{physical} or \textit{Coulomb} electric charges of these states. Indeed, recall that in writing down the worldline partition function, we have yet to include the contribution to the $\theta$ term from the exterior region $V_E$. Including this contribution multiplies eq.~\eqref{eq:dyon4-poisson} by
\begin{equation}
    e^{-i\theta I(V_E)}
    =\exp\left[-\frac{i\theta}{2\pi}
    \mathrm{Tr}[t_i q_m]\int_\gamma\mathcal A^i\right] \, .
\end{equation}
Combining this with the second exponential in eq.~\eqref{eq:dyon4-poisson}, we find that the Coulomb charge is shifted from the Page charge by precisely the Witten effect~\cite{Witten:1979ey}, giving
\begin{equation}
    q_{\mathrm C,i}
    =S^a{}_i\left(j_a-\frac{\theta}{2\pi}\nu_a\right)
    =q_{e,i}-\frac{\theta}{2\pi}\mathrm{Tr}[t_i q_m] \, ,
    \label{eq:dyon4-witten}
\end{equation}
where the second equality follows from eq.~\eqref{eq:anomaly-matching}. Thus, we explicitly see how the windings that characterize the smooth gauge field configurations of Section~\ref{sec:dyon-loops-in-general} are Fourier dual to states of definite electric charge, and we have recovered the Witten effect by accounting for the instanton number both on the worldline and in the bulk.

\subsection{Implications for Axion Potentials}

To provide an example of how these topological features can affect physical observables, let us now promote $\theta$ to a $2\pi$-periodic axion. In a constant axion background, a loop for which the combined exterior and worldline action contains $iQ\theta$ contributes a phase $e^{-iQ\theta}$ to the path integral. For the loops constructed here, this gives $Q=I_{\mathrm{UV}}=\nu_a w^a$.\footnote{If the UV theory has several independent instanton numbers, $Q$ is the combination to which the axion couples.} For a single gauge $\mathrm{U}(1)$ with integral generator $t$, let us write $q_m=mt$, where $m\in\mathbb{Z}$ is the magnetic charge in units of $t$, and let $k=\mathrm{Tr}[t^2]$. For a single collective coordinate of charge $s$, we therefore have
\begin{equation}
    Q=\nu w=\frac{km}{s}\,w \, .
\end{equation}
At zero background gauge field along the loop, the winding sectors $w$ and $-w$ can give a contribution to the axion potential proportional to $\cos(\nu w\theta)$. If $\nu\neq0$, then the potential generated by this dyon species has period $2\pi/|\nu|$ coming from the $w=1$ winding.

Returning to the Georgi--Glashow example, we have $q_m=t=\sigma_3$, so $m=1$, $k=2$, and $s=2$. Hence $\nu=1$ and $Q=w$ for this monopole~\cite{GarciaGarcia:2025uub}. The half turn $\xi_w=t/2$ winds the $W^+$ phase once and gives $Q=1$. Together with the opposite winding, it can therefore give a term proportional to $\cos\theta$ in the axion potential. Higher windings give rise to higher harmonics of $\theta$ in the axion potential. In Section~\ref{sec:charge-relations-in-examples}, we shall see how these relations work for $\mathrm{U}(1)$ subgroups of larger gauge groups.

\section{Charge Relations in Explicit UV Completions}\label{sec:charge-relations-in-examples}

In this section, we provide explicit examples of how magnetic charge and winding in the IR determine instanton number in the UV, using both a bulk and a worldline description. To do so for each example, we first study monopole configurations at a fixed moment in (Euclidean) time. This lets us establish the magnetic charges of stable monopole solutions. We follow this by considering the $W$ boson degrees of freedom of each example, to identify the non-trivial $\mathrm{U}(1)$ collective coordinates and their worldline theta coupling. We start with a brief review of the classic 't Hooft--Polyakov monopole and associated dyon loop in the Georgi-Glashow model~\cite{GarciaGarcia:2025uub}, this time with particular emphasis placed on the explicit field profiles, followed by a study of dyon loops from spherical monopoles in general $\mathrm{SU}(n)$ breaking. Finally, we consider dyon loops in $\mathrm{SU}(5)$ and Pati--Salam unification.

\subsection{Review of Georgi-Glashow Model: $\mathrm{SU}(2)\rightarrow\mathrm{U}(1)$} \label{sec:GG-review}

Let us begin by reviewing the case of the Georgi-Glashow model, in which an $\mathrm{SU}(2)$ gauge group is Higgsed down to $\mathrm{U}(1)$ via an adjoint Higgs. We have already used some basic structural facts about this example recurrently in the previous sections---however, since the rest of the paper goes over specific dyon loop configurations in concrete models, a fully explicit treatment is now necessary. For clarity, we begin by considering dyon configurations on $S^1\times\mathbb{R}^3$ and then make the connection to $\mathbb{R}^4$. Neglecting the theta term, the explicit Georgi-Glashow action is
\begin{equation}
    S_E=\int \mathrm{d}^4 x\left[\frac{1}{4 g^2} G_{\mu \nu}^a G_{\mu \nu}^a+\frac{1}{2} D_\mu \Phi^a D_\mu \Phi^a+\frac{\lambda}{4}\left(\Phi^a \Phi^a-\Phi_0^2\right)^2\right] \, ,
\end{equation}
where $G_{\mu \nu}^a=\partial_\mu A_\nu^a-\partial_\nu A_\mu^a+\epsilon^{a b c} A_\mu^b A_\nu^c$ is the $\mathrm{SU}(2)$ field strength, $D_\mu \Phi^a \equiv \partial_\mu \Phi^a+\varepsilon^{a b c} A_\mu^b \Phi^c$ is the covariant derivative for the Higgs field $\Phi$, $\Phi_0$ is the Higgs vacuum expectation value, $g$ is the gauge coupling, and $\lambda$ is the Higgs self-coupling. In \textit{hedgehog} or \textit{static} gauge, which is described in eq.~\eqref{eq:smooth-yang-mills-monopole-field}, the unit magnetic charge Euclidean 't Hooft Polyakov monopole configuration is of the form

\begin{equation}
    \Phi^a=\hat{r}^a \Phi_0 h(r) \, , \quad A_i^a=\varepsilon_{a i j} \hat{r}^j \frac{k(r)}{r} \quad \text { and } \quad A_4^a=0 \, ,
\label{eq:hedgehog}
\end{equation}
where $h(r), k(r)\rightarrow 0$ as $r\rightarrow0$ and $h(r), k(r)\rightarrow1$ as $r\rightarrow\infty$. Wherever $\Phi\neq0$, we may define the gauge-invariant 't Hooft tensor~\cite{tHooft:1974kcl}, which in the exterior region of Section~\ref{sec:dyon-loops-in-general} reduces to twice the Abelian field strength in eq.~\eqref{eq:generalized-HT}
\begin{equation}
    F_{\mu \nu}^\mathrm{H} \equiv \frac{1}{|\Phi|} \Phi^a G_{\mu \nu}^a-\frac{1}{|\Phi|^3} \epsilon^{a b c} \Phi^a D_\mu \Phi^b D_\nu \Phi^c \, ,
\label{eq:Hooft-tensor}
\end{equation}
where $|\Phi| \equiv \sqrt{\Phi^a \Phi^a}=\Phi_0|h(r)|$, the corresponding magnetic and electric fields are generally given by $\mathcal{B}_i \equiv \frac{1}{2 g} \varepsilon_{i j k} F_{j k}^\mathrm{H}$ and $\mathcal{E}_i \equiv-\frac{1}{g} F_{i 4}^\mathrm{H}$. Following \cite{GarciaGarcia:2025uub} and the discussion in Section~\ref{sec:dyon-loops-in-general}, for the purposes of constructing a dyon and computing the corresponding number, it is useful to work in \textit{string} gauge. This effectively allows us to project out the symmetry broken gauge field components and demonstrate that the instanton number is carried by the Abelian degrees of freedom. The gauge transformation that yields string gauge is given by  
\begin{equation}
    \Omega \equiv e^{-\frac{i}{2} \varphi \sigma_3} e^{\frac{i}{2} \theta \sigma_2} e^{\frac{i}{2} \varphi \sigma_3} \, ,
\end{equation}
where $\theta,\varphi$ are the polar and azimuthal angles of $\hat{\mathbf{r}}$ in the spatial $\mathbb{R}^3$. Here $A_\mu=A_\mu^a\sigma_a/2$, with the Pauli matrices normalized such that $\mathrm{Tr} [\sigma_a\sigma_b]=2\delta_{ab}$. The non-Abelian gauge field transforms as $A_\mu \rightarrow \Omega A_\mu \Omega^{\dagger}+i \Omega \partial_\mu \Omega^{\dagger}$. In this gauge, the Higgs profile is $\Phi^a=\Phi_0 h(r) \delta^{a 3}$, and the collective coordinate transformation simply corresponds to multiplying the off-diagonal components by a time-dependent phase. Namely, the gauge field for the Julia-Zee dyon is given by $A\mapsto A_\mathrm{D}=\mathcal{A}\sigma^3+X$ where the Abelian (diagonal) component is
\begin{equation}
\mathcal{A}\equiv\frac{1}{2}A^3=\frac{1}{2}(\cos \theta-1) \mathrm{d} \varphi+\frac{1}{2} \mathcal{J}(r) \mathrm{d} x_4 \, ,
\end{equation}
and the off-diagonal component is $X=\frac{1}{\sqrt{2}}\left (W\sigma^-+W^*\sigma^+\right )$ with
\begin{equation}
     W \equiv \frac{1}{\sqrt{2}}\left(A^1+i A^2\right)=\frac{1}{\sqrt{2}}[1-k(r)] e^{i(\varphi-\mu x_4)}(i \mathrm{d} \theta-\sin \theta \mathrm{d} \varphi) \, ,
\end{equation}
where $[\sigma_3,\sigma_\pm]=\pm 2\sigma_\pm$ and the time direction is parameterized by $x_4$. With the integral generator $t=\sigma_3=\mathrm{diag}(1,-1)$, the two $W$ fields have charges $\pm2$ under the unbroken $\mathrm{U}(1)$.\footnote{In this normalization, $A^3\sigma^3/2=\mathcal A t$, so $\dd A^3=2\dd\mathcal A$. For the magnetic gauge field written above, $\int_{S^2}\dd\mathcal A=-2\pi$.} The field $W$ multiplying $\sigma^-$ has charge $-2$, as can also be seen from its kinetic term
\begin{equation}
    S\supset \int d^4x\frac{1}{2g^2}\left|D_\mu W_\nu-D_\nu W_\mu\right|^2 \quad \text{ and } \quad D_\mu W_\nu=\partial_\mu W_\nu+2i\mathcal{A}_\mu W_\nu \, .
\label{eq:W-kinetic-GG}
\end{equation}
How does the $x_4$ dependence of $W$ enter the equation of motion for $\mathcal A_4$? Writing $u(r)=1-k(r)$, we have $D_4 W_i=2i(\mathcal A_4-\mu/2)W_i$ and $\sum_i|W_i|^2=u^2(r)/r^2$. The terms in the action that depend on $\mathcal A_4$ are therefore
\begin{equation}
    S_E\supset\frac{4\pi}{g^2}\int\dd x_4\,\dd r
    \left[2r^2(\mathcal A_4')^2
    +4u^2(r)\left(\mathcal A_4-\frac{\mu}{2}\right)^2
    \right]\, ,
\end{equation}
where a prime denotes differentiation with respect to $r$. Varying with respect to $\mathcal A_4$ gives Gauss' law~\cite{Weinberg:2012pjx}
\begin{equation}
    0=\mathcal{A}_4^{\prime\prime}
    +\frac{2}{r}\mathcal{A}_4^\prime
    -\frac{2u^2}{r^2}\left(\mathcal{A}_4
    -\frac{\mu}{2}\right) \, .
\label{eq:U(1)-GL}
\end{equation}
Since $u(0)=1$, we require that $\mathcal{J}(0)=2\mathcal{A}_4(0)=\mu$ for a non-singular solution. We may also take $\mathcal{J}(\infty)=0$. Taking $x_4$ to be periodic with period $T$, the instanton number of the straight dyon on $\mathbb R^3\times S^1$ is then~\cite{GarciaGarcia:2025uub}
\begin{equation}
    I=\frac{1}{4\pi^2}\int\mathcal{F}\wedge\mathcal{F}=-\frac{T}{2\pi}\left [ \mathcal{J}(\infty)-\mathcal{J}(0) \right ]=\frac{\mu T}{2\pi} \in \mathbb{Z} \, ,
\label{eq:GG-instanton}
\end{equation}
where $\mathcal F=\dd\mathcal A=\frac{1}{2}F^\mathrm{H}$. The $W$ field returns to itself after one period precisely when $e^{-i\mu T}=1$, so $n=\mu T/(2\pi)$ is an integer.

How does this relate to the dyon loop in $\mathbb R^4$? Recall from Section~\ref{sec:dyon-loops-in-general} that a small tube around the loop has the form $V_I=S^1\times D^3$. Going around this $S^1$, the $W$ field must again return to itself, so the same windings are allowed. The magnetic potential above gives $q_m=-\sigma^3$, and the boundary of the exterior disk runs opposite to increasing $x_4$, giving $\xi_w=-n\sigma^3/2$. Filling in the exterior on the compactified $S^4$ as in Section~\ref{sec:dyon-loops-in-general}, we therefore find $I_{\mathrm{UV}}=\mathrm{Tr}[q_m\xi_w]=\mu T / 2\pi=n$, in agreement with eq.~\eqref{eq:GG-instanton}.

Let us now match this to a worldline description. Following the general construction in Section~\ref{sec:dyon-worldline-and-integers-general} (see also ref.~\cite{Garcia-Valdecasas:2024cqn}), we have $q_m=-t$ and hence $\nu=-1$, yielding
\begin{equation}
    S_{\gamma,E,\theta}=-\frac{i\theta}{2\pi}\int_\gamma D\sigma\quad\text{ where }\quad D\sigma=d\sigma-2\mathcal{A} \, ,
\end{equation}
where $\gamma$ is the worldline that bounds the winding flux and $\sigma(x_4)=\mu x_4$. Writing $W[\sigma]=e^{-i\sigma}W[0]$, we see that $W\to e^{-2i\lambda}W$ under a gauge rotation, so the collective coordinate transforms as $\sigma\to\sigma+2\lambda$.

Before proceeding, we note that finite energy spherically symmetric monopole solutions of higher magnetic charge do not exist in this model \cite{Weinberg:1976eq}. We will review the generalization of this statement to larger UV gauge groups in \cite{Wilkinson:1977yq} in Section \ref{sec:instanton-number-from-dyon-loop}.

\subsection{Adjoint Higgsing of $\mathrm{SU}(n)$} \label{sec:G=SU(n)}

We now generalize the discussion in Section~\ref{sec:GG-review} to spherically symmetric monopoles in a theory where the UV gauge group is $\mathrm{G}=\mathrm{SU}(n)$. We begin by reviewing adjoint Higgsing of $\mathrm{SU}(n)$ as well as a few explicit examples of Higgsing patterns, namely maximal symmetry breaking to $\mathrm{U}(1)^{n-1}$ and minimal symmetry breaking to $\mathrm{U}(n-1)$, and the corresponding possible 't Hooft-Polyakov embeddings. In this context, we review the Wilkinson--Goldhaber ansatz for spherically symmetric monopoles~\cite{Wilkinson:1977yq}, derive both the dyon loop instanton number and the topological dyon worldline action, and verify that these results are consistent with eq.~\eqref{eq:general-instanton-charge} and eq.~\eqref{eq:dyon-worldline-action-sec4}. Many of the details regarding the derivation of the former are provided in Appendix~\ref{app:instanton-derivation}, including the generalized Gauss law and the corresponding boundary conditions for the electric profile. Finally, we provide two explicit examples, namely $\mathrm{SU}(3)\rightarrow \mathrm{U}(2)$ and $\mathrm{SU}(5)$ unification, to help illustrate the general points and phenomenological relevance.

\subsubsection{Monopoles in the Generalized Georgi-Glashow Model} \label{sec:generalized-GG}

There is a natural generalization of the Georgi-Glashow model to adjoint Higgsing of $\mathrm{SU}(n)$. Generally, we may consider an adjoint Higgs field $\Phi$ whose vacuum expectation value is
\begin{equation}
    \langle\Phi\rangle=\text{diag}\left ( v_1,...,v_n \right ) \, , \hspace{5mm} \sum_i v_i = 0 \, .
\end{equation}
In the case of $v_i\neq v_j$ for $i\neq j$, the $\mathrm{SU}(n)$ gauge symmetry is \textit{maximally} broken to $\mathrm{U}(1)^{n-1}$. Such Higgsing permits $n-1$ distinct types of magnetic charges, which can be read from the homotopy relation
\begin{equation}
    \pi_2\left ( \frac{\mathrm{SU}(n)}{\mathrm{U}(1)^{n-1}} \right )=\pi_1(\mathrm{U}(1)^{n-1})=\mathbb{Z}^{n-1} \, ,
\end{equation} with distinct monopoles effectively arising from different $\mathrm{SU}(2)\rightarrow \mathrm{U}(1)$ embeddings in $\mathrm{SU}(n)$. For each pair of indices $i_0<i_1$, there is an embedded $\mathrm{SU}(2)$ acting on the corresponding two components of the fundamental representation. The off-diagonal generators $E_{i_0 i_1}$ and $E_{i_1 i_0}$ correspond to opposite roots of $\mathrm{SU}(n)$ with $(E_{ij})_{kl}:=\delta_{ik}\delta_{jl}$ being standard $n\times n$ basis matrices. Writing $i=(i_0,i_1)$, the coroot associated with this root is the diagonal generator of the embedded $\mathrm{SU}(2)$, given by
\begin{equation}
    t_i^3=E_{i_0 i_0}-E_{i_1 i_1} \quad \text{for} \quad i_0,i_1\in\{1,...,n\}, \quad i_0\neq i_1 \, .
\label{eq:t3-general}
\end{equation}
The other two generators of this embedding are
\begin{equation}
    t_i^1 = E_{i_0 i_1} + E_{i_1 i_0}\quad \text{ and }\quad t_i^2 = -i(E_{i_0 i_1} - E_{i_1 i_0})\, .
\label{eq:t12}
\end{equation}
Ordering the Higgs eigenvalues as $v_1>\cdots>v_n$, the simple roots correspond to adjacent pairs $i=(a,a+1)$. Their coroots $t^3_{a,a+1}$ form an integral basis for the cocharacter lattice of $\mathrm{SU}(n)$~\cite{Hsin:2018vcg,Cordova:2019uob}. In a convention where the monopole matrix $q_m$ satisfies Dirac quantization $\exp(2\pi i q_m)=1$, the allowed magnetic charges take the form
\begin{equation}
    q_m=\sum_{i\in\mathcal B}q_m^i t_i^3 \, ,
\end{equation}
where $\mathcal B=\{(a,a+1)\mid a=1,\ldots,n-1\}$ labels the simple coroots, $q_m^i\in\mathbb Z$, and the generators are normalized such that $\mathrm{Tr}[t_i^3t_i^3]=2$.

If instead $v_i=v_j$ for some $i\neq j$, the symmetry is \textit{partially} broken to a product of $\mathrm{SU}(k)$ and $\mathrm{U}(1)$ factors with a discrete quotient. In this case, a given $t_i^3$ must have a non-zero component with respect to generators of the unbroken $\mathrm{U}(1)$ factors to be part of a valid 't Hooft Polyakov embedding. As a concrete example, take
\begin{equation}
    \langle\Phi\rangle=v\text{diag}(1-n,1,...,1,1)\, .
\end{equation}
In this case, the $\mathrm{SU}(n)$ gauge symmetry is \textit{minimally broken} to $\mathrm{U}(n-1)\cong \frac{\mathrm{SU}(n-1)\times \mathrm{U}(1)}{\mathbb{Z}_{n-1}}$. Here, there is one independent topological magnetic charge, which can be read from the homotopy relation
\begin{equation}
    \pi_2\left ( \frac{\mathrm{SU}(n)}{\mathrm{U}(n-1)} \right )=\pi_1(\mathrm{U}(n-1))=\mathbb{Z}\, .
\end{equation}
There are $n-1$ representatives of the minimal Brandt-Neri-stable monopole, whose corresponding Cartan elements are
\begin{equation}
    t_i^3=E_{11}-E_{i+1, i+1}, \quad i=1, \ldots, n-1 \, ,
\end{equation}
which are all related by global gauge rotations in the unbroken $\mathrm{SU}(n-1)$. By Brandt--Neri stability, we mean stability against fluctuations of the unbroken gauge fields supported arbitrarily far from the monopole core~\cite{Brandt:1979kk}.\footnote{The full question of stability for a higher-charge monopole additionally depends on whether the monopole splits. Monopoles of the form given in eq.~\eqref{eq:SU(n)-to-U(n-1)-monopoles}, with $q_m^\text{tot}=n-1$ and $q_m^i=1$ for all $i$, were shown to be stable in the BPS limit in \cite{Bais:1978yh,Wilkinson:1978zh}.} Here we assume that the physical Higgs fluctuations are massive.\footnote{In the BPS limit, the long-range Higgs field modifies the stability analysis.} To see how the criterion applies to higher charges, consider a monopole matrix of the form
\begin{equation}
    q_m=\sum_{i=1}^{n-1} q_m^{i} t_i^{3}=\operatorname{diag}\left(q_m^{\text{tot}},-q_m^{1}, \ldots,-q_m^{n-1}\right) \, ,
\label{eq:SU(n)-to-U(n-1)-monopoles}
\end{equation}
where $q_m^{i}\in\mathbb{Z}$ and $q_m^\text{tot}=\sum_{i=1}^{n-1}q_m^{i}$ is the topological charge of the monopole \cite{Weinberg:2012pjx}. The Brandt--Neri criterion then requires $|q_m^i-q_m^j|\leq1$ for all $i\neq j$.

\subsubsection{Dyon Loop Configurations in Generalized Georgi-Glashow Model} \label{sec:instanton-number-from-dyon-loop}

Following Wilkinson and Goldhaber~\cite{Wilkinson:1977yq}, a spherically symmetric monopole ansatz with magnetic charge $q_m$ satisfying $\exp(2\pi i q_m)=1$ requires $q_m=2(I_3-T_3)$. Here, the $T_a$ generate the $\mathrm{SU}(2)$ rotations in the full gauge group that implement spherical symmetry. The $I_a$ obey the same algebra within the unbroken subgroup and satisfy $[I_a,q_m]=0$. They may also all vanish, as in the Georgi--Glashow example. For $\mathrm{G}=\mathrm{SU}(n)$, the corresponding gauge field configuration in string gauge is
\begin{equation}
    A=T_3(\cos \theta-1) d \varphi+\frac{1}{2}\left[e^{-i \varphi} M_{+}(i d \theta+\sin \theta d \varphi)+\text {h.c.}\right] \, .
\label{eq:WG-profile}
\end{equation}
Here $M_+(r)$ and $M_-(r)=M_+^\dagger(r)$ collect the radial profiles of the off-diagonal gauge fields. To see which fields can appear, write $T_3=\mathrm{diag}(\tau_1,\ldots,\tau_n)$. Spherical symmetry requires $[T_3,M_\pm(r)]=\pm M_\pm(r)$, so we may write \begin{equation}     M_+(r)=\sum_{\tau_a-\tau_b=1} u_{ab}(r) E_{ab} \, . \end{equation} Thus, each nonzero $u_{ab}(r)$ plays the role of the $W$-boson profile in the Georgi--Glashow example. At large radius the matrices approach $M_\pm(\infty)=I_\pm$, where $I_\pm=I_1\pm iI_2$. These monopole solutions are spherically symmetric with respect to $\mathbf{J}=-i\mathbf{r}\times\mathbf{\nabla}+\mathbf{T}$ where $\mathbf{T}=(T_1,T_2,T_3)$ and $[T_i,T_j]=i\varepsilon_{ijk}T_k$. Let us denote the monopole field strength as $G=dA-iA\wedge A$. The component of the field strength which determines the radial magnetic field is
\begin{align}
    G_{\theta\varphi}&=\sin\theta\left ( \mathcal{C}(r)-T_3 \right ) \, ,
\end{align}
where $\mathcal{C}(r):=\frac{1}{2}[M_+(r),M_-(r)]$ satisfies the boundary conditions $\mathcal{C}(0)=T_3$ and $\mathcal{C}(\infty)=I_3$. From this, it is straightforward to check that $\lim_{r\rightarrow\infty}G_{\theta\varphi}=\frac{1}{2}q_m\sin\theta$.

How does this agree with the torus-valued gauge field we started with in Section~\ref{sec:dyon-loops-in-general}? Notice that for $I_a\neq0$, the off-diagonal fields in eq.~\eqref{eq:WG-profile} need not vanish at infinity. In fact, using $T_3=I_3-q_m/2$, we see that the asymptotic gauge field on the northern patch is precisely $q_m a_N$ plus a flat connection in the $\mathrm{SU}(2)$ generated by the $I_a$. Since $[I_a,q_m]=0$, we may gauge away the latter patchwise without affecting the magnetic charge. Moreover, a torus rotation that returns the full profiles to themselves also commutes with $M_\pm(\infty)=I_\pm$, so that this change of gauge leaves the endpoint of the rotation unchanged.

As discussed previously, a collective coordinate transformation in string gauge corresponds to multiplying $W$-bosons by a time-dependent phase. Let us express the off-diagonal matrix of $A$ as $M_+(r)=\sum_i u_i(r)t_i^+$ where $t_i^+=E_{i_0i_1}$ and $i=(i_0,i_1)$. Then, if $X$ contains all of the off-diagonal components of $A$ (the second term in eq.~\eqref{eq:WG-profile}), we may write
\begin{equation}
    X= \frac{1}{\sqrt{2}}\sum_i \left ( W^{(i)}t_i^-+{W^{(i)}}^*t_i^+ \right ),
\end{equation}
where the profiles of the $W$-bosons are given by $W^{(i)}=-\frac{1}{\sqrt{2}}u_i^*(r)e^{i\varphi}(id\theta-\sin\theta d\varphi)$. In terms of the generators $t_i^3= E_{i_0i_0}-E_{i_1i_1}$, which satisfy $[t^3_i,t_i^\pm]=\pm2 t_i^\pm$, the monopole matrix may then be expressed as
\begin{equation}
    q_m=2\left [\mathcal{C}(\infty)-\mathcal{C}(0) \right ] = \sum_{i\in\mathbb{\mathcal{B}}} q_m^{i}t_i^3 \, , \label{eq:Qmg}
\end{equation}
where we take $\mathcal B=\{(a,a+1)\mid a=1,\ldots,n-1\}$, so that $q_m^i$ are the integer components of the magnetic charge in the simple coroot basis introduced above. We now use this monopole to construct a dyon loop on $S^4$ as in Section~\ref{sec:dyon-loops-in-general}. The explicit monopole profiles let us determine which windings $\xi_w$ are allowed. After one turn, the rotation $e^{2\pi i\xi_w}$ must preserve the full monopole core. For each such winding, the loop constructed in Section~\ref{sec:dyon-loops-in-general} carries instanton number $I_{\mathrm{UV}}=\mathrm{Tr}[q_m\xi_w]$.

We can also see how this pairing arises for a straight dyon on $\mathbb R^3\times S^1$. Writing $x_4$ for the periodic Euclidean time coordinate, a gauge rotation acts on the monopole profiles as
\begin{equation}
    M_\pm(r)\rightarrow \mathfrak{M}_\pm(r,x_4)=U(x_4)M_\pm(r)U(x_4)^{-1} \quad\text{ where }\quad U(x_4)=e^{i\Lambda(x_4)} \, .
\label{eq:general-cc}
\end{equation}
The new gauge field is now given by 
\begin{equation}
    A\rightarrow A_\mathrm{D}=T_3(\cos \theta-1) d \varphi+\frac{1}{2}\left[e^{-i\varphi} \mathfrak{M}_{+}(i d \theta+\sin \theta d \varphi)+\text {h.c.}\right]+\mathcal{J}(r)dx_4 \, ,
\label{eq:generalized-JZ-dyon}
\end{equation} 
where we again use $\mathcal{J}(r)$ to describe the electric profile. As described in \cite{Abouelsaood:1982dz,Nelson:1983bu,Nelson:1983em,Nelson:1983fn}, performing collective coordinate transformations with respect to generators that do not commute with $q_m$ generally do not provide any new physical collective coordinates. Let us therefore take $\Lambda(x_4)=\sum_{i\in\mathcal B}\sigma_i(x_4)t_i^3$. Here the $\sigma_i$ parameterize rotations in the gauge torus. The independent core phases that play the role of the $\sigma^a$ of Section~\ref{sec:dyon-worldline-and-integers-general} will be denoted by $\chi_a$ below. In the notation of the previous sections, closure requires $e^{i[\Lambda(T)-\Lambda(0)]}\in S_{\mathcal C}$ for the full core, including both the gauge and Higgs fields. Presuming that $A_\mathrm{D}=\mathcal{A}+\mathcal{X}$, where $\mathcal{A}$ and $\mathcal{X}$ are the strictly diagonal and off-diagonal components of $A_\mathrm{D}$, we then find that $\mathcal{A}_\mu=\sum_i \mathcal{A}_\mu^{(i)}t_i^3$ and
\begin{equation}
    \mathcal{X}_\mu=U(x_4)X_\mu U(x_4)^{-1}=\frac{1}{\sqrt{2}}\sum_i \left ( e^{-i\chi_i(x_4)}W_\mu^{(i)}t_i^-+e^{i\chi_i(x_4)}{W_\mu^{(i)}}^*t_i^+ \right ) \, .
\end{equation}
Here we can read off $\chi_i$ directly from the matrix entry in which the field appears. If ${W^{(i)}}^*$ multiplies $E_{ab}$, then $UE_{ab}U^{-1}=e^{i(\Lambda_{aa}-\Lambda_{bb})}E_{ab}$, so writing $i=(a,b)$ we have
\begin{equation}
    \chi_i=\sum_j s_{ij}\sigma_j \, , \qquad
    s_{ij}=(t_j^3)_{aa}-(t_j^3)_{bb} \, .
\end{equation}
Noting that the dyon field strength, which we may denote as $\mathcal{G}=dA_\mathrm{D}-iA_\mathrm{D}\wedge A_\mathrm{D}$, may be written as
\begin{equation}
    \mathcal{G}_{\mu \nu}=\mathcal{F}_{\mu \nu}+{D_\mu^{\mathcal{A}} \mathcal{X}_\nu-D_\nu^{\mathcal{A}} \mathcal{X}_\mu}-i\left[\mathcal{X}_\mu, \mathcal{X}_\nu\right],
\label{eq:G}
\end{equation}
where $\mathcal{F}=d\mathcal{A}$ and $D_\mu^{\mathcal{A}}=\partial_\mu-i\left[\mathcal{A}_\mu, \cdot\right]$, it is straightforward to see that the kinetic term for the $W$-bosons is given by
\begin{equation}
    \mathcal{L}\supset\frac{1}{2 g^2} \sum_i\left|D_\mu W_\nu^{(i)}-D_\nu W_\mu^{(i)}\right|^2 .
\end{equation}
where $D_\mu W_\nu^{(i)}=\partial_\mu W_\nu^{(i)} -i\sum_j(q_W)_{ij}\mathcal A_\mu^{(j)}W_\nu^{(i)}$. Since $W^{(i)}$ carries the phase $e^{-i\chi_i}$, its charge under the $j$th torus generator is $(q_W)_{ij}=-s_{ij}$.

With the asymptotic holonomy chosen in Appendix~\ref{app:instanton-derivation}, the straight dyon has instanton number
\begin{equation}
    I=\frac{1}{8\pi^2}\int\text{tr}(\mathcal{G}\wedge\mathcal{G})=\frac{1}{8\pi^2}\int
   \left[\text{Tr}(\mathcal F\wedge\mathcal F)
         +\dd\Theta_{\mathcal X}\right]=\boldsymbol{q}_m^\top K\boldsymbol{\xi}_w \, ,
\label{eq:dyon-loop-instanton}
\end{equation}
where we have taken $\sigma_i(x_4)=-\mu_i x_4$ and defined $\xi_w^{(i)}=\frac{\mu_i T}{2\pi}$, which is consistent with eq.~\eqref{eq:general-instanton-charge}. As shown in Appendix~\ref{app:instanton-derivation}, the boundary conditions on the electric profile imply that the integral of $\dd\Theta_{\mathcal X}$ vanishes, where $\Theta_{\mathcal X}=\mathrm{Tr}(\mathcal X\wedge D_{\mathcal A}\mathcal X)$. Notice that for $I_a\neq0$, the flux of $\mathcal F$ through the sphere in this gauge is $-4\pi T_3$, whereas the flux of the full field strength at infinity is $2\pi q_m$. The two calculations nevertheless give the same instanton number.

For $\dot\Lambda=\mu T_3$, we have $\mathrm{Tr}[q_m I_3]=0$ since $q_m$ commutes with the $I_a$ and $I_3=[I_+,I_-]/2$. Hence, we obtain $I=\frac{n}{2}\mathrm{Tr}(q_m^2)$ where $n=\frac{\mu T}{2\pi}\in\mathbb Z$.\footnote{Under the rotation $U(T)=e^{i\mu T T_3}$, the profiles $M_\pm$ pick up phases $e^{\pm i\mu T}$. Hence, the profiles return to themselves precisely when $n=\mu T/(2\pi)\in\mathbb Z$. As in the Georgi--Glashow example, this need not mean that $U(T)$ is the identity.} In comparing the two calculations, the winding along increasing $x_4$ has the opposite orientation to the boundary of the exterior disk in Section~\ref{sec:dyon-loops-in-general}. Thus $\xi_w=-[\Lambda(T)-\Lambda(0)]/(2\pi)=-nT_3$, and we recover the same $\mathrm{Tr}[q_m\xi_w]$ as for the loop on $S^4$.

\subsubsection{The Worldline $\theta$ Term}\label{sec:dyon-worldline-GG}

Before turning to explicit examples, let us see how the dyon field configurations of the previous subsection also allow us to derive the worldline $\theta$ term of Section~\ref{sec:worldline-action-and-exterior-instanton-charge} directly from the bulk~\cite{Garcia-Valdecasas:2024cqn}. We begin with
\begin{equation}
S_{\mathrm{bulk},E,\theta}=\frac{i\theta}{8 \pi^2} \int \text{Tr}(\mathcal{G} \wedge \mathcal{G})=\frac{i\theta}{4 \pi^2} \int \dd x_4\,\dd^3x \text{Tr}\left[\left(D_i A_4-\dot{A}_i\right) B_i\right] \, .
\label{eq:S-theta-GG}
\end{equation}
Here $B_i=\tfrac12\varepsilon_{ijk}\mathcal{G}_{jk}$ and we have suppressed the subscript in $A_\mathrm{D}$. Since
$\dot A_i=D_i\dot\Lambda$ and $D_iB_i=0$, at fixed $x_4$ we have
\begin{equation}
 \int\dd^3x\,\text{Tr}\big[(D_iA_4-\dot A_i)B_i\big]
 =\oint\dd S_i\,\text{Tr}\big[(A_4-\dot\Lambda)B_i\big]
 =2\pi\,\text{Tr}\big[q_{ m}\big(A_4(\infty)-\dot\Lambda\big)\big]\, .
\end{equation}
Writing the result on $\gamma$ with the orientation of the exterior disk and restoring the background gauge field along the loop, we obtain
\begin{equation}
    S_{\gamma,E,\theta}
    =\frac{i}{2\pi}\int_\gamma\theta\,\nu^a D\chi_a \, ,
    \qquad
    D\chi_a=\dd\chi_a-\sum_j S_{aj}\mathcal A^{(j)} \, .
    \label{eq:general-dyon-action}
\end{equation}
Here the $\chi_a$ are a choice of independent $2\pi$-periodic core phases, and $S_{aj}$ gives their charges under the torus rotations. As in Section~\ref{sec:dyon-worldline-and-integers-general}, the coefficient of each phase is fixed by $S^{\mathrm T}\nu=Kq_m$, where $K_{ij}=\mathrm{Tr}[t_i^3t_j^3]$. In the two examples below, the chosen generators and phases give $S=K$, so $\nu$ is simply the vector of magnetic charge components in this basis.

Since the coefficients $\nu^a$ are integers, we may choose a basis of the periodic angles in which only one angle couples to $\theta$. The kinetic term can still involve several independent angles, provided the corresponding rotations have finite, nonzero inertia at fixed asymptotic fields, as described in Section \ref{sec:worldline-action-and-exterior-instanton-charge} and Appendix \ref{app:instanton-derivation}. For example, in the radial ansatz of Appendix~\ref{app:instanton-derivation}, finiteness of the action requires $[\mathcal J(\infty)-\dot\Lambda,I_a]=0$. Thus, had we insisted on $\mathcal J(\infty)=0$, we would have had to restrict ourselves to rotations satisfying $[\dot\Lambda,I_a]=0$. In the following two examples, we shall see what difference this makes.

\subsubsection{$\mathrm{SU}(3)\rightarrow[\mathrm{SU}(2)\times\mathrm{U}(1)]/\mathbb{Z}_2$}

Let us now discuss some explicit examples. We will first discuss the case of $\mathrm{SU}(3)\rightarrow\mathrm{U}(2)$, where the vacuum expectation value of the adjoint Higgs $\Phi$ described in Section \ref{sec:generalized-GG} is
\begin{equation}
    \langle \Phi \rangle=\text{diag}(-2,1,1) \, ,
\end{equation}
such that the unbroken $\mathrm{SU}(2)$ gauge group acts on the lower-right $2\times2$ block. For this theory, standard 't Hooft Polyakov monopoles are characterized by eq.~\eqref{eq:SU(n)-to-U(n-1)-monopoles} for $q_m^\text{tot}=1$. To help illustrate the points of the previous section, we will consider the simplest example of a non 't Hooft-Polyakov monopole, namely $q_m=(2,-1,-1)$. In the BPS limit, a spherically symmetric solution is known for this charge~\cite{Bais:1978yh,Wilkinson:1978zh}. In this case, we have $q_m=2(I_3-T_3)$ where $T_3=\text{diag}(-1,0,1)$ and $I_3=\frac{1}{2}\text{diag}(0,-1,1)$. Hence, there are two nonzero $W$-boson profiles. Let us see how their phases transform under a torus rotation. Defining $t_{ij}^3=E_{ii}-E_{jj}$ and following the discussion of Section \ref{sec:instanton-number-from-dyon-loop}, we may perform the collective coordinate transformation $U(x_4)=e^{i\Lambda(x_4)}$ where $\Lambda(x_4)=\sigma_{12}t_{12}^3+\sigma_{23}t_{23}^3$, such that the off-diagonal component of the gauge field for the monopole becomes
\begin{equation}
    X=\frac{1}{\sqrt{2}}\begin{pmatrix}
    0 & W_{12}^* & 0 \\
    W_{12} & 0 & W_{23}^* \\
    0 & W_{23} & 0
    \end{pmatrix}\longmapsto \mathcal{X}=\frac{1}{\sqrt{2}}\begin{pmatrix}
    0 & e^{i\chi_{12}}W_{12}^* & 0 \\
    e^{-i\chi_{12}}W_{12} & 0 & e^{i\chi_{23}}W_{23}^* \\
    0 & e^{-i\chi_{23}}W_{23} & 0
    \end{pmatrix} \, ,
\end{equation}
where $\chi_{12}=2\sigma_{12}- \sigma_{23}$ and $ \chi_{23}=2\sigma_{23}-\sigma_{12}$, and we recall that $\mathcal{X}=UXU^{-1}$. Then, taking $\sigma_{12}=-\mu_{12}x_4$ and $\sigma_{23}=-\mu_{23}x_4$ and noting that $q_m=2 t_{12}^3+t_{23}^3$, we find that
\begin{equation}
    \boldsymbol{q}_m=\binom{2}{1} \quad \text{ and } \quad K=\left(\begin{array}{cc}
2 & -1 \\
-1 & 2
\end{array}\right) \, ,
\end{equation}
From eq.~\eqref{eq:general-instanton-charge}, the instanton number of the loop on $S^4$ is then
\begin{equation}
    I=\boldsymbol{q}_m^\top K\boldsymbol{\xi}_w=3\xi_w^{(12)} \, .
\end{equation}
Which windings are allowed for this monopole? From the phases of $W_{12}$ and $W_{23}$ above, we see that both fields return to themselves after one turn provided $2\xi_w^{(12)}-\xi_w^{(23)}\in\mathbb{Z}$ and $2\xi_w^{(23)}-\xi_w^{(12)}\in\mathbb{Z}$. For example, we may take $\xi_w^{(12)}=1/3$ and $\xi_w^{(23)}=2/3$. With this choice, the phase of $W_{12}$ stays fixed while that of $W_{23}$ winds once. After one turn the rotation is $e^{2\pi i/3}\mathbf{1}_3$, which acts trivially on all the adjoint fields. This gives a dyon loop with $I=1$. Finally, following eq.~\eqref{eq:general-dyon-action}, the dyon worldline action is
\begin{equation}
    S_{\gamma,E,\theta}
    =\frac{3i}{2\pi}\int_\gamma\theta
      \left(\dd\sigma_{12}-\mathcal A^{12}\right)
    =\frac{i}{2\pi}\int_\gamma\theta
      \left(2D\chi_{12}+D\chi_{23}\right) \, .
\end{equation}
where $\mathcal{A}=\mathcal{A}^{12} t_{12}^3+\mathcal{A}^{23} t_{23}^3$ is the Abelian component of the dyon gauge field, and the covariant derivatives are given by
\begin{equation}
    D \chi_{12}=d \chi_{12}-2\mathcal{A}^{12}+\mathcal{A}^{23}\quad \text{ and } \quad D \chi_{23}=d \chi_{23}+\mathcal{A}^{12}-2\mathcal{A}^{23}\, .
\end{equation}
For the corresponding straight dyon, Appendix~\ref{app:instanton-derivation} gives $\mathcal{J}(\infty)=-\dot{\chi}_{23}I_3$, which is nonzero for the winding chosen above. In fact, the holonomy around the time circle is $e^{iT\mathcal J(\infty)}=\mathrm{diag}(1,-1,-1)$. What would we have found had we insisted on $\mathcal J(\infty)=0$? Writing $w_{ij}$ for the winding of $\chi_{ij}$ along $\gamma$, we have $I=2w_{12}+w_{23}$. Since $\dot\chi_{23}$ would have had to vanish, we would have missed precisely the odd instanton numbers within this ansatz. No such restriction arises in our construction on $S^4$.

\subsubsection{$\mathrm{SU}(5) \rightarrow[\mathrm{SU}(3)_\mathrm{C} \times \mathrm{SU}(2)_\mathrm{L} \times \mathrm{U}(1)_\mathrm{Y}] / \mathbb{Z}_6$}

Next, we consider the Standard Model gauge group before electroweak symmetry breaking
\begin{equation}
    G_\text{SM}=\frac{\mathrm{SU}(3)_\mathrm{C} \times \mathrm{SU}(2)_\mathrm{L} \times \mathrm{U}(1)_\mathrm{Y}}{\Gamma} \, ,
\end{equation}
where the quotient $\Gamma\in\{1,\mathbb{Z}_2,\mathbb{Z}_3,\mathbb{Z}_6\}$ is fixed by the grand unification, which in turn determines the allowed spectrum of monopoles. In general, stable monopoles must take the form
\begin{equation}
    q_m=\alpha t_\mathrm{Y}+\beta t_\mathrm{L}^3+\gamma t_\mathrm{C}^8 \, ,
\label{eq:hypercharge-monopoles}
\end{equation} 
where $t_\mathrm{Y}$ is the hypercharge generator, $t_\mathrm{L}^3=\text{diag}(1/2,-1/2)\in\mathfrak{su}(2)_\mathrm{L}$ is the weak isospin generator, and $t_\mathrm{C}^8=\text{diag}(1/3,1/3,-2/3)\in\mathfrak{su}(3)_\mathrm{C}$ is the color hypercharge generator. Brandt-Neri stability requires that
\begin{equation}
    \beta \in\{0,1\}, \quad \gamma \in\{0, \pm 1\} \, .
\end{equation}
while Dirac quantization requires $\beta\equiv\alpha\bmod 2$ and $\gamma\equiv\alpha\bmod 3$. Furthermore, for a given quotient $\Gamma$, we must have $\alpha\in(6/|\Gamma|)\mathbb Z$. Thus, for $\Gamma=1,\mathbb Z_2,\mathbb Z_3$ and $\mathbb Z_6$, the smallest positive values of $\alpha$ are $6,3,2$ and $1$, respectively. After electroweak symmetry breaking, the long-range field of an isolated monopole has no $Z$ component. The weak and hypercharge components of this long-range field therefore agree, giving
\begin{equation}
    q_m=n t_{\mathrm{em}}+\gamma t_\mathrm{C}^8\, , \quad t_{\mathrm{em}}=t_\mathrm{Y}+t_\mathrm{L}^3\, , \quad n=\alpha \, .
\end{equation}
For the case of $\mathrm{SU}(5)$ unification~\cite{Georgi:1974sy}, the quotient is $\Gamma=\mathbb{Z}_6$, which allows for the maximum allowed spectrum of monopoles: one for each integer value of $\alpha$. Of the first 6 hypercharge monopoles, $\alpha=1,2,3,6$ allow spherically symmetric monopole solutions following the criterion in~\cite{Wilkinson:1977yq}. Following the convention that $\mathrm{SU}(3)_\mathrm{C}$ and $\mathrm{SU}(2)_\mathrm{L}$ lie in the upper-left and lower-right blocks of $\mathrm{SU}(5)$, and that the hypercharge generator is given by $t_\mathrm{Y}=\operatorname{diag}\left(-\frac{1}{3},-\frac{1}{3},-\frac{1}{3}, \frac{1}{2}, \frac{1}{2}\right)$, the corresponding $I_3$ and $T_3$ generators are given in Table \ref{tab:SU(5)-monopoles}. Such monopoles are discussed in \cite{Gardner:1983uu}.
\begin{table}[]
    \centering
    \begin{tabular}{|l|l|l|l|}
         \hline
         $\alpha$ & $q_{\text{m}}$ & $2T_3$ & $2I_3$ \\ \hline
         1 & $\text{diag}(0,0,-1,1,0)$ & $\text{diag}(0,0,1,-1,0)$ & $\text{diag}(0,0,0,0,0)$ \\
         2 & $\text{diag}(-1,-1,0,1,1)$ & $\text{diag}(1,1,0,-1,-1)$ & $\text{diag}(0,0,0,0,0)$ \\
         3 & $\text{diag}(-1,-1,-1,2,1)$ & $\text{diag}(2,1,0,-2,-1)$ & $\text{diag}(1,0,-1,0,0)$ \\
         4 & $\text{diag}(-1,-1,-2,2,2)$ & $-$ & $-$ \\
         5 & $\text{diag}(-2,-2,-1,3,2)$ & $-$ & $-$ \\
         6 & $\text{diag}(-2,-2,-2,3,3)$ & $\text{diag}(4,2,0,-2,-4)$ & $\text{diag}(2,0,-2,1,-1)$ \\ \hline
    \end{tabular}
    \caption{In $\mathrm{SU}(5)$ unification, the charge matrices shown for the first six hypercharge monopoles identified in eq.~\eqref{eq:hypercharge-monopoles} satisfy the Brandt--Neri criterion. According to the criterion of Wilkinson and Goldhaber~\cite{Wilkinson:1977yq}, a spherically symmetric monopole must satisfy $q_m=2(I_3-T_3)$, where the $I_a$ and $T_a$ obey the $\mathrm{SU}(2)$ algebra in the unbroken and full gauge groups, respectively. The $I_3$ and $T_3$ generators for the $\alpha=1,2,3$ and $6$ monopoles are identified above. For the charge matrices shown for $\alpha=4$ and $5$, no such spherical embedding exists.}
    \label{tab:SU(5)-monopoles}
\end{table}

As in the previous example, the spectrum of monopoles includes a 't Hooft Polyakov monopole (the $\alpha=1$ monopole), which is sufficient to access all integer instantons in the UV. For the purposes of illustrating the points made in the previous sections, let us discuss the $\alpha=3$ case as an explicit example. Following Section \ref{sec:instanton-number-from-dyon-loop}, we may perform the collective coordinate transformation $U(x_4)=e^{i\Lambda(x_4)}$ where $\Lambda=\sigma_{13} t_{13}^3+\sigma_{34} t_{34}^3+\sigma_{25} t_{25}^3$, such that the off-diagonal component of the gauge field for the dyon is
\begin{equation}
    \mathcal{X}=\frac{1}{\sqrt{2}}\left(\begin{array}{ccccc}
0 & 0 & e^{i \chi_{13}} W_{13}^* & 0 & 0 \\
0 & 0 & 0 & 0 & e^{i \chi_{25}} W_{25}^* \\
e^{-i \chi_{13}} W_{13} & 0 & 0 & e^{i \chi_{34}} W_{34}^* & 0 \\
0 & 0 & e^{-i \chi_{34}} W_{34} & 0 & 0 \\
0 & e^{-i \chi_{25}} W_{25} & 0 & 0 & 0
\end{array}\right)\, ,
\end{equation}
where $\chi_{13}=2\sigma_{13}- \sigma_{34}$, $\chi_{34}=2\sigma_{34}- \sigma_{13}$ and $\chi_{25}=2\sigma_{25}$. Then, taking $\sigma_{ij}=-\mu_{ij}x_4$ and noting that $q_m=-t_{13}^3-2 t_{34}^3-t_{25}^3$, we have
\begin{equation}
    \boldsymbol{q}_m=\left(\begin{array}{l}
-1 \\
-2 \\
-1
\end{array}\right)\quad \text{ and } \quad K=\left(\begin{array}{ccc}
2 & -1 & 0 \\
-1 & 2 & 0 \\
0 & 0 & 2
\end{array}\right),
\end{equation}
with respect to the generators $t_{13}^3$, $t_{34}^3$ and $t_{25}^3$. Hence, given $\xi_w^{(ij)}=\frac{\mu_{ij}T}{2\pi}$ with quantization conditions $2 \xi_w^{(13)}-\xi_w^{(34)} \in \mathbb{Z}$, $2 \xi_w^{(34)}-\xi_w^{(13)} \in \mathbb{Z}$ and $2 \xi_w^{(25)} \in \mathbb{Z}$, the instanton number is
\begin{equation}
    I=\boldsymbol{q}_m^{\top} K \boldsymbol{\xi}_w=-3 \xi_w^{(34)}-2\xi_w^{(25)} \, .
\end{equation}
For example, let us take $\xi_w^{(13)}=\xi_w^{(34)}=0$ and $\xi_w^{(25)}=-1/2$. In this case, only the phase of $W_{25}$ winds. After one turn the rotation is $\mathrm{diag}(1,-1,1,1,-1)$. Since the second and fifth entries have the same sign, $W_{25}$ returns to itself. The rotation also preserves $W_{13}$, $W_{34}$, and the diagonal Higgs field. We may therefore use this winding in the construction of Section~\ref{sec:dyon-loops-in-general}, giving a dyon loop with $I=1$. Another winding with the same instanton number is $(\xi_w^{(13)},\xi_w^{(34)},\xi_w^{(25)})=(0,-1,1)$. For the straight dyon, the asymptotic electric profile satisfies $\mathcal{J}(\infty)=\dot{\chi}_{13}I_3$, as shown in Appendix~\ref{app:instanton-derivation}. For the first winding, $\chi_{13}$ stays fixed, while for the second it winds once. The corresponding holonomies $e^{iT\mathcal J(\infty)}$ are therefore $\mathbf{1}_5$ and $\mathrm{diag}(-1,1,-1,1,1)$, respectively. Unlike in the previous example, we can thus obtain a unit of instanton number even if we insist on $\mathcal J(\infty)=0$ within this ansatz.

Finally, following eq.~\eqref{eq:general-dyon-action}, the dyon worldline action is
\begin{equation}
    S_{\gamma,E,\theta}
    =-\frac{i}{2\pi}\int_\gamma\theta
      \left(3D\sigma_{34}+2D\sigma_{25}\right)
    =-\frac{i}{2\pi}\int_\gamma\theta
      \left(D\chi_{13}+2D\chi_{34}+D\chi_{25}\right) \, .
\end{equation}
where $D\sigma_{ij}=d\sigma_{ij}-\mathcal{A}^{ij}$ and the covariant derivatives for $\chi$ are given by
\begin{equation}
    D \chi_{13}=d \chi_{13}-2\mathcal{A}^{13}+ \mathcal{A}^{34}, \quad D \chi_{34}=d \chi_{34}+ \mathcal{A}^{13}-2\mathcal{A}^{34}, \quad D \chi_{25}=d \chi_{25}-2\mathcal{A}^{25} .
\end{equation}
In this example we can read off the single angle that couples to $\theta$ directly. Taking $\eta_1=-\chi_{13}-2\chi_{34}-\chi_{25}$, we have $D\eta_1=\dd\eta_1+3\mathcal A^{34}+2\mathcal A^{25}$, and hence $S_{\gamma,E,\theta}=(i/2\pi)\int_\gamma\theta D\eta_1$.

It is also useful to compare this result with the quantization of instanton number in the unbroken gauge group. For a gauge field that reduces to $[\mathrm{SU}(3)_\mathrm{C}\times \mathrm{SU}(2)_\mathrm{L}\times\mathrm{U}(1)_\mathrm{Y}]/\mathbb Z_6$ over a closed four-manifold, the $\mathrm{SU}(5)$ instanton number decomposes as
\begin{align}
    I&=\frac{\text{Tr}(\hat{t}_\mathrm{Y}^2)}{8 \pi^2} \int F_\mathrm{Y} \wedge F_\mathrm{Y}+\frac{1}{8 \pi^2} \int \text{Tr}\left(F_\mathrm{L} \wedge F_\mathrm{L}\right)+\frac{1}{8 \pi^2} \int \text{Tr}\left(F_\mathrm{C} \wedge F_\mathrm{C}\right) \, ,
\label{eq:SU(5)-instanton}
\end{align}
where $F_\mathrm{L}$ and $F_\mathrm{C}$ are the $\mathrm{SU}(2)_\mathrm{L}$ and $\mathrm{SU}(3)_\mathrm{C}$ field strengths, respectively, $F_\mathrm{Y}$ is the field strength for $\mathrm{U}(1)_\mathrm{Y}$ such that the hypercharges are integrally quantized, and $\hat{t}_\mathrm{Y}=6t_\mathrm{Y}$ is the integrally quantized hypercharge generator.\footnote{If $A_\mathrm{Y}^\text{UV}$ and $A_\mathrm{Y}^\text{IR}$ are the UV and IR hypercharge fields, then we have used $A_\mathrm{Y}^\text{UV}t_\mathrm{Y}=\frac{1}{6}A_\mathrm{Y}^\text{UV}6t_\mathrm{Y}=A_\mathrm{Y}^\mathrm{IR}\hat{t}_{{\mathrm{Y}}}$ such that the charges of $A_\mathrm{Y}^\mathrm{IR}$ are integral} To see how the quotient relates the three fluxes, let $c_Y\in H^2(\mathcal M,\mathbb Z)$ be the first Chern class of the charge-six hypercharge line bundle. Its image in real cohomology is $[6F_\mathrm{Y}/(2\pi)]$. With our choice of center generators, its reductions modulo two and three give the weak and color obstruction classes~\cite{Choi:2023pdp}
\begin{equation}
    c_Y \bmod 2 = w_2^{(\mathrm L)} \, , \qquad
    c_Y \bmod 3 = w_2^{(\mathrm C)} \, .
\end{equation}
Here $w_2^{(\mathrm L)}$ and $w_2^{(\mathrm C)}$ measure the discrete magnetic fluxes of $\mathrm{SU}(2)_\mathrm{L}/\mathbb Z_2$ and $\mathrm{SU}(3)_\mathrm{C}/\mathbb Z_3$, respectively, as reviewed in Appendix~\ref{app:SW-classes}. Although the individual terms can be fractional, their sum in eq.~\eqref{eq:SU(5)-instanton} is an integer, in agreement with Table~1 of ref.~\cite{Cordova:2023her}. A similar statement holds for Pati-Salam and trinification, noting that $w_2^{(\mathrm{L})}=0$ in the former case (due to the $\mathbb{Z}_3$ quotient) and $w_2^{(\mathrm{C})}=0$ in the latter case (due to the $\mathbb{Z}_2$ quotient). 

\subsection{Non-Adjoint Higgsing} 

In this section, we discuss examples in which the Higgs field lives in a non-adjoint representation of the UV gauge group, including the phenomenologically relevant example of Pati-Salam unification. In these examples, the set of possible spherically symmetric monopole solutions include 't Hooft Polyakov solutions, which are permitted following the criterion of Bais and Laterveer \cite{Bais:1988fn}.\footnote{Alternative spherically symmetric monopole solutions were discussed for $\mathrm{SU}(4)\rightarrow\mathrm{SO}(4)$ in \cite{Quadros:2024lmh} for example.} 

\subsubsection{$\mathrm{SU}(n)\rightarrow\mathrm{SO}(n)$} \label{sec:SU(n)-to-SO(n)}

It is possible to Higgs $\mathrm{SU}(n)$ to $\mathrm{SO}(n)$ using a rank-2 symmetric Higgs field~\cite{Li:1973mq}. Namely, if $\Phi$ is the Higgs field and $\langle \Phi \rangle=v\mathds{1}$, then the condition for invariance of $\langle \Phi \rangle$ under the symmetry is
\begin{equation}
    U\langle\Phi \rangle U^\top=\langle \Phi \rangle\rightarrow UU^\top=\mathds{1} ,
\end{equation}
which implies that the unbroken group is $\mathrm{SO}(n)$. Following \cite{Bais:1988fn,Garcia-Valdecasas:2024cqn}, we may construct a monopole solution for the non-adjoint Higgs field by identifying a \textit{Bogomol’nyi embedding} $\overline{\mathrm{G}}\subset \mathrm{G}$ with respect to which the branching of $\Phi$ includes the adjoint of $\overline{\mathrm{G}}$. The branching of the Higgs field with respect to $\overline{\mathrm{G}}=\mathrm{SU}(2)$ is 
\begin{equation}
    \boldsymbol{\frac{n^2+n}{2}}\rightarrow\mathbf{3}\oplus(n-2)\times\mathbf{2}\oplus\sum_{j=1}^{n-2}j\times\mathbf{1} \, ,
\end{equation}
which includes the adjoint representation $\mathbf{3}$ of $\overline{\mathrm{G}}=\mathrm{SU}(2)$. For example, for $n=3$, the branching rule is $\mathbf{6}\rightarrow\mathbf{3}\oplus\mathbf{2}\oplus\mathbf{1}$. For $\langle\Phi\rangle=v\mathds{1}$, both the triplet and singlet parts of the Higgs field acquire vacuum expectation values. In the Bogomol'nyi limit, the singlet part stays constant throughout the monopole core, so we need only solve the usual Bogomol'nyi equation for the triplet. As described in \cite{Weinberg:2012pjx} for the case of $n=3$, the resulting 't Hooft-Polyakov monopoles are $\mathbb{Z}_2$ monopoles, as expected from the homotopy relation
\begin{equation}
    \pi_2\left ( \frac{\mathrm{SU}(n)}{\mathrm{SO}(n)} \right )=\pi_1\left ( \mathrm{SO}(n) \right )=\mathbb{Z}_2\, , \quad n>2 \, .
\label{eq:Z2-homotopy}
\end{equation}
Such a homotopy relation depicts monopoles with $\mathbb{Z}_2$ topological charge, such that a combination of two 't Hooft-Polyakov monopoles is topologically trivial \cite{Weinberg:2012pjx}. 

Let us now discuss the correspondence to instantons. Generally, the unbroken $\mathrm{SO}(n)$ generators are given by \cite{Kneipp:2009mv}
\begin{equation}
    t_{ij}^3=-i\left ( E_{ij}-E_{ji} \right )\, ,\quad i<j\, .
\label{eq:Z2-cartan}
\end{equation}
A valid 't Hooft Polyakov embedding may be constructed using any of the generators given in eq.~\eqref{eq:Z2-cartan}, and two monopoles constructed out of different $\mathrm{SO}(n)$ generators are related by a constant gauge rotation in the unbroken $\mathrm{SO}(n)$, which is consistent with eq.~\eqref{eq:Z2-homotopy}. Let us now take this monopole around a loop on $S^4$. Writing $T_3=t_{ij}^3/2$, we have $q_m=-2T_3$ and may take the winding to be $\xi_w=-wT_3$ with $w\in\mathbb{Z}$. To see why a single winding is allowed, recall that the only Higgs components present in the monopole core are the triplet and the singlets of the embedded $\mathrm{SU}(2)$. After one turn the rotation is the nontrivial center element of this $\mathrm{SU}(2)$, which acts trivially on both these components and the monopole gauge field. The instanton number of the loop is therefore
\begin{equation}
    I=\mathrm{Tr}[q_m\xi_w]=2w\,\mathrm{Tr}[T_3^2]=w \, .
\end{equation}
For $n=3$, how does this result fit with the familiar statement that $\mathrm{SO}(3)$ instantons can carry fractional instanton number? Suppose first that the unbroken $\mathrm{SO}(3)$ gauge field is defined everywhere on a closed four-manifold $\mathcal M$. Since the fundamental of $\mathrm{SU}(3)$ transforms as the triplet of $\mathrm{SO}(3)$, the two trace normalizations give a factor of four. We then have
\begin{equation}
    I_{\mathrm{UV}}=4I_{\mathrm{SO}(3)} \, , \qquad
    I_{\mathrm{SO}(3)}\equiv
    \frac{1}{4}\int_{\mathcal M}\mathcal P(w_2)\pmod{1} \, .
\end{equation}
Here, $w_2\in H^2(\mathcal{M},\mathbb{Z}_2)$ is the second Stiefel-Whitney class (see Appendix \ref{app:SW-classes} or \cite{Bhardwaj:2023kri} for a review), which satisfies $\oint_\Sigma w_2\in\{0,1\}$ for any closed 2-cycle $\Sigma$, and $\mathcal{P}$ is the Pontryagin square operation.\footnote{In our case, the Pontryagin square operation maps $w_2$ to $\tilde{w}_2 \cup \tilde{w}_2-\tilde{w}_2 \cup_1 \delta \tilde{w}_2$ where $\delta:C^i\rightarrow C^{i+1}$ is the coboundary operator, $\cup_i: C^p \times C^q \rightarrow C^{p+q-i}$ is the higher-cup product and $\tilde{w}_2$ is the integer lift of $w_2$. See \cite{Whitehead1949,Benini:2018reh} for more details.} For the dyon loop constructed above, the unbroken $\mathrm{SO}(3)$ gauge field describes the region exterior to the monopole core. We can therefore evaluate $w_2$ on a two-sphere linking the loop. Writing $f$ for the Abelian field strength along the integral generator $t_{ij}^3$, we have
\begin{equation}
    \int_{S^2} w_2
    = \frac{1}{2\pi}\int_{S^2} f \pmod{2} \, .
\end{equation}
For our monopole the flux is odd, giving precisely the $\mathbb Z_2$ magnetic charge in eq.~\eqref{eq:Z2-homotopy}. This charge is the same for every winding of the core. To determine the instanton number of the full $\mathrm{SU}(3)$ configuration on $S^4$, we must also specify the winding $w$, which gives $I_{\mathrm{UV}}=w$ as we found above.

\subsubsection{$\mathrm{S U}(4)_\mathrm{C} \times \mathrm{S U}(2)_\mathrm{L} \times \mathrm{S U}(2)_\mathrm{R}\rightarrow [\mathrm{SU}(3)_\mathrm{C} \times \mathrm{SU}(2)_\mathrm{L} \times \mathrm{U}(1)_\mathrm{Y}] / \mathbb{Z}_3 $}

Let us now consider Pati-Salam unification~\cite{Pati:1974yy}. Here, the hypercharge embedding is $t_\mathrm{Y}=\frac{1}{2}t_\mathrm{B-L}+t_\mathrm{R}^3$ where
\begin{equation}
    \quad t_\mathrm{B-L}=\operatorname{diag}\left(\frac{1}{3}, \frac{1}{3}, \frac{1}{3},-1\right) \quad \text{ and } \quad t_\mathrm{R}^3=\text{diag}\left ( \frac{1}{2},-\frac{1}{2} \right ) \, .
\end{equation}
Stable monopoles require $\beta=0$ since the quotient is now $\mathbb{Z}_3$ instead of $\mathbb{Z}_6$. Furthermore, a spherically symmetric monopole with nonzero hypercharge flux must have $|\alpha|=2$. To see this, recall from Section~\ref{sec:instanton-number-from-dyon-loop} that spherical symmetry requires $q_m=2(I_3-T_3)$, where the $I_a$ obey the $\mathfrak{su}(2)$ algebra in the unbroken part of the gauge group. Since only the hypercharge generator has a nonzero projection onto $\mathfrak{su}(2)_\mathrm{R}$, we must have $(I_a)_\mathrm{R}=c_a t_\mathrm{R}^3$ for some constants $c_a$. The $\mathfrak{su}(2)$ commutation relations then immediately imply $c_a=0$. It follows that
\begin{equation}
    \left(T_3\right)_\mathrm{R}=-\frac{1}{2}\left(q_m^{(\alpha)}\right)_\mathrm{R}=-\frac{\alpha}{2} t_\mathrm{R}^3=\operatorname{diag}\left(-\frac{\alpha}{4}, \frac{\alpha}{4}\right) \, .
\end{equation}
where $q_m^{(\alpha)}$ labels the monopole matrix for the monopole with hypercharge component $\alpha$. Hence, only $\alpha=\pm2$ gives an allowed $\mathfrak{su}(2)$ spectrum. For the $\alpha=2$ monopole, with respect to $\mathfrak{su}(4)_\mathrm{C}\oplus\mathrm{su}(2)_\mathrm{L}\oplus\mathfrak{su}(2)_\mathrm{R}$, the full $T_3$ matrix is given by
\begin{equation}
    T_3=\frac{1}{2} \operatorname{diag}(0,0,-1,1) \oplus 0_{2 \times 2} \oplus \frac{1}{2} \operatorname{diag}(-1,1):=-\frac{1}{2}q_\mathrm{C}\oplus 0\oplus -\frac{1}{2}q_\mathrm{R}\, ,
\label{eq:T3-PS}
\end{equation}
and $I_3=0$. Finally, similar to the case of $\mathrm{SU}(n)\rightarrow \mathrm{SO}(n)$ discussed in Section \ref{sec:SU(n)-to-SO(n)}, we may still construct a valid 't Hooft Polyakov solution for this monopole, despite the fact that the Higgs field generally lives in a non-adjoint representation, for the case in which the Higgs field lives in the $(\bar{\mathbf{4}},\mathbf{1},\mathbf{2})$ representation. Namely, as shown in \cite{Craig:2026rdf}, the branching of this Higgs with respect to the $\mathrm{SU}(2)$ embedding for eq.~\eqref{eq:T3-PS} is $(\bar{\mathbf{4}},\mathbf{1},\mathbf{2})\rightarrow\mathbf{3}\oplus\mathbf{1}\oplus2\mathbf{2}$, and only the adjoint and the singlet of this branching acquire a vacuum expectation value. Then, following \cite{Bais:1988fn}, a valid Bogomol’nyi equation exists for the $\alpha=2$ monopole. Precisely, in the Bogomol’nyi limit with equal $\mathrm{SU}(4)_\mathrm{C}$ and $\mathrm{SU}(2)_\mathrm{R}$ gauge couplings, there exists a 't Hooft Polyakov embedding with $\mathrm{SU}(4)_\mathrm{C}$ and $\mathrm{SU}(2)_\mathrm{R}$ gauge fields of the form
\begin{equation}
    A_\mathrm{C}=\frac{1}{2}\left(\begin{array}{cccc}
0 & 0 & 0 & 0 \\
0 & 0 & 0 & 0 \\
0 & 0 & -\omega(\theta,\varphi) & W^* \\
0 & 0 & W & \omega(\theta,\varphi)
\end{array}\right) \quad \text{and} \quad A_\mathrm{R}=\frac{1}{2}\left(\begin{array}{cc}
-\omega(\theta,\varphi) & W^* \\
W & \omega(\theta,\varphi)
\end{array}\right) ,
\end{equation}
where $\omega(\theta,\varphi)=(\cos \theta-1) d \varphi$ and $W=u(r)e^{-i \varphi}(i d \theta+\sin \theta d \varphi)$. Notice that the same $W$ appears in both $A_\mathrm{C}$ and $A_\mathrm{R}$. Thus, the rotation generated by $-T_3=(q_\mathrm{C}/2,0,q_\mathrm{R}/2)$ winds the $W$ phase in both gauge fields together. As in the previous example, after one turn the rotation fixes the monopole gauge field as well as the triplet and singlet Higgs components present in the core. We may therefore take $\xi_w=-wT_3$ with $w\in\mathbb{Z}$.

What instanton number does this give? Since $q_m=(q_\mathrm{C},0,q_\mathrm{R})$, applying eq.~\eqref{eq:general-instanton-charge} to each gauge factor gives
\begin{equation}
    I_\mathrm{C}=\frac{w}{2}\mathrm{Tr}[q_\mathrm{C}^2]=w \, ,
    \qquad I_\mathrm{L}=0 \, , \qquad
    I_\mathrm{R}=\frac{w}{2}\mathrm{Tr}[q_\mathrm{R}^2]=w \, .
\end{equation}
Thus, when the common $W$ phase winds once, the loop carries one unit of instanton number in $\mathrm{SU}(4)_\mathrm{C}$ and one in $\mathrm{SU}(2)_\mathrm{R}$, giving $(I_\mathrm{C},I_\mathrm{L},I_\mathrm{R})=(1,0,1)$.

\section{Conclusions}\label{sec:conclusions}

In this work, we showed how to construct dyon loops with non-trivial instanton number in any Yang--Mills--Higgs theory that admits smooth topological monopole solutions. The instanton number of the dyon loop takes the simple form $I=\mathrm{Tr}[q_m\xi_w]$, where $q_m$ is the magnetic charge of the dyon and $\xi_w$ specifies a winding rotation that closes on the dyon core, or equivalently a flux through the center of the loop. We showed how this same construction can be understood in a dyon worldline theory. In doing so, we clarified how a loop of definite instanton number is related to a physical dyon state of definite electric charge. Finally, we studied concrete examples in theories with adjoint and non-adjoint Higgs fields, including grand unified theories that could provide a UV completion of the Standard Model.

While this work clarifies the topological aspects of dyon loops and their relation to instantons, much remains to be understood about their dynamics. First and foremost, we can now determine which harmonics of an axion potential a given monopole can generate, but computing the amplitudes of these harmonics requires more than the instanton number alone. It would be useful to compare the worldline calculation of these amplitudes with a constrained instanton or lattice calculation in the underlying Yang--Mills--Higgs theory. Such a comparison would help establish how well the worldline description works beyond the approximate regime discussed in Section~\ref{sec:dyon-worldline-and-integers-general}. It would also let us study directly how the contribution of a dyon loop is suppressed as a charged fermion becomes light, should such a fermion be present in the theory. Another question concerns the monopoles themselves. While we studied a number of explicit monopole solutions, it would be interesting to extend the analysis to solutions without spherical symmetry. One could also ask what the smallest nonzero instanton number is that a given monopole can carry once we take all its allowed windings into account. Finally, another area that merits further study is the relation between instantons and dyons in spacetime dimensions other than four, for example in the context of monopole--instantons in three dimensions.

To summarize, the topology of dyon loops sheds light on the connection between monopoles and instantons in quantum field theory. We have seen how this connection arises even in grand unified theories that could describe our universe at high energies. We hope that this study sparks further interest in the structure and dynamics of these topological defects and in the role they play in non-perturbative phenomena.

\section*{Acknowledgments}
We thank Prateek Agrawal, Nathaniel Craig, Isabel Garcia Garcia, Matt Reece, David Tong, and Chong Wang for useful conversations, and Isabel Garcia Garcia for helpful comments on the manuscript. The work of MK is supported in part by grant NSF PHY-2309135 and Simons Foundation International SFI-MPS-T-Institutes-00021142, LB. It has also benefited from the Mitchel Postdoctoral Scholar Career Development Fund and a James Arthur Graduate Assistantship at New York University. We used OpenAI's \texttt{GPT 6 Astra} to assist with editing, constructing figures, and auditing drafts, with all outputs verified independently by the authors.

\appendix

\section{Monopole Topology implies Instanton Topology}\label{app:monopole-homotopy-implies-instanton}

In this appendix, we provide a short proof that any theory with smooth topological monopole solutions arising from the spontaneous breaking of a gauge symmetry must necessarily support $\mathbb{Z}$-valued instanton topological sectors in the UV. Or, stated concretely, let $G$ be a compact, connected Lie group, and let $H\subset G$ be a closed subgroup.\footnote{One might wonder about non-compact or disconnected Lie groups. A constant, positive-definite Yang--Mills kinetic matrix requires a Lie algebra of compact type~\cite[Section~15.2]{Weinberg:1996kr}, which allows only for non-compact Abelian \(\mathbb{R}\) factors in the associated connected gauge group. The proof below readily generalizes to this case, since any connected Abelian Lie group, compact or otherwise, has trivial second and third homotopy groups. Connectedness is likewise unnecessary for the homotopy-theoretic argument below. However, for disconnected gauge groups, seemingly distinct instanton sectors can be identified under gauge transformations, e.g. $(k_1,k_2)\sim(k_2,k_1)$ for $(\mathrm{SU}(2)\times\mathrm{SU}(2))\rtimes\mathbb{Z}_2$, with $\mathbb{Z}_2$ exchanging the two factors. We omit these subtleties for the sake of clarity.} We shall prove
\begin{equation}\label{eq:monopoles-implies-instantons}
    \pi_2(G/H) \neq 0 \Rightarrow \pi_3(G) \cong \mathbb{Z}^r \, ,
\end{equation}
with $r$ being a non-zero positive integer. This mathematical statement is paramount to the relationship between Yang--Mills-Higgs dyon loops and instantons because it shows that whenever gauge symmetry breaking produces monopole defects, gauge field configurations $\{A\}$ over $\mathbb{R}^4$ can be ordered into distinct topological classes. If this were not the case, there would be Yang--Mills-Higgs theories in which monopoles could be arranged into loops for which no instanton interpretation exists.

The proof follows from standard results in algebraic topology (see e.g. refs.~\cite{hatcher2002algebraic, Bott1956}). Suppose the theory admits smooth topological monopole solutions, so that $\pi_2(G/H)\neq 0$. There exists a finite covering group $\hat{G}$ of $G$ with the covering homomorphism
\begin{equation}
    \hat{G}= T^k \times K_1 \times \dots \times K_r \longrightarrow G \, ,
\end{equation}
where $T^k$ is a $k$-torus, and $K_i$ are compact, simply connected, simple groups~\cite[Corollary~43.6]{etingof2024lie}. Stated differently, this cover of $G$ can be factorized into a $k$-torus and $r$ simple groups. This map between $\hat{G}$ and $G$ induces an isomorphism on $\pi_n(\hat{G})$ and $\pi_n(G)$ when $n\geq 2$~\cite[Prop.~4.1]{hatcher2002algebraic}. Since $\pi_3(T^k)=0$~\cite[pp.~342--343]{hatcher2002algebraic} and $\pi_3(K_i)\cong\mathbb{Z}$~\cite[p.~253]{Bott1956}, we obtain
\begin{equation}
    \pi_3(G) \cong \bigoplus_{i=1}^r \pi_3(K_i)
    \cong \mathbb{Z}^r \, ,
\end{equation}
where we have used the fact that the homotopy group of a product of connected manifolds is isomorphic to the product of homotopy groups of the manifolds individually~\cite[Prop.~4.2]{hatcher2002algebraic}. It remains to show that $r\neq 0$. If $r$ indeed vanished, then $G$ would be a $k$-torus. This would mean that $G/H$ would also be a compact, connected Abelian Lie group~\cite[Theorem~4.1]{etingof2024lie}, i.e. also a torus~\cite[Theorem~6.13]{conradlandesman2018compact}. This implies $\pi_2(G/H)=0$, which is a contradiction. Hence we conclude that $r>0$. This proves that any gauge theory that admits smooth topological monopole solutions also supports instanton topological sectors.

\section{Details of Instanton Calculation} \label{app:instanton-derivation}

In this appendix, we provide the details of the derivation of the general instanton number given in eq.~\eqref{eq:dyon-loop-instanton}. In analogy with the $\mathrm{SU}(2)\rightarrow\mathrm{U}(1)$ case, the first step is to derive the relevant boundary conditions from the generalized Gauss law for $\mathcal{J}(r)$. For a Cartan electric profile with $[\mathcal{J}-\dot{\Lambda},\Phi]=0$, the part of the action that includes $\mathcal{J}(r)$ is given by
\begin{equation}
S \supset \frac{4 \pi}{g^2} \int_0^T d x_4 \int_0^{\infty} d r\left[r^2 \text{Tr}\left(\left(\partial_r \mathcal{J}\right)^2\right)+\text{Tr}\left(\left[\Xi, M_{+}\right]\left[\Xi, M_{+}\right]^{\dagger}\right)\right] \, ,
\end{equation}
where $\Xi(r,x_4):=\mathcal{J}(r,x_4)-\dot\Lambda(x_4)$. Varying with respect to $\mathcal{J}(r)$ then yields the following generalization of the Gauss law given in eq.~\eqref{eq:U(1)-GL}
\begin{equation}
\partial_r^2 \mathcal{J}+\frac{2}{r} \partial_r \mathcal{J}-\frac{1}{r^2} P_\mathfrak{t}\mathcal{L}_M(\Xi)=0 \, .
\end{equation}
where $\mathcal{L}_M(\Xi)=\frac{1}{2}\left(\left[M_{+},\left[M_{-}, \Xi\right]\right]+\left[M_{-},\left[M_{+}, \Xi\right]\right]\right)$ and the projector $P_\mathfrak{t}$ retains the diagonal component of $\mathcal{L}_M(\Xi)$. A regular radial profile has $[\Xi(0),T_a]=0$, and finiteness of the radial action requires $[\Xi(\infty),I_a]=0$. Let $\Pi_I$ be the trace-orthogonal projection onto the centralizer of the $I_a$. We choose $\Pi_I\mathcal{J}(\infty)=0$, so that $\Xi(\infty)=-\Pi_I\dot{\Lambda}$. For $\dot{\Lambda}=\mu T_3$, this gives
\begin{equation}
    \Xi(\infty,x_4)=-\Pi_I\left(\mu T_3\right)=-\mu \Pi_I\left(I_3-\frac{1}{2}q_m\right)=\frac{\mu}{2} q_m \, .
\end{equation}
Given these boundary conditions, let us now compute the instanton number. As in the main text, we denote the dyon field strength as $\mathcal{G}_{\mu \nu}=\partial_\mu (A_\mathrm{D})_\nu-\partial_\nu (A_\mathrm{D})_\mu-i\left[(A_\mathrm{D})_\mu, (A_\mathrm{D})_\nu\right]$. Let $\mathcal{G}_s$ denote the spatial part of the dyon field strength. Since $U$ depends only on $x_4$, we have $\mathcal{G}_{\theta\varphi} =U G_{\theta\varphi}U^{-1}$. The remaining spatial components are
\begin{equation}
    \mathcal{G}_{r\theta}=\frac{i}{2}\left ( e^{-i\varphi}\partial_r\mathfrak{M}_+-e^{i\varphi}\partial_r\mathfrak{M}_- \right ) \quad\text{ and }\quad \mathcal{G}_{r\varphi}=\frac{\sin\theta}{2}\left ( e^{-i\varphi}\partial_r\mathfrak{M}_++e^{i\varphi}\partial_r\mathfrak{M}_- \right ),
\end{equation}
where $\mathcal{G}_s=d_3A_s-i A_s\wedge A_s$, where $A_s=(A_\mathrm{D})_idx^i$ and $d_3$ is the exterior derivative with respect to spatial coordinates. The remaining components of the field strength are then given by
\begin{equation}
    \mathcal{G}_{i4}=\partial_i\mathcal{J}-i[(A_\mathrm{D})_i,\mathcal{J}-\dot\Lambda]:=D_i\Xi
\end{equation}
With $D_s\Xi:=D_i\Xi dx^i$, the full curvature is then given by $\mathcal{G}=\mathcal{G}_s+D_s\Xi\wedge dx_4$. The corresponding instanton number density is
\begin{equation}
    \text{Tr}(\mathcal{G}\wedge \mathcal{G})=2\text{Tr}(D_s\Xi\wedge \mathcal{G}_s)\wedge dx_4=2d_3\text{Tr}(\Xi \mathcal{G}_s)\wedge dx_4
\end{equation}
where we have used the fact that $D_s\mathcal{G}_s=0$ in the second equality. The field $\Xi$ projects out the off-diagonal components of $\mathcal{G}_s$, since
\begin{equation}
    \text{Tr}(\Xi M_\pm)=\pm\text{Tr}(\Xi[T_3,M_\pm])=\pm\text{Tr}([\Xi,T_3]M_\pm)=0
\label{eq:project-out}
\end{equation}
Hence, it is clear that the instanton number is simply given by
\begin{equation}
    I=\frac{1}{8\pi^2}\int\text{Tr}(\mathcal{G}\wedge \mathcal{G})=\frac{2}{8\pi^2}\int\frac{\partial}{\partial r}\text{Tr}\left [ \Xi(r,x_4)(\mathcal{C}(r)-T_3) \right ]\sin\theta dr\wedge d\theta\wedge d\varphi\wedge dx_4
\end{equation}
Presuming that $T$ is the length of the periodic time direction, straightforward integration then yields
\begin{equation}
    I=-\frac{1}{2\pi}\int_0^T \dd x_4 \text{Tr}(q_m\dot\Lambda)=\sum_{i\in\mathcal B} \xi_w^{(i)}\text{Tr}(q_mt_i^3)=\boldsymbol{q}_m^T K\boldsymbol{\xi}_w
\label{eq:dyon-loop-instanton-appendix}
\end{equation}
where, in the second equality, we have assumed that $\sigma_i(x_4)=-\mu_i x_4$ and $\xi_w^{(i)}=\frac{\mu_i T}{2\pi}$, and in the third equality, we have used eq.~\eqref{eq:Qmg} and defined $K_{ij}=\text{Tr}(t_i^3t_j^3)$. To compare with the closed loop in $\mathbb{R}^4$, write $x=[\Lambda(T)-\Lambda(0)]/(2\pi)$ for the winding along increasing $x_4$. With our orientation, the boundary of the exterior disk runs in the opposite direction, so $\xi=-x$. Hence, eq.~\ref{eq:general-instanton-charge} gives $I=\text{Tr}(q_m\xi)=-\text{Tr}(q_m x)$, in agreement with eq.~\eqref{eq:dyon-loop-instanton} at the holonomy chosen above.

Finally, given eq.~\eqref{eq:project-out} and in analogy with eq.~\eqref{eq:GG-instanton}, we expect that the instanton number is entirely determined by the Abelian reduction. Namely, following eq.~\eqref{eq:G}, we may express the instanton number as
\begin{equation}
 I=\frac{1}{8\pi^2}\int
   \left[\text{Tr}(\mathcal F\wedge\mathcal F)
         +\dd\Theta_{\mathcal X}\right] ,
\label{eq:kab-instanton}
\end{equation}
where $\mathcal F=\dd\mathcal A$ and
$\Theta_{\mathcal X}=\text{Tr}(\mathcal X\wedge
D_{\mathcal A}\mathcal X)$. In the transgression formula,
$\text{Tr}(\mathcal X\wedge\mathcal F)=0$ because
$\mathcal X$ is off-diagonal, and $\mathcal X^3=0$ because
$\mathcal X$ has only angular components. On a surface of fixed $r$,
the pullback of $\Theta_{\mathcal X}$ therefore depends only on
$D_4\mathcal X=-i[\Xi,\mathcal X]$. This commutator vanishes
at the two radial endpoints, where $\Xi$ commutes with the respective
embedding. The Cartan patch transition preserves the trace, so
Stokes' theorem on the radial shell gives $\int\dd\Theta_{\mathcal X}=0$.
The diagonal curvature is
\begin{equation}
 \mathcal F=-T_3\sin\theta\,\dd\theta\wedge\dd\varphi
     +\partial_r\mathcal{J}\,\dd r\wedge\dd x_4 \, .
\end{equation}
Integrating over the sphere gives
\begin{equation}
 I=-\frac{1}{\pi}\int_0^T\dd x_4\,
     \text{Tr}\!\left(T_3[\mathcal J]_0^\infty\right)
   =\frac{1}{2\pi}\int_0^T\dd x_4\,
     \text{Tr}\!\left(q_{m}\Xi(\infty)\right)\, .
\end{equation}
Here $[\mathcal J]_0^\infty=\Xi(\infty)-\Xi(0)$.
The endpoint conditions give $\text{Tr}(T_3\Xi(0))=0$ and
$\text{Tr}(I_3\Xi(\infty))=0$, since each third generator
is a commutator of the corresponding raising and lowering operators.
Using $q_{m}=2(I_3-T_3)$ then reproduces
eq.~\eqref{eq:dyon-loop-instanton}.

\section{Review of Stiefel-Whitney Class} \label{app:SW-classes}

Here, we provide a review of the connection between second Stiefel-Whitney classes and monopoles in theories with non-trivial discrete quotients, as is relevant for $\mathrm{SU}(n)\rightarrow\mathrm{SO}(n)$ and the grand unified theories. To see what the obstruction class measures, consider a sphere surrounding a smooth monopole. The full UV gauge field extends smoothly over the ball inside the sphere. On the sphere itself, however, the long-range gauge field can carry magnetic flux. If we describe this field using a group $G=\widetilde G/\mathcal Z$, we can ask whether its transition function around the equator lifts to a closed loop in $\widetilde G$. The obstruction class measures the discrete magnetic flux that we detect in this way.

\subsection{Transition functions and obstruction classes} \label{app:trans-obs}

Let us consider a gauge group $G=\widetilde{G}/\mathcal{Z}$ where $\mathcal{Z}\subset Z(\widetilde{G})$ and $Z(\widetilde{G})$ is the center of $\widetilde{G}$. Formally, the \textit{obstruction class} measures the obstruction of lifting a $G$ bundle to a $\tilde{G}$ bundle. To make this precise, let us first note that a $G$ gauge field can be understood as a collection of $\mathfrak{g}$-valued one-forms $a_i$ on $U_i$, where $\{U_i\}$ is the open cover of the Euclidean spacetime $\mathcal{M}$ and $\mathfrak{g}$ is the Lie-algebra of $G$, and $G$-valued transition functions $g_{ij}$ on $U_{ij}=U_i\cap U_j$, with   \begin{equation}
    a_j=g_{ij}^{-1}a_i g_{ij}+i g_{ij}^{-1}\dd g_{ij} \, .
\end{equation} 
Consistency requires $g_{ij}g_{jk}g_{ki}=1$ on every triple overlap $U_{ijk}$. Let $p$ be the projection in the short exact sequence
\begin{equation}
    1\longrightarrow\mathcal Z\longrightarrow\widetilde G
    \stackrel{p}{\longrightarrow}G\longrightarrow 1 \, .
\end{equation}
On each overlap, choose a local lift $\tilde g_{ij}$ such that $p(\tilde g_{ij})=g_{ij}$. On a triple overlap, we then have
\begin{equation}
    p(\tilde g_{ij}\tilde g_{jk}\tilde g_{ki})
    =g_{ij}g_{jk}g_{ki}=1 \, ,
    \qquad
    \tilde g_{ij}\tilde g_{jk}\tilde g_{ki}\in\mathcal Z \, .
    \label{eq:lift}
\end{equation}
These products define the obstruction class $w_2\in H^2(\mathcal M,\mathcal Z)$. The class vanishes precisely when we can choose the lifts so that their product is the identity on every triple overlap. For the case of 
\begin{equation}
    G=\mathrm{SU}(n)/\mathbb{Z}_p,\quad \widetilde{G}=\mathrm{SU}(n),\quad \mathcal{Z}=\mathbb{Z}_p,
\end{equation}
where $n$ is divisible by $p$, the obstruction class $w_2$ is commonly referred to as the \textit{second Stiefel-Whitney class}.

\subsection{Monopoles and obstruction classes}

For a $G$ gauge theory, Dirac monopoles as well as asymptotic 't Hooft Polyakov monopole configurations are of the form 
\begin{equation}
    \mathcal{A}_{N / S}^{(k)}=q_m^{(k)} \frac{ \pm 1-\cos (\theta)}{2} d \phi:=A_{N/S}^{(k)}q_m^{(k)}
\end{equation}
where $q_m^{(k)}$ lives in the Cartan subalgebra of $G$, $k\in\mathbb{Z}_p$ labels the topological sector, and $\mathcal{A}_{N/S}$ are defined on the northern/southern hemispheres, respectively. For a $\mathrm{G}=\mathrm{SU}(n)/\mathbb{Z}_p$ gauge theory, stable monopoles are characterized by
\begin{equation}
    q_m^{(k)}=\operatorname{diag}\left(\overbrace{\frac{k}{p}-1, \ldots, \frac{k}{p}-1}^{r_k}, \overbrace{\frac{k}{p}, \ldots, \frac{k}{p}}^{n-r_k}\right),
\label{eq:Qmgk}
\end{equation}
where $r_k=nk/p$ and $k=0,1,...,p-1$. These monopoles satisfy the Brandt--Neri stability criterion since the differences between eigenvalues of $q_m^{(k)}$ lie in $\{0,\pm1\}$~\cite{Brandt:1979kk}. To see that such monopoles satisfy Dirac quantization, we simply verify that 
\begin{equation}
        g_k(\phi)=e^{iq_m^{(k)}\phi}\Rightarrow g_k(2 \pi)=e^{2 \pi i k / p} \mathds{1}\sim\mathds{1},
\label{eq:SU(n)Zp-trans-func}
\end{equation}
where $g_k(\phi)$ is the gauge transformation that relates the northern and southern patches, and the final identification follows from the $\mathbb{Z}_p$ quotient. In this manner, we see that non-trivial quotients generally enlarge the spectrum of monopoles allowed by Dirac quantization. For the cases of $\mathrm{SU}(2)/\mathbb{Z}_2$ and $\mathrm{SU}(3)/\mathbb{Z}_3$, $q_m^{(k)}$ reduces to the familiar weak isospin and color hypercharge matrices of the standard model. Thus, $k\bmod p$ tells us at which element of $\mathbb Z_p$ the lifted transition function ends after one turn around the equator. It closes in $\mathrm{SU}(n)$ precisely when $k=0\bmod p$.

\bibliographystyle{JHEP}
\bibliography{biblio}

@article{Choi:2022jqy,
    author = "Choi, Yichul and Lam, Ho Tat and Shao, Shu-Heng",
    title = "{Noninvertible Global Symmetries in the Standard Model}",
    eprint = "2205.05086",
    archivePrefix = "arXiv",
    primaryClass = "hep-th",
    reportNumber = "YITP-SB-2022-21, MIT-CTP/5433",
    doi = "10.1103/PhysRevLett.129.161601",
    journal = "Phys. Rev. Lett.",
    volume = "129",
    number = "16",
    pages = "161601",
    year = "2022"
}

@article{Heidenreich:2020pkc,
    author = "Heidenreich, Ben and McNamara, Jacob and Montero, Miguel and Reece, Matthew and Rudelius, Tom and Valenzuela, Irene",
    title = "{Chern-Weil global symmetries and how quantum gravity avoids them}",
    eprint = "2012.00009",
    archivePrefix = "arXiv",
    primaryClass = "hep-th",
    reportNumber = "ACFI-T20-16",
    doi = "10.1007/JHEP11(2021)053",
    journal = "JHEP",
    volume = "11",
    pages = "053",
    year = "2021"
}

@article{Garcia-Valdecasas:2024cqn,
    author = "Garc{\'\i}a-Valdecasas, Eduardo and Reece, Matthew and Suzuki, Motoo",
    title = "{Monopole breaking of Chern-Weil symmetries}",
    eprint = "2408.00067",
    archivePrefix = "arXiv",
    primaryClass = "hep-th",
    doi = "10.21468/SciPostPhys.18.5.162",
    journal = "SciPost Phys.",
    volume = "18",
    number = "5",
    pages = "162",
    year = "2025"
}

@article{GarciaGarcia:2025uub,
    author = "Garcia Garcia, Isabel and Kongsore, Marius and Van Tilburg, Ken",
    title = "{Dyon loops and Abelian instantons}",
    eprint = "2506.14867",
    archivePrefix = "arXiv",
    primaryClass = "hep-th",
    doi = "10.1007/JHEP05(2026)244",
    journal = "JHEP",
    volume = "05",
    pages = "244",
    year = "2026"
}

@book{Weinberg:2012pjx,
    author = "Weinberg, Erick J.",
    title = "{Classical solutions in quantum field theory}: {Solitons and Instantons in High Energy Physics}",
    doi = "10.1017/CBO9781139017787",
    isbn = "978-0-521-11463-9, 978-1-139-57461-7, 978-0-521-11463-9, 978-1-107-43805-7",
    publisher = "Cambridge University Press",
    series = "Cambridge Monographs on Mathematical Physics",
    month = "9",
    year = "2012"
}

@article{Hsin:2018vcg,
    author = "Hsin, Po-Shen and Lam, Ho Tat and Seiberg, Nathan",
    title = "{Comments on One-Form Global Symmetries and Their Gauging in 3d and 4d}",
    eprint = "1812.04716",
    archivePrefix = "arXiv",
    primaryClass = "hep-th",
    doi = "10.21468/SciPostPhys.6.3.039",
    journal = "SciPost Phys.",
    volume = "6",
    number = "3",
    pages = "039",
    year = "2019"
}

@article{Cordova:2019uob,
    author = "C{\'o}rdova, Clay and Freed, Daniel S. and Lam, Ho Tat and Seiberg, Nathan",
    title = "{Anomalies in the Space of Coupling Constants and Their Dynamical Applications II}",
    eprint = "1905.13361",
    archivePrefix = "arXiv",
    primaryClass = "hep-th",
    doi = "10.21468/SciPostPhys.8.1.002",
    journal = "SciPost Phys.",
    volume = "8",
    number = "1",
    pages = "002",
    year = "2020"
}

@article{Li:1973mq,
    author = "Li, Ling-Fong",
    title = "{Group Theory of the Spontaneously Broken Gauge Symmetries}",
    reportNumber = "SLAC-PUB-1311",
    doi = "10.1103/PhysRevD.9.1723",
    journal = "Phys. Rev. D",
    volume = "9",
    pages = "1723--1739",
    year = "1974"
}

@article{Bais:1988fn,
    author = "Bais, F. A. and Laterveer, R.",
    title = "{Exact $Z(N$) Monopole Solutions in Gauge Theories With Nonadjoint Higgs Representations}",
    reportNumber = "ITFA-88-04",
    doi = "10.1016/0550-3213(88)90261-1",
    journal = "Nucl. Phys. B",
    volume = "307",
    pages = "487--511",
    year = "1988"
}

@article{Brandt:1979kk,
    author = "Brandt, Richard A. and Neri, Filippo",
    title = "{Stability Analysis for Singular Nonabelian Magnetic Monopoles}",
    reportNumber = "NYU/TR1/79",
    doi = "10.1016/0550-3213(79)90211-6",
    journal = "Nucl. Phys. B",
    volume = "161",
    pages = "253--282",
    year = "1979"
}

@article{Bhardwaj:2023kri,
    author = "Bhardwaj, Lakshya and Bottini, Lea E. and Fraser-Taliente, Ludovic and Gladden, Liam and Gould, Dewi S. W. and Platschorre, Arthur and Tillim, Hannah",
    title = "{Lectures on generalized symmetries}",
    eprint = "2307.07547",
    archivePrefix = "arXiv",
    primaryClass = "hep-th",
    doi = "10.1016/j.physrep.2023.11.002",
    journal = "Phys. Rept.",
    volume = "1051",
    pages = "1--87",
    year = "2024"
}

@article{Witten:1979ey,
    author = "Witten, Edward",
    title = "{Dyons of Charge e theta/2 pi}",
    reportNumber = "CERN-TH-2724",
    doi = "10.1016/0370-2693(79)90838-4",
    journal = "Phys. Lett. B",
    volume = "86",
    pages = "283--287",
    year = "1979"
}

@article{Cordova:2023her,
    author = "Cordova, Clay and Hong, Sungwoo and Wang, Lian-Tao",
    title = "{Axion domain walls, small instantons, and non-invertible symmetry breaking}",
    eprint = "2309.05636",
    archivePrefix = "arXiv",
    primaryClass = "hep-ph",
    doi = "10.1007/JHEP05(2024)325",
    journal = "JHEP",
    volume = "05",
    pages = "325",
    year = "2024"
}

@article{Bott1956,
author = {Bott, Raoul},
journal = {Bulletin de la Société Mathématique de France},
language = {eng},
pages = {251-281},
publisher = {Société mathématique de France},
title = {An application of the Morse theory to the topology of Lie-groups},
url = {http://eudml.org/doc/86904},
volume = {84},
year = {1956},
}

@article{Kneipp:2009mv,
    author = "Kneipp, Marco A. C. and Liebgott, Paulo J.",
    title = "{Z(2) monopoles in SU(n) Yang-Mills-Higgs theories}",
    eprint = "0909.0034",
    archivePrefix = "arXiv",
    primaryClass = "hep-th",
    doi = "10.1103/PhysRevD.81.045007",
    journal = "Phys. Rev. D",
    volume = "81",
    pages = "045007",
    year = "2010"
}

@article{Dirac:1931kp,
    author = "Dirac, Paul Adrien Maurice",
    title = "{Quantised singularities in the electromagnetic field,}",
    reportNumber = "RX-722",
    doi = "10.1098/rspa.1931.0130",
    journal = "Proc. Roy. Soc. Lond. A",
    volume = "133",
    number = "821",
    pages = "60--72",
    year = "1931"
}

@article{tHooft:1974kcl,
    author = "'t Hooft, Gerard",
    editor = "Taylor, J. C.",
    title = "{Magnetic Monopoles in Unified Gauge Theories}",
    reportNumber = "CERN-TH-1876",
    doi = "10.1016/0550-3213(74)90486-6",
    journal = "Nucl. Phys. B",
    volume = "79",
    pages = "276--284",
    year = "1974"
}

@article{Polyakov:1974ek,
    author = "Polyakov, Alexander M.",
    editor = "Taylor, J. C.",
    title = "{Particle Spectrum in Quantum Field Theory}",
    reportNumber = "PRINT-74-1566 (LANDAU-INST)",
    journal = "JETP Lett.",
    volume = "20",
    pages = "194--195",
    year = "1974"
}

@book{hatcher2002algebraic,
  title     = {Algebraic topology},
  author    = {Hatcher, Allen},
  year      = {2002},
  publisher = {Cambridge University Press},
  address   = {Cambridge},
  isbn      = {978-0521795401}
}

@book{Weinberg:1996kr,
    author = "Weinberg, Steven",
    title = "{The quantum theory of fields. Vol. 2: Modern applications}",
    doi = "10.1017/CBO9781139644174",
    isbn = "978-1-139-63247-8, 978-0-521-67054-8, 978-0-521-55002-4",
    publisher = "Cambridge University Press",
    month = "8",
    year = "2013"
}

@misc{etingof2024lie,
  author       = {Etingof, Pavel},
  title        = {{Lie} Groups and {Lie} Algebras},
  year         = {2024},
  howpublished = {MIT OpenCourseWare},
  note         = {Lecture notes for MIT 18.755, Spring 2024},
  url          = {https://ocw.mit.edu/courses/18-755-lie-groups-and-lie-algebras-ii-spring-2024/mit18_755_s24_lec_full.pdf}
}

@misc{conradlandesman2018compact,
  author       = {Conrad, Brian and Landesman, Aaron},
  title        = {{Math 210C}: Compact {Lie} Groups},
  year         = {2018},
  howpublished = {Lecture notes, Stanford University},
  note         = {Lectures by Brian Conrad; notes by Aaron Landesman},
  url          = {https://math.stanford.edu/~conrad/210CPage/handouts/lie_groups_notes.pdf}
}

@article{Wang:2016qhf,
    author = "Wang, Juven and Wen, Xiao-Gang and Yau, Shing-Tung",
    title = "{Quantum statistics and spacetime surgery}",
    eprint = "1602.05951",
    archivePrefix = "arXiv",
    primaryClass = "cond-mat.str-el",
    doi = "10.1016/j.physletb.2020.135516",
    journal = "Phys. Lett. B",
    volume = "807",
    pages = "135516",
    year = "2020"
}

@article{Belavin:1975fg,
    author = "Belavin, A. A. and Polyakov, Alexander M. and Schwartz, A. S. and Tyupkin, Yu. S.",
    editor = "Taylor, J. C.",
    title = "{Pseudoparticle Solutions of the Yang-Mills Equations}",
    doi = "10.1016/0370-2693(75)90163-X",
    journal = "Phys. Lett. B",
    volume = "59",
    pages = "85--87",
    year = "1975"
}

@article{tHooft:1976rip,
    author = "'t Hooft, Gerard",
    editor = "Shifman, Mikhail A.",
    title = "{Symmetry Breaking Through Bell-Jackiw Anomalies}",
    reportNumber = "PRINT-76-0254 (HARVARD)",
    doi = "10.1103/PhysRevLett.37.8",
    journal = "Phys. Rev. Lett.",
    volume = "37",
    pages = "8--11",
    year = "1976"
}

@article{tHooft:1976snw,
    author = "'t Hooft, Gerard",
    editor = "Shifman, Mikhail A.",
    title = "{Computation of the Quantum Effects Due to a Four-Dimensional Pseudoparticle}",
    reportNumber = "PRINT-76-0551 (HARVARD)",
    doi = "10.1103/PhysRevD.14.3432",
    journal = "Phys. Rev. D",
    volume = "14",
    pages = "3432--3450",
    year = "1976",
    note = "[Erratum: Phys.Rev.D 18, 2199 (1978)]"
}

@article{Kuzmin:1985mm,
    author = "Kuzmin, V. A. and Rubakov, V. A. and Shaposhnikov, M. E.",
    title = "{On the Anomalous Electroweak Baryon Number Nonconservation in the Early Universe}",
    reportNumber = "IC/85/8",
    doi = "10.1016/0370-2693(85)91028-7",
    journal = "Phys. Lett. B",
    volume = "155",
    pages = "36",
    year = "1985"
}

@article{Manton:1983nd,
    author = "Manton, N. S.",
    title = "{Topology in the Weinberg-Salam Theory}",
    reportNumber = "NSF-ITP-83-64",
    doi = "10.1103/PhysRevD.28.2019",
    journal = "Phys. Rev. D",
    volume = "28",
    pages = "2019",
    year = "1983"
}

@article{Marciano:1976as,
    author = "Marciano, William J. and Pagels, Heinz",
    title = "{Chiral Charge Conservation and Gauge Fields}",
    reportNumber = "COO-2232B-100",
    doi = "10.1103/PhysRevD.14.531",
    journal = "Phys. Rev. D",
    volume = "14",
    pages = "531",
    year = "1976"
}

@article{Christ:1979iw,
    author = "Christ, Norman H. and Jackiw, R.",
    title = "{Equality of Magnetic Charge and Pontryagin Index for {Yang-Mills} Dyons}",
    reportNumber = "CU-TP-168",
    doi = "10.1016/0370-2693(80)90438-4",
    journal = "Phys. Lett. B",
    volume = "91",
    pages = "228--232",
    year = "1980"
}

@article{Kim:1980rv,
    author = "Kim, Yongduk and Koh, In-Gyu and Park, Young-Jai and Yoon, Sung-Hyun",
    title = "{The Spatial Volume Integral of Tr F F for Dyons}",
    reportNumber = "PRINT-80-0624 (SOGANG)",
    journal = "J. Korean Phys. Soc.",
    volume = "13",
    pages = "1--6",
    year = "1980"
}

@article{Rossi:1978qe,
    author = "Rossi, P.",
    title = "{Propagation Functions in the Field of a Monopole}",
    reportNumber = "SNS 7/1978",
    doi = "10.1016/0550-3213(79)90163-9",
    journal = "Nucl. Phys. B",
    volume = "149",
    pages = "170--188",
    year = "1979"
}

@article{Rossi:1982fq,
    author = "Rossi, P.",
    title = "{EXACT RESULTS IN THE THEORY OF NONABELIAN MAGNETIC MONOPOLES}",
    doi = "10.1016/0370-1573(82)90081-3",
    journal = "Phys. Rept.",
    volume = "86",
    pages = "317--362",
    year = "1982"
}

@article{Taubes:1984scl,
    author = "Taubes, Clifford Henry",
    editor = "'t Hooft, Gerard and Jaffe, A. and Lehmann, H. and Mitter, P. K. and Singer, I. M. and Stora, R.",
    title = "{MORSE THEORY AND MONOPOLES: TOPOLOGY IN LONG RANGE FORCES}",
    journal = "NATO Sci. Ser. B",
    volume = "115",
    pages = "563--587",
    year = "1984"
}

@article{Fan:2021ntg,
    author = "Fan, JiJi and Fraser, Katherine and Reece, Matthew and Stout, John",
    title = "{Axion Mass from Magnetic Monopole Loops}",
    eprint = "2105.09950",
    archivePrefix = "arXiv",
    primaryClass = "hep-ph",
    doi = "10.1103/PhysRevLett.127.131602",
    journal = "Phys. Rev. Lett.",
    volume = "127",
    number = "13",
    pages = "131602",
    year = "2021"
}

@article{Jahn:1999wx,
    author = "Jahn, Oliver",
    title = "{Instantons and monopoles in general Abelian gauges}",
    eprint = "hep-th/9909004",
    archivePrefix = "arXiv",
    reportNumber = "FAU-TP3-99-6",
    doi = "10.1088/0305-4470/33/15/307",
    journal = "J. Phys. A",
    volume = "33",
    pages = "2997--3019",
    year = "2000"
}

@article{Bruckmann:2000zs,
    author = "Bruckmann, Falk",
    title = "{Hopf defects as seeds for monopole loops}",
    eprint = "hep-th/0011249",
    archivePrefix = "arXiv",
    reportNumber = "FSU-TPI-09-00",
    doi = "10.1088/1126-6708/2001/08/030",
    journal = "JHEP",
    volume = "08",
    pages = "030",
    year = "2001"
}

@inproceedings{Bruckmann:2002jm,
    author = "Bruckmann, Falk",
    title = "{Monopoles from instantons}",
    booktitle = "{NATO Advanced Research Workshop on Confinement, Topology, and other Nonperturbative Aspects of QCD}",
    eprint = "hep-th/0204241",
    archivePrefix = "arXiv",
    reportNumber = "INLO-PUB-02-02",
    month = "4",
    year = "2002"
}

@article{Csaki:2024ajo,
    author = "Cs{\'a}ki, Csaba and Ovadia, Rotem and Telem, Ofri and Terning, John and Yankielowicz, Shimon",
    title = "{Abelian instantons and monopole scattering}",
    eprint = "2406.13738",
    archivePrefix = "arXiv",
    primaryClass = "hep-th",
    doi = "10.1007/JHEP11(2024)165",
    journal = "JHEP",
    volume = "11",
    pages = "165",
    year = "2024"
}

@article{Chernodub:1995tt,
    author = "Chernodub, M. N. and Gubarev, F. V.",
    title = "{Instantons and monopoles in maximal Abelian projection of SU(2) gluodynamics}",
    eprint = "hep-th/9506026",
    archivePrefix = "arXiv",
    reportNumber = "ITEP-34-95, ITEP-95-34",
    journal = "JETP Lett.",
    volume = "62",
    pages = "100--104",
    year = "1995"
}

@article{Hart:1995wk,
    author = "Hart, A. and Teper, M.",
    title = "{Instantons and monopoles in the maximally Abelian gauge}",
    eprint = "hep-lat/9511016",
    archivePrefix = "arXiv",
    reportNumber = "OUTP-95-44-P",
    doi = "10.1016/0370-2693(96)00017-2",
    journal = "Phys. Lett. B",
    volume = "371",
    pages = "261--269",
    year = "1996"
}

@article{Brower:1996js,
    author = "Brower, Richard C. and Orginos, Kostas N. and Tan, Chung-I",
    title = "{Magnetic monopole loop for the Yang-Mills instanton}",
    eprint = "hep-th/9610101",
    archivePrefix = "arXiv",
    reportNumber = "MIT-CTP-2570, BROWN-HET-1041",
    doi = "10.1103/PhysRevD.55.6313",
    journal = "Phys. Rev. D",
    volume = "55",
    pages = "6313--6326",
    year = "1997"
}

@article{Bornyakov:1997at,
    author = "Bornyakov, V. and Schierholz, G.",
    editor = "Bernard, C. and Golterman, M. and Ogilvie, M. and Potvin, J.",
    title = "{Instantons are dyon loops}",
    doi = "10.1016/S0920-5632(96)00694-9",
    journal = "Nucl. Phys. B Proc. Suppl.",
    volume = "53",
    pages = "484--487",
    year = "1997"
}

@article{Nguyen:2025voy,
    author = {Nguyen, Mendel and {\"U}nsal, Mithat},
    title = "{Self-dual monopole loops, instantons and confinement}",
    eprint = "2509.09625",
    archivePrefix = "arXiv",
    primaryClass = "hep-th",
    month = "9",
    year = "2025"
}

@article{Wilkinson:1977yq,
    author = "Wilkinson, David and Goldhaber, Alfred S.",
    title = "{Spherically Symmetric Monopoles}",
    reportNumber = "ITP-SB-77-30",
    doi = "10.1103/PhysRevD.16.1221",
    journal = "Phys. Rev. D",
    volume = "16",
    pages = "1221",
    year = "1977"
}

@article{Gardner:1983uu,
    author = "Gardner, Carl L. and Harvey, Jeffrey A.",
    title = "{Stable Grand Unified Monopoles With Multiple Dirac Charge}",
    reportNumber = "PRINT-83-1062 (PRINCETON)",
    doi = "10.1103/PhysRevLett.52.879",
    journal = "Phys. Rev. Lett.",
    volume = "52",
    pages = "879",
    year = "1984"
}

@article{Craig:2026rdf,
    author = "Craig, Nathaniel and Sehayek, Dan",
    title = "{Monopole Catalysis from Standard Model Anomalies}",
    eprint = "2610.07150",
    archivePrefix = "arXiv",
    primaryClass = "hep-ph",
    month = "10",
    year = "2026"
}

@article{Benini:2018reh,
    author = "Benini, Francesco and C{\'o}rdova, Clay and Hsin, Po-Shen",
    title = "{On 2-Group Global Symmetries and their Anomalies}",
    eprint = "1803.09336",
    archivePrefix = "arXiv",
    primaryClass = "hep-th",
    reportNumber = "SISSA 10/2018/FISI, SISSA-10-2018-FISI",
    doi = "10.1007/JHEP03(2019)118",
    journal = "JHEP",
    volume = "03",
    pages = "118",
    year = "2019"
}

@Article{Whitehead1949,
author={Whitehead, J. H. C.},
title={On simply connected, 4-dimensional polyhedra},
journal={Commentarii Mathematici Helvetici},
year={1949},
month={Dec},
day={01},
volume={22},
number={1},
pages={48-92},
issn={1420-8946},
doi={10.1007/BF02568048},
url={https://doi.org/10.1007/BF02568048}
}

@article{Abouelsaood:1982dz,
    author = "Abouelsaood, Ahmed",
    title = "{ARE THERE CHROMODYONS?}",
    reportNumber = "HUTP-82/A058",
    doi = "10.1016/0550-3213(83)90195-5",
    journal = "Nucl. Phys. B",
    volume = "226",
    pages = "309--338",
    year = "1983"
}

@article{Bais:1978yh,
    author = "Bais, F. Alexander and Weldon, H. Arthur",
    title = "{Exact Monopole Solutions in SU($n$) Gauge Theory}",
    reportNumber = "Print-78-0709 (PENN)",
    doi = "10.1103/PhysRevLett.41.601",
    journal = "Phys. Rev. Lett.",
    volume = "41",
    pages = "601",
    year = "1978"
}

@article{Wilkinson:1978zh,
    author = "Wilkinson, David and Bais, F. Alexander",
    title = "{Exact SU(N) Monopole Solutions with Spherical Symmetry}",
    reportNumber = "FERMILAB-PUB-78-077-T",
    doi = "10.1103/PhysRevD.19.2410",
    journal = "Phys. Rev. D",
    volume = "19",
    pages = "2410",
    year = "1979"
}

@article{Nelson:1983em,
    author = "Nelson, Philip C.",
    title = "{Excitations of SU(5) Monopoles}",
    reportNumber = "HUTP-82/A062",
    doi = "10.1103/PhysRevLett.50.939",
    journal = "Phys. Rev. Lett.",
    volume = "50",
    pages = "939",
    year = "1983"
}

@article{Nelson:1983bu,
    author = "Nelson, Philip C. and Manohar, Aneesh",
    title = "{Global Color Is Not Always Defined}",
    reportNumber = "HUTP-82/A061",
    doi = "10.1103/PhysRevLett.50.943",
    journal = "Phys. Rev. Lett.",
    volume = "50",
    pages = "943",
    year = "1983"
}

@article{Nelson:1983fn,
    author = "Nelson, Philip C. and Coleman, Sidney R.",
    title = "{What Becomes of Global Color}",
    reportNumber = "HUTP-83/A067",
    doi = "10.1016/0550-3213(84)90013-0",
    journal = "Nucl. Phys. B",
    volume = "237",
    pages = "1--31",
    year = "1984"
}

@article{Affleck:1981ag,
    author = "Affleck, Ian K. and Manton, Nicholas S.",
    title = "{Monopole Pair Production in a Magnetic Field}",
    reportNumber = "MIT-CTP-933",
    doi = "10.1016/0550-3213(82)90511-9",
    journal = "Nucl. Phys. B",
    volume = "194",
    pages = "38--64",
    year = "1982"
}

@article{LeGuillou:1996zz,
    author = "Le Guillou, J. C. and Schaposnik, F. A.",
    title = "{On the electric charge of monopoles at finite temperature}",
    eprint = "hep-th/9603102",
    archivePrefix = "arXiv",
    reportNumber = "ENSLAPP-A-584-96",
    doi = "10.1016/0370-2693(96)00763-0",
    journal = "Phys. Lett. B",
    volume = "383",
    pages = "339--344",
    year = "1996"
}

@article{Dorey:2000dt,
    author = "Dorey, Nick",
    title = "{Instantons, compactification and S-duality in N=4 SUSY Yang-Mills theory. 1.}",
    eprint = "hep-th/0010115",
    archivePrefix = "arXiv",
    reportNumber = "SWAT-270",
    doi = "10.1088/1126-6708/2001/04/008",
    journal = "JHEP",
    volume = "04",
    pages = "008",
    year = "2001"
}

@article{Chen:2025buv,
    author = "Chen, Shi and Cherman, Aleksey and Neuzil, Maria",
    title = "{Symmetry theta angles and topological Witten effects}",
    eprint = "2507.00220",
    archivePrefix = "arXiv",
    primaryClass = "hep-th",
    month = "6",
    year = "2025"
}

@article{GarciaGarcia:2025xqj,
    author = "Garcia Garcia, Isabel and Maderazo, Elliot",
    title = "{Black holes and Abelian instantons}",
    eprint = "2512.13833",
    archivePrefix = "arXiv",
    primaryClass = "hep-th",
    doi = "10.1007/JHEP10(2026)029",
    journal = "JHEP",
    volume = "10",
    pages = "029",
    year = "2026"
}

@article{Choi:2025vxr,
    author = "Choi, Gongjun and Gherghetta, Tony and Terning, John",
    title = "{Noninvertible chiral symmetry and axions under electromagnetic duality}",
    eprint = "2509.14395",
    archivePrefix = "arXiv",
    primaryClass = "hep-th",
    reportNumber = "FTPI-MINN-25-12, UMN-TH-4509/25",
    doi = "10.1103/vdcp-k462",
    journal = "Phys. Rev. D",
    volume = "112",
    number = "9",
    pages = "095023",
    year = "2025"
}

@article{Choi:2022fgx,
    author = "Choi, Yichul and Lam, Ho Tat and Shao, Shu-Heng",
    title = "{Non-invertible Gauss law and axions}",
    eprint = "2212.04499",
    archivePrefix = "arXiv",
    primaryClass = "hep-th",
    reportNumber = "MIT-CTP/5504, YITP-SB-2022-39",
    doi = "10.1007/JHEP09(2023)067",
    journal = "JHEP",
    volume = "09",
    pages = "067",
    year = "2023"
}

@article{Cordova:2022ieu,
    author = "Cordova, Clay and Ohmori, Kantaro",
    title = "{Noninvertible Chiral Symmetry and Exponential Hierarchies}",
    eprint = "2205.06243",
    archivePrefix = "arXiv",
    primaryClass = "hep-th",
    doi = "10.1103/PhysRevX.13.011034",
    journal = "Phys. Rev. X",
    volume = "13",
    number = "1",
    pages = "011034",
    year = "2023"
}

@article{Tchrakian:1980xy,
    author = "Tchrakian, D. H.",
    title = "{'$T$ Hooft Electromagnetic Tensor for Higgs Fields of Arbitrary Isospin}",
    reportNumber = "DIAS-STP-78-48",
    doi = "10.1016/0370-2693(80)91009-6",
    journal = "Phys. Lett. B",
    volume = "91",
    pages = "415--416",
    year = "1980"
}

@article{Weinberg:1976eq,
    author = "Weinberg, Erick J. and Guth, Alan H.",
    title = "{Nonexistence of Spherically Symmetric Monopoles with Multiple Magnetic Charge}",
    reportNumber = "CO-2271-77",
    doi = "10.1103/PhysRevD.14.1660",
    journal = "Phys. Rev. D",
    volume = "14",
    pages = "1660",
    year = "1976"
}

@article{Goddard:1976qe,
    author = "Goddard, P. and Nuyts, J. and Olive, David I.",
    title = "{Gauge Theories and Magnetic Charge}",
    reportNumber = "CERN-TH-2255",
    doi = "10.1016/0550-3213(77)90221-8",
    journal = "Nucl. Phys. B",
    volume = "125",
    pages = "1--28",
    year = "1977"
}

@article{Poppitz:2011wy,
    author = "Poppitz, Erich and Unsal, Mithat",
    title = "{Seiberg-Witten and 'Polyakov-like' magnetic bion confinements are continuously connected}",
    eprint = "1105.3969",
    archivePrefix = "arXiv",
    primaryClass = "hep-th",
    reportNumber = "SLAC-PUB-15042",
    doi = "10.1007/JHEP07(2011)082",
    journal = "JHEP",
    volume = "07",
    pages = "082",
    year = "2011"
}

@article{Saurabh:2017ryg,
    author = "Saurabh, Ayush and Vachaspati, Tanmay",
    title = "{Monopole-antimonopole Interaction Potential}",
    eprint = "1705.03091",
    archivePrefix = "arXiv",
    primaryClass = "hep-th",
    doi = "10.1103/PhysRevD.96.103536",
    journal = "Phys. Rev. D",
    volume = "96",
    number = "10",
    pages = "103536",
    year = "2017"
}

@article{Choi:2023pdp,
    author = "Choi, Yichul and Forslund, Matthew and Lam, Ho Tat and Shao, Shu-Heng",
    title = "{Quantization of Axion-Gauge Couplings and Noninvertible Higher Symmetries}",
    eprint = "2309.03937",
    archivePrefix = "arXiv",
    primaryClass = "hep-ph",
    reportNumber = "YITP-SB-2023-27, MIT-CTP/5606",
    doi = "10.1103/PhysRevLett.132.121601",
    journal = "Phys. Rev. Lett.",
    volume = "132",
    number = "12",
    pages = "121601",
    year = "2024"
}

@article{Quadros:2024lmh,
    author = "Quadros, Eduardo E. and Liebgott, Paulo J.",
    title = "{Mass hierarchy of {\ensuremath{\mathbb{Z}}}$_{2}$ monopoles}",
    eprint = "2412.00210",
    archivePrefix = "arXiv",
    primaryClass = "hep-th",
    doi = "10.1007/JHEP05(2025)192",
    journal = "JHEP",
    volume = "05",
    pages = "192",
    year = "2025"
}

@article{Georgi:1974sy,
    author = "Georgi, H. and Glashow, S. L.",
    title = "{Unity of All Elementary Particle Forces}",
    doi = "10.1103/PhysRevLett.32.438",
    journal = "Phys. Rev. Lett.",
    volume = "32",
    pages = "438--441",
    year = "1974"
}

@article{Pati:1974yy,
    author = "Pati, Jogesh C. and Salam, Abdus",
    title = "{Lepton Number as the Fourth Color}",
    reportNumber = "IC-74-7",
    doi = "10.1103/PhysRevD.10.275",
    journal = "Phys. Rev. D",
    volume = "10",
    pages = "275--289",
    year = "1974",
    note = "[Erratum: Phys.Rev.D 11, 703--703 (1975)]"
}
\end{document}